\documentclass[11pt]{article}

\usepackage[T1]{fontenc}
\usepackage[utf8]{inputenc}
\usepackage[a4paper,width=150mm,top=25mm,bottom=25mm]{geometry}
\usepackage{mathpazo,tgpagella}
\usepackage{microtype}
\usepackage{needspace}
\usepackage{amsmath}
\ifdefined\newcounteralias
  \RemoveFromHook{package/amsthm/after}[firstaid/aliascounter]
\fi
\usepackage{amsthm,amssymb,complexity,mathtools,mathrsfs,bm}
\usepackage{thmtools}
\usepackage{xifthen}
\usepackage[shortlabels]{enumitem}
\usepackage{float,caption}
\usepackage[dvipsnames]{xcolor}
\usepackage{tikz}
\usetikzlibrary{arrows.meta}

\usepackage{hyperref}
\usepackage[capitalize,nameinlink]{cleveref}
\hypersetup{
  colorlinks=true,
  citecolor=Magenta,
  linkcolor=NavyBlue,
  urlcolor=Purple,
  pdfpagemode=UseNone,
  pdfstartview=FitH,
  pdftitle={Optimal Mixing of Glauber Dynamics for Multi-spin Systems Near the Tree Uniqueness Threshold},
  pdfauthor={Mathews Boban, Xiaoyu Chen, Weiming Feng, Heng Guo, Jingcheng Liu, Kuikui Liu, Xiongxin Yang, Xinyuan Zhang}
}

\AddToHook{cmd/thebibliography/after}{%
  \addcontentsline{toc}{section}{\refname}%
  \setlength{\itemsep}{2pt plus 1pt minus 1pt}%
}

\theoremstyle{plain}
\newtheorem{theorem}{Theorem}[section]

\newtheorem{corollary}[theorem]{Corollary}
\newtheorem{lemma}[theorem]{Lemma}
\newtheorem{claim}[theorem]{Claim}
\newtheorem{fact}[theorem]{Fact}
\newtheorem{observation}[theorem]{Observation}

\theoremstyle{definition}
\newtheorem{definition}[theorem]{Definition}
\newtheorem{condition}[theorem]{Condition}

\theoremstyle{remark}
\newtheorem{remark}[theorem]{Remark}

\crefname{condition}{Condition}{Conditions}
\Crefname{condition}{Condition}{Conditions}
\Crefname{claim}{Claim}{Claims}
\Crefname{observation}{Observation}{Observations}
\Crefname{fact}{Fact}{Facts}

\def\*#1{\boldsymbol{#1}}
\def\+#1{\mathcal{#1}}
\def\!#1{\mathfrak{#1}}
\newcommand{\sigmab}{\*\sigma}
\def\R{{\mathbb{R}}}
\newcommand{\Law}{\mathsf{Law}}
\newcommand{\allone}{\mathbf{1}}
\newcommand{\id}{\mathsf{Id}}
\newcommand{\TV}{\mathsf{TV}}
\newcommand{\unif}{\mathsf{Unif}}
\newcommand{\defeq}{\coloneqq}
\newcommand{\eps}{\varepsilon}
\newcommand{\dif}{\,\mathrm{d}}
\newcommand{\e}{\mathrm{e}}

\newcommand*{\abs}[1]{\left|{#1}\right|}
\newcommand*{\norm}[1]{\left\|{#1}\right\|}
\newcommand*{\normu}[1]{{\left\|{#1}\right\|}_\mu}
\newcommand*{\ceil}[1]{\left\lceil{#1}\right\rceil}
\newcommand{\inner}[2]{{\left\langle #1, #2\right\rangle}_\mu}
\newcommand{\tp}[1]{\left(#1\right)}
\newcommand{\set}[1]{\left\{#1\right\}}

\DeclareMathOperator{\Tmix}{T_{\mathsf{mix}}}
\DeclareMathOperator{\KL}{KL}
\DeclareMathOperator{\cov}{Cov}
\DeclareMathOperator{\supp}{supp}
\DeclareMathOperator{\diag}{diag}

\newcommand{\autobrack}[1]{\mathchoice{\left[#1\right]}{[#1]}{[#1]}{[#1]}}
\newcommand{\oPr}{\mathbf{Pr}}
\newcommand{\oE}{\mathbb{E}}
\newcommand{\oVar}{\mathbf{Var}}
\newcommand{\oEnt}{\mathbf{Ent}}
\renewcommand{\Pr}[2][]{%
  \ifthenelse{\isempty{#1}}{\oPr\autobrack{#2}}{\oPr_{#1}\autobrack{#2}}%
}
\renewcommand{\E}[2][]{%
  \ifthenelse{\isempty{#1}}{\oE\autobrack{#2}}{\oE_{#1}\autobrack{#2}}%
}
\newcommand{\Var}[2][]{%
  \ifthenelse{\isempty{#1}}{\oVar\autobrack{#2}}{\oVar_{#1}\autobrack{#2}}%
}
\newcommand{\Ent}[2][]{%
  \ifthenelse{\isempty{#1}}{\oEnt\autobrack{#2}}{\oEnt_{#1}\autobrack{#2}}%
}

\title{Optimal Mixing of Glauber Dynamics for \\Multi-spin Systems Near the Tree Uniqueness Threshold}
\AddToHook{cmd/@maketitle/before}{}
\newcounter{mitAffiliation}
\author{%
  Mathews~Boban\thanks{University of Washington. Email: \texttt{matheb@cs.washington.edu}.} \quad
  Xiaoyu~Chen\thanks{Massachusetts Institute of Technology. Emails: \texttt{\{xiaoyu, liukui\}@mit.edu}.}%
  \setcounter{mitAffiliation}{\value{footnote}} \quad
  Weiming~Feng\thanks{The University of Hong Kong. Email: \texttt{wfeng@hku.hk}.} \quad
  Heng~Guo\thanks{University of Edinburgh. Email: \texttt{hguo@inf.ed.ac.uk}.}\\[0.4em]
  Jingcheng~Liu\thanks{Nanjing University. Email: \texttt{liu@nju.edu.cn}.} \quad
  Kuikui~Liu\footnotemark[\value{mitAffiliation}] \quad
  Xiongxin~Yang\thanks{University of California, Santa Barbara. Email: \texttt{xiongxinyang@ucsb.edu}.} \quad
  Xinyuan~Zhang\thanks{Georgia Institute of Technology. Email: \texttt{normalvra@gmail.com}.}%
}
\date{}

\begin{document}
\pagenumbering{roman}
\maketitle

\begin{abstract}
  We show optimal $O(n\log n)$ mixing time bounds, where $n$ is the number of vertices, for single-site
  Glauber dynamics in graphs of maximum degree $\Delta$ in the following settings:
  \begin{itemize}[leftmargin=*,topsep=6pt,itemsep=5pt,parsep=0pt,partopsep=0pt]
    \item for \emph{proper $q$-colorings} if $q\ge(1+\delta)\Delta$ for sufficiently large
      $\Delta\ge\Delta_0(\delta)$; and
    \item for the \emph{antiferromagnetic Potts model} with monochromatic edge weight $\beta\in[0,1]$ if
      $q\ge(1+\delta)(1-\beta)\Delta$ and $\Delta\ge\Delta_0(\beta,\delta)$ is sufficiently large.
  \end{itemize}
  Both thresholds are close to the tree-uniqueness threshold and almost sharp, since if $\Delta>q\ge3$
  for colorings, or $(1-\beta)\Delta>q\ge 3$ for the antiferromagnetic Potts model, sampling becomes
  $\NP$-hard, even in bipartite graphs (Galanis, Guo, He, \v Stefankovi\v c, Vigoda, 2026).
\end{abstract}

\newpage
\tableofcontents

\newpage
\pagenumbering{arabic}

\section{Introduction}

Let $G=(V,E)$ be an $n$-vertex graph of maximum degree $\Delta$, and let $q$ be a positive integer.
A proper $q$-coloring of $G$ assigns each vertex a color from $[q] = \{1,2,\ldots,q\}$ such that adjacent
vertices receive distinct colors.
We study uniform sampling of proper $q$-colorings of $G$, a central problem in Markov chain Monte Carlo,
approximate counting, and statistical physics.
A standard approach is the Glauber dynamics, a Markov chain that at each step selects a vertex uniformly
at random and recolors it with a color chosen uniformly from those not used by any of its neighbors.
For $q\ge\Delta+2$, the dynamics is ergodic and converges to the uniform distribution $\mu$ over proper
$q$-colorings~\cite{Jer95}.
A fundamental question, however, is how rapidly it converges.

The rate of convergence is measured by the mixing time $\Tmix(\varepsilon)$,
defined as the minimum number of steps after which the distribution of colorings is within total
variation distance $\varepsilon$ of $\mu$ for any initial coloring.
Jerrum~\cite{Jer95} proved that the Glauber dynamics mixes in polynomial time for $q>2\Delta$, and in
$O(n\log n)$ time for $q\ge(2+\delta)\Delta$ with any constant $\delta>0$.
Vigoda~\cite{Vig00} established polynomial-time mixing for $q>11\Delta/6$, and this ratio was
subsequently lowered slightly~\cite{CDMPP19,CV25}.
Spectral independence~\cite{ALO20,CGSV21,FGYZ22}, combined with entropy
factorization~\cite{CLV21,BCCPSV22}, later improved the mixing time in this regime to the optimal
$O(n\log n)$ when both $\Delta$ and $q$ are constant.
More recently, for sufficiently large $\Delta$, Li and Oveis Gharan~\cite{LO26} reduced this ratio to
approximately $1.741$, and Yang~\cite{Yan26} lowered it further to any constant above
$1+1/e\approx 1.368$.
Under additional structural assumptions, $(1+\delta)\Delta$ colors suffice on graphs of girth at least
$5$ with sufficiently large maximum degree~\cite{CL26b}, and $\Delta+3$ colors suffice on graphs of girth
at least $g_0(\Delta)$ for some constant $g_0(\Delta)$ depending only on $\Delta$~\cite{CLMM23} (see
also~\cite{DF03,HV03,DFHV13,JMV26} for further results on high-girth graphs).
It is conjectured that $q\ge\Delta+2$ suffices for polynomial-time mixing on every graph~\cite{Jer95}.

For every fixed $\delta>0$, we prove that $(1+\delta)\Delta$ colors
suffice for optimal mixing on every graph of sufficiently large maximum degree.

\begin{theorem}\label{thm:main}
  For every $\delta>0$, there exist constants $\Delta_0(\delta)$ and $C_\delta$ such that the following holds.
  For every graph $G$ with $n$ vertices and maximum degree $\Delta\ge\Delta_0(\delta)$, and every integer
  $q\ge(1+\delta)\Delta$, the Glauber dynamics for proper $q$-colorings of $G$ satisfies
  \begin{align*}
    \Tmix(\varepsilon)\le C_\delta\,n\log\frac{2n}{\varepsilon} \qquad \forall\,\varepsilon\in(0,1).
  \end{align*}
\end{theorem}

The bound on $q$ is within a factor of $1+\delta$ of the tree
uniqueness threshold $\Delta+1$~\cite{Jon02}.
The constant $C_\delta$ is independent of $q$ and $\Delta$.
For fixed error, the order $n\log n$ matches the lower bound of Hayes and Sinclair~\cite{HS07}
on bounded-degree graphs.
Our main result extends to the more general setting of list colorings.
In a list-coloring instance $(G,L)$, $G=(V,E)$ is an $n$-vertex simple graph with vertex degrees $d_v$
for $v\in V$, and each vertex $v\in V$ is assigned a color list $L(v)\subseteq[q]$.
A proper list coloring $\sigmab=(\sigma_v)_{v\in V}$ assigns each vertex a color $\sigma_v\in L(v)$ such
that $\sigma_u\ne\sigma_v$ for every edge $uv\in E$.
Let $\Omega$ denote the set of proper list colorings, and whenever $\Omega\ne\varnothing$, let $\mu$ be
the uniform distribution on $\Omega$.
Consider the following slack condition.

\begin{condition}[$(s,r)$-slack condition]\label{cond:slack}
  Fix $r\ge1$ and let $s>0$.
  We say a list-coloring instance is $(s,r)$-slack if
  \begin{align*}
    |L(v)|-d_v \ge s \ge \frac{q}{r} \qquad \forall v\in V.
  \end{align*}
\end{condition}

For ordinary $q$-colorings, every vertex has color list $[q]$, so $q\ge(1+\delta)\Delta$ means that the
slack $q-\Delta$ is at least a $\delta/(1+\delta)$ fraction of $q$.
The Glauber dynamics for list colorings picks a uniformly random vertex $v$ and recolors it with a
uniformly random color in $L(v)$ not used by any neighbor of $v$.

\begin{theorem}\label{thm:list-mixing}
  For every $r\ge1$, there exist constants $s_0(r)$ and $C_r$ such that the following holds.
  If a list-coloring instance $(G,L)$ with $n$ vertices satisfies the $(s,r)$-slack condition with
  $s\ge s_0(r)$, then the Glauber dynamics for proper list colorings of $(G,L)$ satisfies
  \begin{align*}
    \Tmix(\varepsilon)\le C_r\,n\log\frac{2n}{\varepsilon} \qquad \forall\,\varepsilon\in(0,1).
  \end{align*}
\end{theorem}

\Cref{thm:main} is an immediate corollary of \Cref{thm:list-mixing}.
Given $\delta>0$, set $r=1+1/\delta$ and $\Delta_0(\delta)=s_0(r)/\delta$.
Whenever $q\ge(1+\delta)\Delta$ and $\Delta\ge\Delta_0(\delta)$, letting $s=q-\Delta$ gives
$s\ge\delta\Delta\ge s_0(r)$ and $s\ge\frac{\delta}{1+\delta}q=q/r$.
Hence the ordinary $q$-coloring instance (with $L(v)=[q]$ for all $v\in V$) satisfies the $(s,r)$-slack
condition with $s\ge s_0(r)$.

Our next result concerns the antiferromagnetic Potts model, a natural generalization of proper $q$-colorings.
For $\beta\in[0,1]$, the $q$-state antiferromagnetic Potts model on $G$ with interaction parameter
$\beta$ is the distribution $\mu_\beta$ on $[q]^V$ defined by
\begin{align*}
  \mu_\beta(\sigmab)\propto\beta^{m(\sigmab)},
\end{align*}
where $m(\sigmab)=|\{uv\in E:\sigma_u=\sigma_v\}|$ is the number of monochromatic edges under $\sigmab$,
with the convention $0^0=1$.
At $\beta=0$, $\mu_0$ is uniform over all proper colorings. At $\beta=1$, $\mu_1$ is uniform on $[q]^V$.
In this setting, the Glauber dynamics selects a vertex $v\in V$ uniformly at random at each step and
assigns it color $c\in[q]$ with probability proportional to $\beta^{|\{u\in N(v):\sigma_u=c\}|}$,
where $N(v)$ denotes the neighborhood of $v$.

For $0<\beta<1$, the Gibbs measure on the infinite $\Delta$-regular
tree is unique if and only if $q\ge(1-\beta)\Delta$.
Bencs, de Boer, Buys, and Regts~\cite{BdBBR23} established this tree uniqueness
threshold for fixed $q\ge5$ and sufficiently large $\Delta$.
Wu, Xu, and Yang~\cite{WXY26} recently proved it for all $q,\Delta\ge2$.
Algorithmically, Chen and Liu~\cite{CL26b} showed that for any constant $\delta>0$, the Glauber dynamics
has spectral gap $\Omega_\delta(1/n)$ for $q\ge(1+\delta)(1-\beta)\Delta$ on graphs of girth at least $5$
with sufficiently large maximum degree.
For each fixed $\beta$, we remove the girth restriction and prove
optimal mixing in the same range of $q$.

\begin{theorem}\label{thm:potts-mixing}
  For every $\delta>0$, there is a constant $C_\delta$ such that
  for each $\beta\in[0,1]$ there is a threshold $\Delta_0(\beta,\delta)$ with the following property.
  If $G$ is an $n$-vertex graph of maximum degree $\Delta\ge\Delta_0(\beta,\delta)$
  and $q\ge(1+\delta)(1-\beta)\Delta$, then the Glauber dynamics for $\mu_\beta$ satisfies
  \begin{align*}
    \Tmix(\varepsilon)\le C_\delta\,n\log\frac{2n}{\varepsilon} \qquad \forall\,\varepsilon\in(0,1).
  \end{align*}
\end{theorem}

On the hardness side, recently, improving upon previous results \cite{GSV15}, Galanis, Guo, He,
\v{S}tefankovi\v{c}, and Vigoda~\cite{GGHSV26} showed that if $\Delta>q\ge3$ for colorings, or if
$(1-\beta)\Delta>q\ge 3$ for the antiferromagnetic Potts model, there is no \FPRAS{} for the partition
function, even on bipartite graphs, unless $\NP=\RP$.
Due to the standard counting-to-sampling reduction, these hardness results rule out efficient sampling as
well in the same settings assuming $\NP\neq\RP$.
Thus the thresholds in our \Cref{thm:main}, \Cref{thm:list-mixing}, and \Cref{thm:potts-mixing} are almost sharp.

\subsection*{AI Disclosure}

The main ideas were developed through extensive interaction with GPT 6 Astra.
We simplified and streamlined the arguments, aiming for a clean exposition.
Other AI tools were used in this process, including Claude Opus 5.5 and Gemini 4 Carbon.
While preparing this manuscript,
we became aware of a recent preprint by Shao and Shi~\cite{SS26},
which announces a formal proof in Lean~4 of Jerrum's conjecture on rapid mixing for graph colorings.

\section{Preliminaries}\label{sec:preliminaries}

\subsection{Notation}

\noindent\textbf{Graphs and configurations.}
For $G=(V,E)$, write $n=|V|$, $N_G(v)=\{u:u\sim v\}$, $d_v=|N_G(v)|$, and
$\Delta=\max_v d_v$. We omit the subscript $G$ when the graph is clear and write $G[U]$
for the subgraph induced by $U\subseteq V$.
We use bold letters for vectors, as in $\sigmab=(\sigma_v)_{v\in V}$, and letters such as
$\!a,\!b,\!c$ for colors in $[q]=\{1,\ldots,q\}$.
Write $\sigmab_U=(\sigma_u)_{u\in U}$, $\sigmab_{-v}=\sigmab_{V\setminus\{v\}}$, and
$\sigmab^{v\gets\!a}$ for the configuration obtained by setting the spin at $v$ to $\!a$.

\smallskip\noindent\textbf{Distributions and pinnings.}
For a distribution $\nu$ on configurations, $\supp(\nu)=\{\*x:\nu(\*x)>0\}$, and
$\nu_v(\!a)=\nu(\sigma_v=\!a)$ is the one-site marginal probability.
A pinning $\tau$ on $S\subseteq V$ is feasible if $\nu(\sigmab_S=\tau)>0$.
For $\sigmab\sim\nu$, the conditional distribution on the free sites $U=V\setminus S$ and its marginals are
\begin{align*}
  \nu^\tau &\defeq \Law(\sigmab_U\mid\sigmab_S=\tau), \qquad \nu_v^\tau(\!a)=\nu(\sigma_v=\!a\mid\sigmab_S=\tau) \quad(v\in U).
\end{align*}
For distributions on the same finite space, $\nu\ll\mu$ means $\supp(\nu)\subseteq\supp(\mu)$.

\smallskip\noindent\textbf{List colorings.}
The list $L(v)\subseteq[q]$ specifies the colors allowed at $v$.
Given the neighboring spins, the set of available colors, its size, and its mean under the uniform
distribution $\mu$ on proper list colorings are
\begin{align*}
  A_v(\sigmab_{-v}) &\defeq L(v)\setminus\{\sigma_u:u\sim v\}, \qquad k_v(\sigmab_{-v})\defeq |A_v(\sigmab_{-v})|, \qquad \bar k_v\defeq\E[\mu]{k_v}.
\end{align*}
We abbreviate the first two quantities to $A_v$ and $k_v$. Under $\mu$, the conditional distribution
of $\sigma_v$ given $\sigmab_{-v}$ is uniform on $A_v$.
For a color $\!c$, write $V_{\!c}=\{v:\!c\in L(v)\}$ for the vertices whose lists contain $\!c$
and $I_{\!c}=\{v:\sigma_v=\!c\}$ for its color class. Its membership indicators are
$X_v^{\!c}=X_{v,\!c}=\allone[\sigma_v=\!c]$, where $\allone[B]$ denotes the indicator of an event $B$.

\smallskip\noindent\textbf{Norms and inner products.}
We define the $\ell_p$ norm of a vector $\*x$ ($1\le p<\infty$) and the Euclidean
operator norm of a matrix $T$ by
\begin{align*}
  \norm{\*x}_p &\defeq \Bigl(\sum_i \abs{x_i}^p\Bigr)^{1/p}, \qquad \norm{T}_{2\to2}\defeq \sup_{\norm{\*x}_2=1}\norm{T\*x}_2.
\end{align*}
For real-valued functions $f,g$ on the support of a probability distribution $\mu$, we write
\begin{align*}
  \inner{f}{g} &\defeq \E[\mu]{fg}, \qquad \norm{f}_{\mu,p}\defeq \E[\mu]{\abs{f}^p}^{1/p}, \qquad \normu{f}\defeq\norm{f}_{\mu,2}.
\end{align*}

\smallskip\noindent\textbf{Inequalities.}
For self-adjoint operators, $A\preceq B$ means that $B-A$ is positive semidefinite.
For $a,b\ge0$, we write $a\lesssim_{r,a_0}b$ as shorthand for $a=O_{r,a_0}(b)$,
meaning that $a\le cb$ for some constant $c>0$ depending only on $r$ and $a_0$.

\subsection{Glauber dynamics}\label{sec:glauber-dynamics}

Throughout this subsection, let $V$ be a finite nonempty set of sites and let $\mu$ be a probability
distribution with support $\Omega\subseteq[q]^V$.

\begin{definition}[Glauber dynamics]\label{def:glauber-dynamics}
  From $\sigmab\in\Omega$, one step of Glauber dynamics proceeds as follows.
  \begin{itemize}[leftmargin=*,nosep]
    \item Choose $v$ uniformly from $V$.
    \item Draw $a\sim\mu(\cdot\mid\sigmab_{-v})$ and move to $\sigmab'=\sigmab^{v\gets a}$.
  \end{itemize}
\end{definition}

The transition matrix $P\in\R^{\Omega\times\Omega}$ has one row and one column for each configuration.
Its entry $P(\sigmab,\*\eta)$ is the probability that one step from $\sigmab$ gives $\*\eta$.
Since a step updates only one site, this entry is zero if the configurations differ at two or more sites.
Viewing $f\colon\Omega\to\R$ as a column vector, we have
\begin{align*}
  (Pf)(\sigmab) &= \sum_{\*\eta\in\Omega}P(\sigmab,\*\eta)f(\*\eta)=\E{f(\sigmab')\mid\sigmab}.
\end{align*}
Let $P_v$ be the transition matrix conditional on choosing site $v$. Then
\begin{align*}
  (P_vf)(\sigmab) &\defeq \E[\*\eta\sim\mu]{f(\*\eta)\mid\*\eta_{-v}=\sigmab_{-v}}, \qquad P=\frac1n\sum_{v\in V}P_v .
\end{align*}
For each $v$, the single-site Laplacian is $\+L_v\defeq\id-P_v$. Summing over $v$ gives the Laplacian of
the Glauber dynamics
\begin{align*}
  \+L &\defeq \sum_{v\in V}\+L_v=n(\id-P).
\end{align*}
The operator $-\+L$ is the generator of continuous-time Glauber dynamics with independent rate-one clocks
at the sites.

An operator $T$ is \emph{self-adjoint} in $L^2(\mu)$ if $\inner{Tf}{g}=\inner{f}{Tg}$ for all $f,g$.
A self-adjoint $T$ is \emph{positive semidefinite} if $\inner{f}{Tf}\ge0$ for all $f$.
Since $P_v$ takes conditional expectation given $\sigmab_{-v}$, it satisfies $P_v^2=P_v$, and conditioning gives
\begin{align*}
  \inner{P_v f}{g} &= \inner{P_v f}{P_v g}=\inner{f}{P_v g}.
\end{align*}
Thus $P_v$ projects orthogonally onto the functions of $\sigmab_{-v}$, and $\+L_v=\id-P_v$ projects onto
their orthogonal complement.
In particular, each $\+L_v$ is self-adjoint and positive semidefinite, as is their sum $\+L$.
Averaging $0\preceq P_v\preceq\id$ gives $0\preceq P\preceq\id$ (see also~\cite{DGU14}).

Since $\+L$ is self-adjoint, $L^2(\mu)$ has an orthonormal eigenbasis
$\phi_1,\ldots,\phi_m$ for $\+L$, where $m=|\Omega|$.
As $\+L\succeq0$ and $\+L\allone=0$, we may take $\phi_1=\allone$ and order the eigenvalues as
$0=\lambda_1\le\cdots\le\lambda_m$.
In this basis the \emph{Rayleigh quotient} of a nonzero $f=\sum_i b_i\phi_i$ is a weighted average of the
eigenvalues,
\begin{align*}
  \frac{\inner{f}{\+L f}}{\inner{f}{f}} &= \frac{\sum_i \lambda_i b_i^2}{\sum_i b_i^2}.
\end{align*}
If $f$ is orthogonal to $\phi_1,\ldots,\phi_{j-1}$, this average is at least $\lambda_j$,
with equality at $f=\phi_j$. In particular, orthogonality to $\phi_1=\allone$ means $\E[\mu]{f}=0$.
For $m\ge2$, the spectral gap is the second smallest eigenvalue $\lambda_2$.
Minimizing over centered functions gives
\begin{align*}
  \mathsf{gap}(\+L) &= \min_{\substack{f\ne0\\ \E[\mu]{f}=0}}
  \frac{\inner{f}{\+L f}}{\normu{f}^2}
  =n\bigl(1-\lambda_2(P)\bigr),
\end{align*}
where the last equality follows from $\+L=n(\id-P)$ and $\lambda_2(P)$ is the second largest eigenvalue of $P$.
Since each $\+L_v$ is an orthogonal projection, the Dirichlet form of $\+L$ satisfies
\begin{align}\label{eq:diri-def}
  \inner{f}{\+L f}
  &=\sum_{v\in V}\inner{f}{\+L_v f}
  =\sum_{v\in V}\normu{\+L_v f}^2
  =\sum_{v\in V}\E[\sigmab\sim\mu]{\Var[\mu]{f\mid\sigmab_{-v}}}.
\end{align}
Centering $f$ preserves its Dirichlet form and gives $\normu{f-\E[\mu]{f}}^2=\Var[\mu]{f}$.
The \emph{Poincar\'e constant} of $\mu$ is the smallest $a\ge0$ such that, for every $f:\Omega\to\R$,
\begin{align*}
  \Var[\mu]{f} &\le a\,\inner{f}{\+L f}.
\end{align*}
The Rayleigh characterization shows that the constant
equals $1/\mathsf{gap}(\+L)$.

\subsection{Concentration via Poincar\'e inequality}\label{sec:poincare-concentration}

\begin{restatable}{proposition}{PoincareConcentrationProp}\label{prop:poincare-concentration}
  Suppose that $\mu$ has Poincar\'e constant at most $a_0$, and let $f:\Omega\to\R$ satisfy
  \begin{align*}
    \abs{f(\sigmab)-f(\sigmab')} \le c_u \qquad \text{whenever } \sigmab,\sigmab'\in\Omega \text{ agree on } V\setminus\set{u},
  \end{align*}
  for some $\*c=(c_u)_{u\in V}\in\R_{\ge0}^V$.
  Then for every even $p\ge2$,
  \begin{align*}
    \E[\mu]{\abs{f-\E[\mu]{f}}} \le \sqrt{\Var[\mu]{f}} \le \sqrt{a_0}\,\norm{\*c}_2, \qquad \norm{f-\E[\mu]{f}}_{\mu,p} \le \sqrt{\tp{1+\frac{p^2}{4}}a_0}\,\norm{\*c}_2.
  \end{align*}
\end{restatable}

To prove \Cref{prop:poincare-concentration} for $p=2i$, we apply the Poincar\'e inequality to the test
function $\abs{f-\E[\mu]{f}}^i$, and combine the coordinatewise Lipschitz condition with the mean value
theorem and H\"older's inequality to control the $p$-th moment via the $(p-2)$-th moment; we defer the
details to \Cref{sec:poincare-concentration-proof}.

\begin{corollary}\label{prop:available-colors-concentration}
  For uniform proper list colorings $\mu$ of $(G,L)$ with Poincar\'e constant at most $a_0$, let
  $k_v=k_v(\sigmab_{-v})=\abs{L(v)\setminus\set{\sigma_u:u\sim v}}$ and $\bar k_v=\E[\mu]{k_v}$ for each
  $v\in V$.
  Then for every even $p\ge2$,
  \begin{align*}
    \E[\mu]{\abs{k_v-\bar k_v}} \le \sqrt{\Var[\mu]{k_v}} \le \sqrt{a_0 d_v}, \qquad \norm{k_v-\bar k_v}_{\mu,p} \le \sqrt{\tp{1+\frac{p^2}{4}}a_0 d_v}.
  \end{align*}
\end{corollary}

\begin{proof}
  Only recoloring a neighbor of $v$ can change $k_v(\sigmab_{-v})$, and then by at most $1$, so
  \Cref{prop:poincare-concentration} applies with $c_u=\allone[u\sim v]$ and $\norm{\*c}_2=\sqrt{d_v}$.
\end{proof}

\subsection{Weighted spectral independence}\label{sec:weighted-si}

Anari, Liu, and Oveis Gharan~\cite{ALO20} introduced spectral independence as a tool for proving rapid
mixing of Glauber dynamics.
We use a weight $C_i\ge 1$ for each coordinate $i\in V$ (cf.~\cite{AJKPV22}).
Let $\mu$ be a distribution on $\Omega\subseteq\prod_{i\in V}\Omega_i$ and write $\*C=(C_i)_{i\in V}$.
For $\sigmab\sim\mu$, let $\*X$ be the vector with entries
$X_{i,\!c}=\allone[\sigma_i=\!c]$ for $i\in V$ and $\!c\in\Omega_i$.

\begin{definition}[Weighted spectral independence]\label{def:weighted-si}
  The distribution $\mu$ is \emph{$\*C$-spectrally independent} if
  \begin{align*}
    \cov_\mu(\*X) &\preceq \diag_{i\in V,\,\!c\in\Omega_i}\bigl(C_i\mu_i(\!c)\bigr).
  \end{align*}
  When $C_i=C$ for all $i$, we simply say \emph{$C$-spectrally independent}.
\end{definition}

\begin{remark}
  The usual definition of spectral independence requires the bound to hold under every feasible pinning.
  Here we require it only for $\mu$ itself.
\end{remark}

The proposition below presents equivalent formulations of spectral independence.
\begin{restatable}{proposition}{WeightedSIProp}\label{prop:weighted-si}
  For $\*C\in\R_{\ge 1}^V$, set $w_i=C_i^{-1}$ and $\overline w=\sum_{i\in V}w_i$.
  The following are equivalent.
  \begin{enumerate}[label=\textup{(\arabic*)},leftmargin=*]
    \item $\mu$ is $\*C$-spectrally independent.
    \item\label{itm:weighted-si-conditional-variance} Every $g\colon\Omega\to\R$ satisfies
      \begin{align*}
        (\overline w-1)\Var[\mu]{g} &\le \sum_{i\in V}w_i\,\E[\sigmab\sim\mu]{\Var[\mu]{g\mid\sigma_i}}.
      \end{align*}
    \item\label{itm:weighted-si-additive-variance} For all $f_i\colon\Omega_i\to\R$, the sum
      $F=\sum_{i\in V}f_i(\sigma_i)$ satisfies
      \begin{align*}
        \Var[\mu]{F} &\le \sum_{i\in V} C_i\Var[\mu_i]{f_i}.
      \end{align*}
  \end{enumerate}
\end{restatable}

The proof of \Cref{prop:weighted-si} follows the standard equivalence between spectral independence and
variance contraction of the $n\leftrightarrow 1$ down-up walk (see, e.g.,~\cite{ALO20,AJKPV22,CE22}),
with the down step modified to sample site $i$ with probability proportional to $w_i$; we defer the
details to \Cref{sec:weighted-si-proof}.

\subsection{Approximate tensorization of entropy}\label{sec:at}
For $f:\Omega\to\R_{\ge0}$, the \emph{entropy} of $f$ under $\mu$ is
\begin{align*}
  \Ent[\mu]{f}\defeq\E[\mu]{f\log f}-\E[\mu]{f}\log\E[\mu]{f},
\end{align*}
with the convention $0\log0=0$, and $\Ent[\mu]{f\mid\sigmab_{-v}}$ is the entropy of $f$ under the
conditional distribution of $\mu$ given $\sigmab_{-v}$.
For $\nu\ll\mu$, the relative entropy (Kullback--Leibler divergence) is
\begin{align*}
  \KL(\nu\Vert\mu)\defeq \sum_{\sigmab\in\supp(\nu)}\nu(\sigmab)\log\frac{\nu(\sigmab)}{\mu(\sigmab)}.
\end{align*}
If $\E[\mu]{f}>0$ and $\nu=f\mu/\E[\mu]{f}$, then
$\Ent[\mu]{f}=\E[\mu]{f}\,\KL(\nu\Vert\mu)$.

Approximate tensorization of entropy~\cite{CMT15} is the entropic counterpart of the Poincar\'e
inequality in \Cref{sec:glauber-dynamics}.
It replaces the variance of $f$ by its entropy, and each expected conditional variance
$\E[\sigmab\sim\mu]{\Var[\mu]{f\mid\sigmab_{-v}}}$ by the expected conditional entropy removed by
resampling the single site $v$.

\begin{definition}[Approximate tensorization of entropy]\label{def:AT}
  The \emph{approximate tensorization constant} of $\mu$ is the least $C\ge0$ such that
  every $f:\Omega\to\R_{\ge0}$ satisfies
  \begin{align*}
    \Ent[\mu]{f} &\le C\sum_{v\in V}\E[\sigmab\sim\mu]{\Ent[\mu]{f\mid\sigmab_{-v}}}.
  \end{align*}
\end{definition}

\section{Technical Overview}\label{sec:technical-overview}

We first state the Poincar\'e inequalities for list colorings and the antiferromagnetic Potts model.

\begin{restatable}{theorem}{ListColoringATV}\label{thm:lists}
  For every $r\ge1$,
  there exist constants $s_0(r)$ and $a_r$ with the following property.
  If a list-coloring instance $(G,L)$ satisfies the $(s,r)$-slack condition with $s\ge s_0(r)$,
  then its uniform distribution $\mu$ satisfies
  \begin{align}\label{eq:list-poincare}
    \Var[\mu]{g} &\le a_r\sum_{v\in V}\E[\*\sigma\sim\mu]{\Var[\mu]{g\mid\*\sigma_{-v}}}
    \qquad \forall g\colon\Omega\to\R .
  \end{align}
\end{restatable}

\begin{remark}\label{rem:ordinary-colorings}
  For ordinary $q$-colorings with $q\ge(1+\delta)\Delta$, take $r=1+1/\delta$ and $s=q-\Delta$.
  Since $s\ge\delta\Delta$, \Cref{thm:lists} gives~\eqref{eq:list-poincare} for all sufficiently large
  $\Delta$ depending only on $\delta$.
\end{remark}

\begin{theorem}\label{thm:potts-poincare}
  For every $\delta>0$, there is a constant $a_\delta$ such that
  for each $\beta\in[0,1]$ there is a threshold $\Delta_0(\beta,\delta)$ with the following property.
  Suppose $\Delta\ge\Delta_0(\beta,\delta)$ and $q\ge(1+\delta)(1-\beta)\Delta$.
  Under any feasible pinning of $\mu_\beta$, the distribution $\nu$
  on the free vertices $U$ satisfies
  \begin{align*}
    \Var[\nu]{g} &\le a_\delta\sum_{v\in U}\E[\sigmab\sim\nu]{\Var[\nu]{g\mid\*\sigma_{-v}}} \qquad \forall g\colon\supp(\nu)\to\R .
  \end{align*}
\end{theorem}

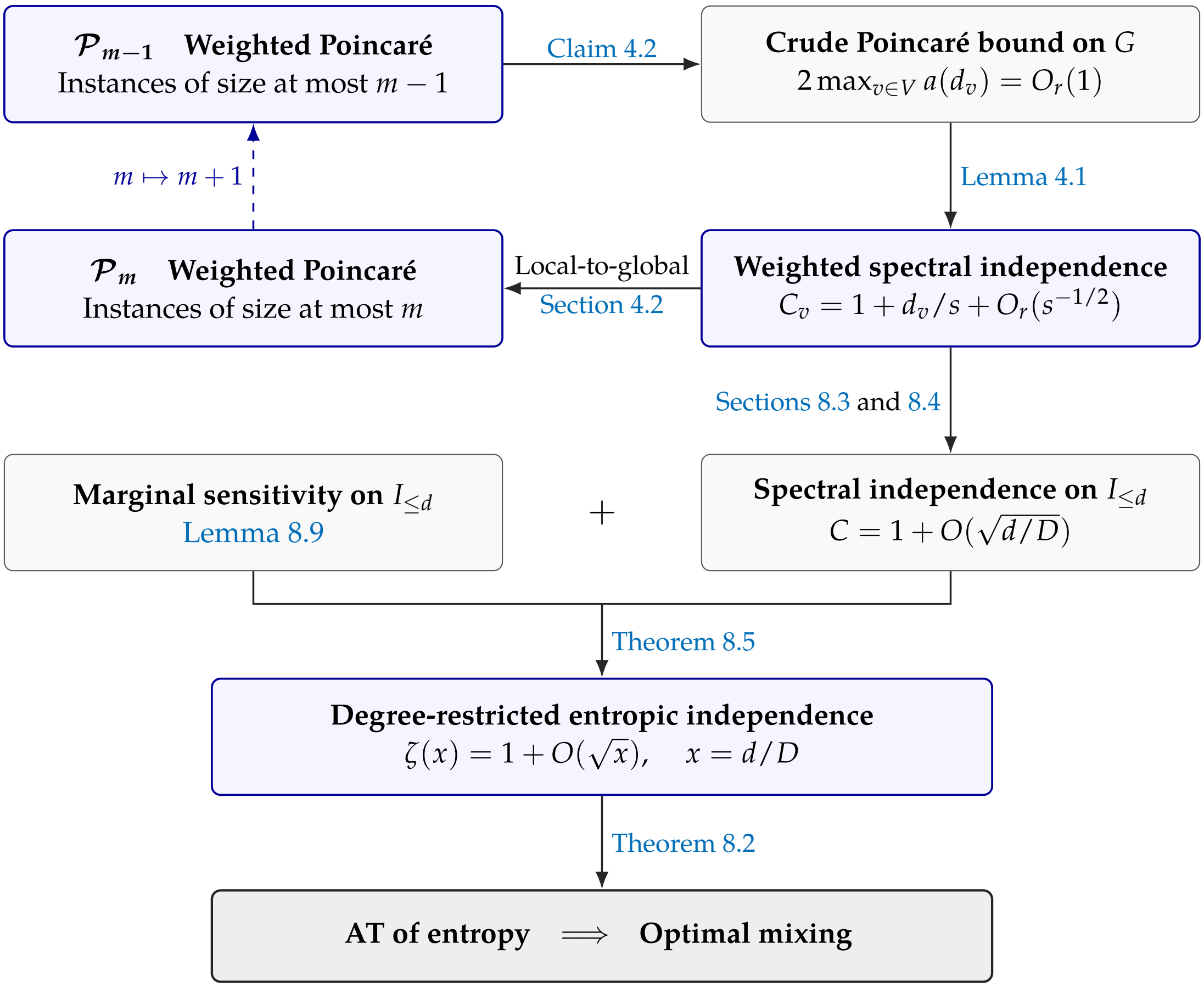
\begin{figure}[!t]
  \centering
  \begin{tikzpicture}[
    x=1mm, y=1mm, font=\small,
    box/.style={draw=black!65, fill=gray!5, rounded corners=3pt, align=center,
      minimum height=14mm, minimum width=60mm, inner xsep=3pt, inner ysep=3pt},
    key/.style={box, draw=blue!60!black, fill=blue!4, line width=.7pt},
    note/.style={font=\footnotesize, align=center, inner sep=1pt},
    wire/.style={draw=black!85, line width=.65pt},
    flow/.style={wire, -{Latex[length=2.1mm,width=1.6mm]}},
  ]
    \node[key] (ih) at (-42,0) {
      $\boldsymbol{\mathcal P_{m-1}}$\quad\textbf{Weighted Poincar\'e}\\[1pt]
      Instances of size at most $m-1$
    };
    \node[box] (rough) at (42,0) {
      \textbf{Crude Poincar\'e bound on $G$}\\[1pt]
      $2\max_{v\in V}a(d_v)=O_r(1)$
    };
    \node[key] (sharp) at (42,-27) {
      \textbf{Weighted spectral independence}\\[1pt]
      $C_v=1+d_v/s+O_r(s^{-1/2})$
    };
    \node[key] (closed) at (-42,-27) {
      $\boldsymbol{\mathcal P_m}$\quad\textbf{Weighted Poincar\'e}\\[1pt]
      Instances of size at most $m$
    };
    \draw[flow] (ih) -- node[above=1pt,note] {\Cref{clm:edge-poincare}} (rough);
    \draw[flow] (rough) -- node[right=2pt,note] {\Cref{lem:additive-variance}} (sharp);
    \draw[flow] (sharp) -- node[above=1pt,note] {Local-to-global}
      node[below=1pt,note] {\Cref{sec:poincare-list-coloring}} (closed);
    \draw[flow,draw=blue!60!black,dashed] (closed) --
      node[left=2pt,note,text=blue!60!black] {$m\mapsto m+1$} (ih);

    \node[box] (low) at (42,-54) {
      \textbf{Spectral independence on $I_{\le d}$}\\[1pt]
      $C=1+O(\sqrt{d/D})$
    };
    \draw[flow] (sharp) -- node[left=2pt,note]
      {\Cref{sec:list-coloring-sensitivity,sec:potts-optimal-mixing}} (low);
    \node[box] (sensitivity) at (-42,-54) {
      \textbf{Marginal sensitivity on $I_{\le d}$}\\[1pt]
      \Cref{lem:list-marginal-sensitivity}
    };
    \node at (0,-54) {\large $+$};
    \node[key,minimum width=94mm] (ei) at (0,-81) {
      \textbf{Degree-restricted entropic independence}\\[1pt]
      $\zeta(x)=1+O(\sqrt{x})$, $\quad x=d/D$
    };
    \draw[wire] (sensitivity.south) -- (-42,-65) -- (42,-65) -- (low.south);
    \draw[flow] (0,-65) -- node[right=2pt,note] {\Cref{thm:var-to-EI}} (ei);
    \node[box,draw=black!85,fill=gray!13,line width=.8pt,
      minimum width=94mm,minimum height=11mm] (mix) at (0,-105) {
      \textbf{AT of entropy}\quad$\Longrightarrow$\quad\textbf{Optimal mixing}
    };
    \draw[flow] (ei) -- node[right=2pt,note] {\Cref{thm:scan-EI-to-AT}} (mix);
  \end{tikzpicture}
  \caption{Proof of \Cref{thm:list-mixing,thm:potts-mixing}.
    The induction runs clockwise with $m=|V|+|E|$.
    After pinning, $I_{\le d}$ consists of the free vertices of degree at most $d$.
    We take $D=q$ for list colorings and $D=\Delta$ for the Potts model.
    AT denotes approximate tensorization.}
  \label{fig:proof-overview}
\end{figure}

We prove \Cref{thm:lists} by induction using a stronger induction hypothesis.
We use a degree-dependent Poincar\'e inequality on smaller instances to sharpen spectral independence at
each vertex.
A weighted local-to-global argument then recovers the same Poincar\'e inequality on the current instance.
We prove \Cref{thm:potts-poincare} in \Cref{sec:potts-proof}.
\Cref{fig:proof-overview} shows how the same weighted spectral independence bound enters both the
induction and the entropy argument.

\paragraph{A stronger induction hypothesis.}
We prove the following weighted Poincar\'e inequality by induction on $|V|+|E|$.
For $\mu$ as in \Cref{thm:lists} and every $g\colon\Omega\to\R$, we have
\begin{align*}
  \Var[\mu]{g} &\le \sum_{v\in V}a(d_v)\,\E[\sigmab\sim\mu]{\Var[\mu]{g\mid\sigmab_{-v}}}.
\end{align*}
Here $d_v$ is the degree of $v$, and the weights satisfy $a(0)=1$ and $a(d_v)$ is bounded by a constant
depending only on $r$.

For nonempty graphs, we apply the induction hypothesis to $G-e$ for an edge $e\in E$.
Restoring $e$ costs at most a factor of two (\Cref{clm:edge-poincare}), giving a crude Poincar\'e bound on $G$.
A direct application of the universality theorem for spectral independence~\cite{AJKPV24} gives the same
potentially large constant at every vertex.
By exploiting the structure of proper list colorings, we obtain a sharper weighted spectral independence
bound with $C_v=1+d_v/s+O_{r,a_0}(s^{-1/2})$ at each nonisolated vertex $v$
(\Cref{lem:additive-variance}).

We use this spectral independence bound to close the induction via a weighted local-to-global argument
(\Cref{sec:poincare-list-coloring}).
For each $u\in V$, we condition on $\sigma_u$ and apply the induction hypothesis to the resulting
instance on $G-u$.
Whenever $u$ is a neighbor of $v$, the weight at $v$ drops from $a(d_v)$ to $a(d_v-1)$.
We choose $a(d)$ so that, when we sum over $u$ with weights $1/C_u$, the combined decrease over all $d_v$
neighbors offsets the excess $C_v-1$.
Our recursion for the vertex weights resembles the diagonal matrix recursions for list
colorings~\cite{ALO21} and line-graph colorings~\cite{WZZ24}.

\paragraph{The spectral independence bootstrap.}
We use two localization schemes~\cite{CE22} to sharpen spectral independence.
Recalling \Cref{prop:weighted-si}, we need to bound the variance of additive functions
$F(\sigmab)=\sum_vf_v(\sigma_v)$.
We may assume that each $f_v$ has mean zero under $\mu_v$,
and write $F=\sum_{\!c}F_{\!c}$, where $F_{\!c}$ is the sum of $f_v(\!c)$ over vertices $v$ colored $\!c$.
The colorwise tensorization of entropy of Wang, Yoshida, and Zhang~\cite{WYZ26} suggests revealing a
uniformly chosen color class.
This inspires the following variance bound for list colorings.
\begin{align*}
  \Var[\mu]{F}
  &\le \bigl(1+O_{r,a_0}(s^{-1})\bigr)\sum_{\!c}\Var[\mu]{F_{\!c}}.
    \tag{by \eqref{eq:variance-by-color}}
\end{align*}

To bound $\Var[\mu]{F_{\!c}}$ for each fixed color $\!c$, we interpret Yang's construction of the hidden
hardcore model~\cite{Yan26} as a localization scheme and extend it by one step of field
dynamics~\cite{CFYZ21}.
The original hidden hardcore model erases $\!c$ by independently recoloring each vertex of
$I_{\!c} =\{v\in V_{\!c}: \sigma_v = \!c\}$ with a uniformly chosen available alternative.
Given the resulting coloring $\*\tau$, $I_{\!c}$ follows the \emph{hidden hardcore model} with activities
$1/(k_v(\*\tau_{-v})-1)$, where $k_v(\*\tau_{-v})$ counts the colors available at $v$ in $\*\tau$.

For ordinary colorings, Yang's analysis~\cite{Yan26} applies the hardcore uniqueness criterion using the
worst-case bound $k_v(\*\tau_{-v})\ge q-\Delta$, leading to the $1+1/e$ threshold for $q/\Delta$.
Our new ingredient is a step of field dynamics that tunes the external field by replacing
$k_v(\*\tau_{-v})$ in each free vertex's activity with the mean number of available colors under $\mu$.
Specifically, we reveal selected membership indicators, which together with $\*\tau$ form the observation
$O_{\!c}$.
One may view $O_{\!c}$ as a noisy observation of $I_{\!c}$.
Given $O_{\!c}$, the posterior distribution of $I_{\!c}$ on the free vertices is the \emph{ideal hidden
hardcore model}.
\begin{align*}
  \Pr{I_{\!c}=I\mid O_{\!c}}&\propto \prod_{v\in I}\frac{1}{\bar k_v-1} \qquad\text{for independent sets $I\subseteq V_{\!c}$ consistent with $O_{\!c}$.}
\end{align*}
Here $\bar k_v=\E[\sigmab\sim\mu]{k_v(\sigmab_{-v})}$ is the mean count under the original distribution $\mu$.
Write $\oE_{\!c}$ and $\oVar_{\!c}$ for expectation and variance under the joint distribution of
$(\sigmab,O_{\!c})$.
We show that the two steps together preserve most of the variance of $F_{\!c}$ on average.
\begin{align*}
  \Var[\mu]{F_{\!c}}
  &\le \bigl(1+O_{r,a_0}(s^{-1/2})\bigr)\E[\!c]{\Var[\!c]{F_{\!c}\mid O_{\!c}}}.
    \tag{by \eqref{eq:color-variance-conservation}}
\end{align*}

For each fixed observation $O_{\!c}$, we analyze the ideal hidden hardcore model using an auxiliary Markov chain.
We call this chain \emph{field-flip dynamics} (\Cref{def:field-flip}) because it combines \emph{Kempe
flips} with \emph{field dynamics}.
By path coupling, we establish a one-step Wasserstein bound (\Cref{lem:ff-coupling}), which yields
coupling independence (\Cref{lem:ideal-hidden-ci}) via the argument of Chen et al.~\cite{CFGZZ25}.
The standard implication from coupling independence to spectral independence then gives, for every
feasible $O_{\!c}$,
\begin{align*}
  \Var[\!c]{F_{\!c}\mid O_{\!c}} &\le \bigl(1+O_{r,a_0}(s^{-1/2})\bigr)\sum_{v\in V_{\!c}}\left(1+\frac{d_v}{s}\right) \Var[\!c]{f_v(\!c)\allone[v\in I_{\!c}]\mid O_{\!c}}.
\end{align*}
Averaging over $O_{\!c}$ and summing over colors, we bound the contribution of each vertex using the fact
that $\sum_{\!c} f_v(\!c)^2\mu_v(\!c)=\Var[\mu_v]{f_v}$.
Isolated vertices contribute exactly their one-site variances by independence.
Combining the three bounds on the remaining graph gives the refined spectral
independence bound in \Cref{lem:additive-variance}.
\begin{align}\label{eq:overview-refined-si}
  \Var[\mu]{F}
  &\le \sum_{v\in V}\left(1+\frac{d_v}{s}+O_{r,a_0}(s^{-1/2})\allone[d_v>0]\right)\Var[\mu_v]{f_v}.
\end{align}

\paragraph{The extended Bochner method.}
Several of our proofs rely on the same principle, which we highlight here.
Inspired by Stein's method for Markov chains~\cite{BN19}, we reduce approximate conservation of variance
to a Bochner-type sum-of-squares inequality.
For $X\sim\mu$ on a finite set $\Omega$ and an observation $O\sim\nu$, the posterior distributions
$\mu^o=\Law(X\mid O=o)$ satisfy $\mu=\mathbb E_{o\sim\nu}\,\mu^o$.

Consider an irreducible Markov chain with stationary distribution $\mu$ and, for each $o$, a chain with
stationary distribution $\mu^o$.
Write $\mathsf L$ and $\mathsf L^o$ for their Laplacians.
For $0\le b<1$, \Cref{lem:localisation-variance-comparison} shows that
$\E[o\sim\nu]{\Var[\mu^o]{F}}\ge(1-b)\Var[\mu]{F}$ holds for every $F$ if and only if we can choose these
chains so that, for every $h\colon\Omega\to\R$,
\begin{align*}
  \E[X,O]{\bigl((\mathsf L-\mathsf L^O)h\bigr)^2}
  &\le b\normu{\mathsf Lh}^2.
    \tag*{\eqref{eq:observation-laplacian-comparison}}
\end{align*}
For a fixed $F$, it suffices to verify~\eqref{eq:observation-laplacian-comparison} for the centered
solution of $\mathsf Lh=F-\E[\mu]{F}$.

This approach generalizes the classical Bochner method.
For Glauber dynamics, we expand the squares in~\eqref{eq:observation-laplacian-comparison} and control
the cross terms between single-site updates.
For irreducible Glauber dynamics, fix $0<\kappa\le n$, choose $v$ uniformly
and independently of $\sigmab$, and take $O=(v,\sigmab_{-v})$,
$\mathsf L=\+L$, $\mathsf L^O=\kappa\+L_v$, and $b=1-\kappa/n$.
Then~\eqref{eq:observation-laplacian-comparison} reduces to the usual Bochner
criterion $\+L^2\succeq\kappa\+L$ for a spectral gap of at least $\kappa$.

We use the same criterion to decouple color classes~\eqref{eq:variance-by-color}, bound the variance lost
under erasure and field dynamics~\eqref{eq:color-variance-conservation}, and reduce the Potts model to
list coloring (\Cref{sec:potts-proof}).
The extended Bochner method seems quite general and may be of independent interest.

\paragraph{Approximate tensorization of entropy.}
Following a proof strategy similar to that of Chen et~al.~\cite{CFYZ22}, we use marginal sensitivity
(\Cref{cond:sensitivity}) to lift spectral independence to entropic independence
(\Cref{thm:var-to-EI}). Applying this result to our weighted spectral independence bounds
yields \emph{degree-restricted entropic independence} for both list colorings and the
antiferromagnetic Potts model.
Specifically, for every feasible pinning $\tau$, every $1\le d\le D$, and every $\nu\ll\mu^\tau$,
\begin{align*}
  \sum_{v\in I_{\le d}}\KL\tp{\nu_v\Vert\mu^\tau_v} &\le \zeta(d/D)\KL\tp{\nu\Vert\mu^\tau}, \qquad \zeta(x)=1+O(\sqrt{x}).
\end{align*}
Here $I_{\le d}$ consists of the free vertices of degree at most $d$ after pinning,
with $D=q$ for list colorings and $D=\Delta$ for the Potts model.

To exploit the sharper entropic independence bound at low degrees, we use a localization
scheme that gradually lowers the degree threshold.
We assign each vertex an independent uniform time $t\in[0,1]$ and reveal its spin
at that time only if it has at most $4D(1-t)^{1/4}$ unrevealed neighbors.
Following~\cite{CE22,CCYZ25}, we use degree-restricted entropic independence to bound
the rate at which the expected conditional entropy decreases.
Gr\"onwall's inequality and exact tensorization over isolated vertices then yield
approximate tensorization of entropy (\Cref{thm:scan-EI-to-AT}), which in turn gives
optimal mixing (\Cref{lem:cover-mixing}).

\section{Approximate Tensorization of Variance}\label{sec:variance}

\subsection{The degree-dependent induction hypothesis}\label{sec:variance-overview}

\Cref{thm:lists} asks for a Poincar\'e constant depending only on $r$. We prove by induction on $|V|+|E|$
that every $g\colon\Omega\to\R$ satisfies a degree-dependent Poincar\'e inequality:
\begin{align*}
  \Var[\mu]{g} &\le \sum_{v\in V} a(d_v)\,\E[\sigmab\sim\mu]{\Var[\mu]{g\mid\sigmab_{-v}}}.
\end{align*}
Keeping the degree $d_v$ in the induction hypothesis lets us exploit the fact that pinning a neighbor of
$v$ lowers $d_v$ by one.
On an edgeless graph, the variance tensorizes with constant one, giving the base case $a(0)=1$.

For a graph with an edge $e$, we first apply the induction hypothesis to $G-e$.
Restoring $e$ costs a factor of two in the Poincar\'e inequality (\Cref{clm:edge-poincare}).
We then use this crude bound on $G$ to derive a sharp bound on spectral independence.

\Needspace{5\baselineskip}
\begin{lemma}\label{lem:additive-variance}
  Fix $r,a_0\ge 1$. For all sufficiently large $s$ in terms of $r$ and $a_0$, there exists
  $0\le \eps_s=O_{r,a_0}(s^{-1/2})$ with the following property.
  If a list-coloring instance $(G,L)$ satisfies the $(s,r)$-slack condition and its uniform distribution $\mu$
  has Poincar\'e constant at most $a_0$, then $\mu$ is $\*C$-spectrally independent, where
  $C_v=1+d_v/s+\eps_s\allone[d_v>0]$ for each $v\in V$.
\end{lemma}

We use this spectral independence bound to close the induction via a weighted version of the standard
local-to-global argument~\cite{AL20,AJKPV21}.
The proof of \Cref{lem:additive-variance} is deferred to \Cref{sec:si-bootstrap}.

\subsection{Poincar\'e inequality from spectral independence}\label{sec:poincare-list-coloring}

We restate \Cref{thm:lists} for convenience and then prove it by induction on $|V|+|E|$.
\ListColoringATV*

\begin{proof}
  Set $a_0=10\e^{(r+1)r}$.
  We take $s$ sufficiently large in terms of $r$ throughout the proof, and this determines $s_0(r)$.
  In particular, $s+1\ge 2a_0$, which is used in the proof of \Cref{clm:edge-poincare}, and $s$ is large
  enough for \Cref{lem:additive-variance} to give $\eps_s=O_r(s^{-1/2})$.
  Write $C(d)\defeq 1+d/s+\eps_s\allone[d>0]$ and $C_{\max}\defeq\max_{0\le d\le rs}C(d)$.
  Define the weight at degree $d$ by
  \begin{align*}
    a(0)&=1,\qquad a(d)=\prod_{j=1}^{d}\left[1-C_{\max}\left(\frac1s+\frac{\eps_s}{j}\right)\right]^{-1} \qquad(d\ge1).
  \end{align*}
  For $s$ large enough that $C_{\max}(1/s+\eps_s)<1$, every bracket lies in $(0,1)$, so every factor of
  the product exceeds $1$.
  Hence $a(d)$ is well defined, $a(d)\ge1$, and $a$ is nondecreasing in $d$.

  We prove that for every instance satisfying the $(s,r)$-slack condition,
  its uniform distribution $\mu$ satisfies the degree-weighted bound
  \begin{align}\label{eq:degree-list-poincare}
    \Var[\mu]{g}&\le\sum_{v\in V} a\bigl(d_v\bigr)
    \E[\sigmab\sim\mu]{\Var[\mu]{g\mid\*\sigma_{-v}}}
    \qquad \forall g\colon\Omega\to\R.
  \end{align}
  The choice of the weights $a(d)$ comes from the local-to-global step below, which combines
  \Cref{lem:additive-variance} with \Cref{prop:weighted-si}\ref{itm:weighted-si-conditional-variance}.
  In every instance satisfying the $(s,r)$-slack condition, each vertex $v$ has $d_v\le|L(v)|-s<q\le rs$,
  so only degrees $0\le d\le rs$ occur.
  Since $d\le rs$, $C_{\max}=1+r+o(1)$, and $\eps_s\log s\to0$ as $s\to\infty$,
  we have
  \begin{align*}
    \log a(d)=(1+o(1))C_{\max}\tp{\frac{d}{s}+\eps_s\sum_{j=1}^d \frac{1}{j}}\le (r+1)r+o(1).
  \end{align*}
  Hence, for all sufficiently large $s$, we have $a(d)\le a_0/2$ for all $0\le d\le rs$
  (here $a_0$ is the input to \Cref{lem:additive-variance} fixed above, not to be confused with $a(0)=1$).
  Consequently, once~\eqref{eq:degree-list-poincare} is established,
  \eqref{eq:list-poincare} follows directly with $a_r=a_0/2$.

  We prove \eqref{eq:degree-list-poincare} by induction on $\abs{V}+\abs{E}$.

  \paragraph{Base case.}
  If $G$ is edgeless,
  then $\mu$ is the product of the uniform distributions on the lists $L(v)$.
  Since $d_v=0$ for every $v$, the desired bound with $a(0)=1$ follows from the Efron--Stein inequality.

  \paragraph{Inductive case.}

  The induction hypothesis is that,
  for every graph $H$ with $\abs{V(H)}+\abs{E(H)}<\abs{V}+\abs{E}$,
  the uniform distribution $\nu$ of every list-coloring instance on $H$ satisfying the $(s,r)$-slack
  condition satisfies
  \begin{align}\label{eq:inductive-degree-list-poincare}
    \Var[\nu]{g}&\le\sum_{v\in V(H)} a\bigl(d_H(v)\bigr)
    \E[\sigmab\sim\nu]{\Var[\nu]{g\mid\*\sigma_{-v}}}
    \qquad \forall g\colon\supp(\nu)\to\R.
  \end{align}

  The following claim gives a crude bound.
  It shows that if~\eqref{eq:inductive-degree-list-poincare} holds on $G-uv$ for an edge $uv\in E$,
  then it also holds on $G$ up to a factor of $2$.
  The proof, deferred to \Cref{sec:edge-poincare-proof},
  is a standard Markov chain comparison argument that applies~\eqref{eq:inductive-degree-list-poincare}
  on $G-uv$ to the test function $\widetilde g=(g-\E[\mu]{g})\allone_{\set{\sigma_u\ne\sigma_v}}$.

  \begin{restatable}{claim}{EdgePoincareClaim}\label{clm:edge-poincare}
    In the setting of the proof of \Cref{thm:lists}, fix $uv\in E$ and view $\mu$ as a probability
    measure on $[q]^V$.
    If \eqref{eq:inductive-degree-list-poincare} holds on $G-uv$, then
    \begin{align*}
      \Var[\mu]{g}&\le 2\sum_{i\in V}a(d_G(i))\E[\sigmab\sim\mu]{\Var[\mu]{g\mid\*\sigma_{-i}}} \qquad \forall g\colon[q]^V\to\R.
    \end{align*}
  \end{restatable}

  Since $\abs{E}\ge1$, $G$ has an edge.
  Deleting it yields an instance with $\abs{V}+\abs{E}-1$ vertices and edges in total, which still
  satisfies the $(s,r)$-slack condition because deleting an edge does not decrease any $|L(x)|-d_x$.
  So the induction hypothesis~\eqref{eq:inductive-degree-list-poincare} holds on this instance, and
  \Cref{clm:edge-poincare} applies to this edge.
  Recall that $2a(d_u)\le a_0$ for every $u$,
  so \Cref{clm:edge-poincare} bounds the Poincar\'e constant of $\mu$ by $a_0$.
  Put $w_u=1/C(d_u)$ and $\overline w=\sum_u w_u$.
  Since $G$ has an edge, $n=\abs{V}\ge2$.
  For large $s$, every $u$ satisfies $C(d_u)\le 1+(n-1)/s+\eps_s<n$ because $d_u\le n-1$.
  Hence $w_u>1/n$ for every $u$, and $\overline w>1$.
  Applying \Cref{prop:weighted-si}\ref{itm:weighted-si-conditional-variance} to the spectral independence
  bound in \Cref{lem:additive-variance} yields, for every $g\colon\Omega\to\R$,
  \begin{align*}
    (\overline w-1)\Var[\mu]{g} &\le \sum_{u\in V} w_u\E[\sigmab\sim\mu]{\Var[\mu]{g\mid\sigma_u}}.
  \end{align*}
  Pinning $u$ removes one incident edge and at most one list color at each neighbor,
  so $G-u$ still satisfies the $(s,r)$-slack condition.
  For each fixed $\sigma_u$,
  apply the induction hypothesis~\eqref{eq:inductive-degree-list-poincare} to the conditional
  distribution on $G-u$.
  Since $\*\sigma_{-v}$ includes $\sigma_u$
  for $v\ne u$, this gives
  \begin{align*}
    \Var[\mu]{g\mid\sigma_u} &\le\sum_{v\ne u}a\bigl(d_v-\allone[u\sim v]\bigr) \E[\sigmab\sim\mu]{\Var[\mu]{g\mid\*\sigma_{-v}}\mid\sigma_u}.
  \end{align*}
  Averaging over $\sigma_u$ turns each conditional expectation on the right into
  $\E[\sigmab\sim\mu]{\Var[\mu]{g\mid\*\sigma_{-v}}}$. Sum with weights $w_u$ and collect terms for each $v$.
  The indices $u\ne v$ have total weight $\overline w-w_v$, and only the
  neighbors of $v$ lower its degree by one. Thus
  \begin{align*}
    &(\overline w-1)\Var[\mu]{g}\\
    &\quad\le\sum_{u\in V} w_u\sum_{v\ne u}a\bigl(d_v-\allone[u\sim v]\bigr)\E[\sigmab\sim\mu]{\Var[\mu]{g\mid\*\sigma_{-v}}}\\
    &\quad=\sum_{v\in V}\left[(\overline w-w_v)a(d_v)
    -\sum_{u\sim v}w_u\bigl(a(d_v)-a(d_v-1)\bigr)\right]\E[\sigmab\sim\mu]{\Var[\mu]{g\mid\*\sigma_{-v}}}.
  \end{align*}
  To recover~\eqref{eq:degree-list-poincare} on $G$, we compare coefficients term-by-term.
  It suffices to show that each bracket is at most $(\overline w-1)a(d_v)$ and then divide by $\overline w-1>0$.
  For $d_v=0$ this holds with equality since $w_v=1$.
  For $d=d_v>0$, by $w_u\ge 1/C_{\max}$ and the weight recursion $a(d)-a(d-1)=C_{\max}(1/s+\eps_s/d)\,a(d)$,
  \begin{align*}
    \sum_{u\sim v}w_u\bigl(a(d)-a(d-1)\bigr)
    &\ge d\cdot\frac{1}{C_{\max}}\cdot C_{\max}\Bigl(\frac1s+\frac{\eps_s}{d}\Bigr)a(d)
    =\Bigl(\frac ds+\eps_s\Bigr)a(d)\\
    &=\bigl(C(d)-1\bigr)a(d)
    \ge(1-w_v)\,a(d),
  \end{align*}
  where the last step uses $w_v=1/C(d)$ and $C(d)\ge1$.
  Hence the bracket is at most $(\overline w-w_v)a(d)-(1-w_v)a(d)=(\overline w-1)a(d)$.
  This closes the induction.
\end{proof}

\subsection{Spectral independence bootstrap}\label{sec:si-bootstrap}

By \Cref{prop:weighted-si}\ref{itm:weighted-si-additive-variance}, it suffices to prove the variance
bound for additive functions $F(\sigmab)=\sum_{v\in V}f_v(\sigma_v)$ with the weights in
\Cref{lem:additive-variance}.
We group the summands of $F$ by color. For each $\!c\in[q]$, let $I_{\!c}=\{v\in V:\sigma_v=\!c\}$ and
$F_{\!c}=\sum_{v\in I_{\!c}}f_v(\!c)$, so that $F=\sum_{\!c}F_{\!c}$.
Following the colorwise tensorization framework of Wang, Yoshida, and Zhang~\cite{WYZ26}, we prove the
following variance bound for list colorings.
In \Cref{sec:decoupling-color-classes} we derive it from a variance analog of their approximate colorwise
subadditivity of entropy~\cite{WYZ26}.

\begin{lemma}\label{lem:variance-by-color}
  Suppose $|L(v)|-d_v\ge s\ge1$ for every $v$, $\Delta\le rs$ for some $r\ge1$, and $\mu$ has Poincar\'e
  constant at most $a_0$. Then every additive $F(\sigmab)=\sum_v f_v(\sigma_v)$ satisfies
  \begin{align}\label{eq:variance-by-color}
    \Var[\mu]{F} &\le \bigl(1+O_{r,a_0}(s^{-1})\bigr)\sum_{\!c\in[q]}\Var[\mu]{F_{\!c}}.
  \end{align}
\end{lemma}

To bound each term $\Var[\mu]{F_{\!c}}$ on the right, fix $\!c\in[q]$ and consider a localization
scheme~\cite{CE22} that erases this color.

\begin{definition}[Noising process for $\!c$]\label{def:single-color-law}
  Assume $|L(v)|-d_v\ge s>1$ for every $v$. Draw $\sigmab\sim\mu$ and let $V_{\!c}=\{v:\!c\in L(v)\}$.
  \begin{enumerate}[leftmargin=*, nosep]
    \item \emph{Erase $\!c$.} For each $v\in I_{\!c}$, draw $\tau_v$
      independently and uniformly from
      $L(v)\setminus\bigl(\{\!c\}\cup\{\sigma_u:u\sim v\}\bigr)$.
      Set $\tau_v=\sigma_v$ elsewhere. Since $I_{\!c}$ is independent,
      $\*\tau$ is a proper coloring with no vertex of color $\!c$.
    \item \emph{Tune field.} The coloring $\*\sigma$ determines
      each bit $X_v^{\!c}=\allone[\sigma_v=\!c]$. Given $(\*\sigma,\*\tau)$,
      draw independent Bernoulli variables $B_v$ at all $v\in V_{\!c}$ with
      $\Pr{B_v=1\mid\*\sigma,\*\tau}=t_v(X_v^{\!c})$. With
      $k_v=k_v(\*\tau_{-v})$ and $\bar k_v=\E[\mu]{k_v(\*\sigma_{-v})}$, set
      \begin{align*}
        t_v(1)&=\min\left\{1,\frac{k_v-1}{\bar k_v-1}\right\}, \qquad t_v(0)=\min\left\{1,\frac{\bar k_v-1}{k_v-1}\right\}.
      \end{align*}
      Record the value of $X_v^{\!c}$ exactly when $B_v=0$. Thus the record set is
      \begin{align*}
        R_i&=\{v\in V_{\!c}:B_v=0,\ X_v^{\!c}=i\}\quad(i=0,1),\qquad O_{\!c}=(\*\tau,R_0,R_1).
      \end{align*}
  \end{enumerate}
\end{definition}

Step~1 erases $\!c$ from the coloring to produce $\*\tau$.
Step~2 reveals selected membership indicators of the original color class $I_{\!c}$.
Thus $O_{\!c}$ consists of $\*\tau$ and the sets $R_0$ and $R_1$ of
vertices whose revealed indicators are zero and one, respectively.
Given the noisy observation $O_{\!c}$, the following denoising process recovers a random coloring
$\sigmab'$ whose distribution is the same as the distribution of $\sigmab$ conditioned on $O_{\!c}$.

\begin{definition}[Denoising process for $\!c$]\label{def:denoising-process}
  Given an observation $O_{\!c}=(\*\tau,R_0,R_1)$ of positive probability from
  \Cref{def:single-color-law}, sample $\sigmab'$ as follows.
  \begin{enumerate}[leftmargin=*, nosep]
    \item \emph{Resample the $\!c$-color class.} Draw an independent set $I'_{\!c}\subseteq V_{\!c}$ with
      probability
      \begin{align}\label{eq:denoising-law}
        \Pr{I'_{\!c}=I\mid O_{\!c}}
        &\propto \allone\autobrack{I\text{ independent},\ R_1\subseteq I\subseteq V_{\!c}\setminus R_0}
        \prod_{v\in I}\frac{1}{\bar k_v-1}.
      \end{align}
    \item \emph{Restore the coloring.} Set $\sigma'_v=\!c$ for $v\in I'_{\!c}$ and $\sigma'_v=\tau_v$ for
      $v\in V\setminus I'_{\!c}$.
  \end{enumerate}
\end{definition}

Given $\*\tau$, the coloring $\sigmab$ is determined by its $\!c$-color class $I_{\!c}$, since
$\sigma_v=\tau_v$ for $v\notin I_{\!c}$, and Step~1 maps $\sigmab$ to $\*\tau$ with probability
$\prod_{v\in I_{\!c}}(k_v-1)^{-1}$. As $\mu$ is uniform, $\Law(I_{\!c}\mid\*\tau)$ is a hardcore model on
$V_{\!c}$ with activities $(k_v-1)^{-1}$.
Step~2 changes the activities of this model.
Each unrevealed site $v\in V_{\!c}\setminus(R_0\cup R_1)$ contributes a factor $t_v(1)$ if $v\in I_{\!c}$
and $t_v(0)$ if $v\notin I_{\!c}$, so its activity is multiplied by $t_v(1)/t_v(0)=(k_v-1)/(\bar k_v-1)$
and becomes $(\bar k_v-1)^{-1}$.
Revealed sites contribute a factor independent of $I_{\!c}$, and $R_1\subseteq I_{\!c}$ given $O_{\!c}$,
so the activities on $R_1$ may be set to $(\bar k_v-1)^{-1}$ as well.
This gives~\eqref{eq:denoising-law} for $\Law(I_{\!c}\mid O_{\!c})$, and hence
$\Law(\sigmab'\mid O_{\!c})=\Law(\sigmab\mid O_{\!c})$.

\begin{remark}\label{rem:field-dynamics}
  Step~1 of \Cref{def:single-color-law} alone gives the hidden hardcore model $\Law(I_{\!c}\mid\*\tau)$
  of~\cite{Yan26}, whose activities $(k_v-1)^{-1}$ depend on $\*\tau$.
  Step~2 uses the observation step of event-field dynamics~\cite{CJMYZ26}, a variant of field
  dynamics~\cite{CFYZ21}, so that the posterior external field $(\bar k_v-1)^{-1}$
  in~\eqref{eq:denoising-law} no longer depends on $\*\tau$.
\end{remark}

The function $F_{\!c}=\sum_{v\in V_{\!c}}f_v(\!c)X_v^{\!c}$ is linear in the color-class indicators. The
subscript $\!c$ on $\oE_{\!c}$ and $\oVar_{\!c}$ refers to the joint distribution of $(\sigmab,O_{\!c})$
in \Cref{def:single-color-law} with the color $\!c$ fixed. In the next lemma,
$\Var[\!c]{F_{\!c}\mid O_{\!c}}$ is the variance under $\Law(I_{\!c}\mid O_{\!c})$, and the outer
expectation averages over $O_{\!c}$.

\begin{lemma}\label{lem:color-variance-conservation}
  Suppose $\mu$ satisfies the $(s,r)$-slack condition and has Poincar\'e constant at most $a_0$, with $s$
  sufficiently large in terms of $r$ and $a_0$. Then for every fixed $\!c\in[q]$ and all coefficients
  $f_v(\!c)$,
  \begin{align}\label{eq:color-variance-conservation}
    \Var[\mu]{F_{\!c}} &\le \bigl(1+O_{r,a_0}(s^{-1/2})\bigr)\E[\!c]{\Var[\!c]{F_{\!c}\mid O_{\!c}}}.
  \end{align}
\end{lemma}

We prove \Cref{lem:variance-by-color,lem:color-variance-conservation} in \Cref{sec:test-variable}.
Summing~\eqref{eq:color-variance-conservation} over $\!c$ reduces the problem to the following upper
bound. We prove it in \Cref{sec:ideal-hidden} using coupling independence of the conditional hardcore
model in~\eqref{eq:denoising-law}.

\begin{remark}
  The restriction in \Cref{lem:color-variance-conservation} to linear
  functions of the color-class indicators is important, as illustrated by two counterexamples in
  \Cref{sec:color-observables-examples}.
  The first shows that for a general function of $\sigmab$,
  conditioning on $O_{\!c}$ can leave an arbitrarily small fraction
  of the original variance on average.
  The second shows that even for a nonlinear function of $I_{\!c}$,
  the one-site variance comparison in our proof can lose a factor of
  $n$ despite the observation preserving the entire variance.
\end{remark}

\begin{restatable}{lemma}{ConditionalColorVariancesLemma}\label{lem:conditional-color-variances}
  Suppose $\mu$ satisfies the $(s,r)$-slack condition and $\E[\mu]{|k_v-\bar k_v|}\le b\sqrt{s}$ for
  every $v$, with $s$ sufficiently large in terms of $r$ and $b$. If $\E[\mu_v]{f_v}=0$ for every $v$,
  then
  \begin{align}\label{eq:conditional-color-variances}
    \sum_{\!c\in[q]}\E[\!c]{\Var[\!c]{F_{\!c}\mid O_{\!c}}}
    &\le \tp{1+O_{r,b}(s^{-1/2})}\sum_{v\in V}\tp{1+\frac{d_v}{s}}\Var[\mu_v]{f_v}.
  \end{align}
\end{restatable}

\begin{proof}[Proof of \Cref{lem:additive-variance}]
  Center each $f_v$ under $\mu_v$. This shifts $F$ by a constant, preserving $\Var[\mu]{F}$ and each
  $\Var[\mu_v]{f_v}$.
  Isolated vertices are independent of one another and of the remaining graph. Each contributes exactly
  $\Var[\mu_v]{f_v}$ to $\Var[\mu]{F}$. Removing them preserves the $(s,r)$-slack condition and the
  Poincar\'e bound $a_0$, so it suffices to consider the remaining vertices, where $d_v\ge1$.

  Since $\Delta\le q\le rs$, \Cref{prop:available-colors-concentration} gives
  $\E[\mu]{|k_v-\bar k_v|}\le\sqrt{a_0d_v}\le\sqrt{a_0r}\sqrt{s}$ for each $v$.
  Thus~\eqref{eq:conditional-color-variances} applies with $b=\sqrt{a_0r}$.
  Summing~\eqref{eq:color-variance-conservation} over $\!c$ and applying~\eqref{eq:variance-by-color}
  and~\eqref{eq:conditional-color-variances} gives
  \begin{align*}
    \Var[\mu]{F} &\le \tp{1+O_{r,a_0}(s^{-1/2})}\sum_{v\in V}\tp{1+\frac{d_v}{s}}\Var[\mu_v]{f_v}.
  \end{align*}
  Since $d_v/s\le r$, each coefficient is at most $1+d_v/s+O_{r,a_0}(s^{-1/2})$. Adding back the isolated
  vertices gives the desired bound, since $C_v=1$ when $d_v=0$.
\end{proof}

\section{Spectral Independence of the Ideal Hidden Hardcore Model}\label{sec:ideal-hidden}

\subsection{Spectral independence via coupling independence}\label{sec:ideal-hidden-spectral}
For a graph $H=(\Lambda,E_H)$ and vertex activities
$\*\lambda=(\lambda_v)_{v\in\Lambda}\in\R_{>0}^\Lambda$, the \emph{hardcore model} on $H$ with activities
$\*\lambda$ is the distribution $\nu$ over the collection $\+I(H)$ of independent sets of $H$ given by
\begin{align*}
  \nu(I) \propto \prod_{v\in I}\lambda_v \qquad \tp{I\in\+I(H)}.
\end{align*}

\begin{definition}[Ideal hidden hardcore model]\label{def:ideal-hidden}
  A hardcore model $\nu$ on $H=(\Lambda,E_H)$ with activities $\*\lambda=(\lambda_v)_{v\in\Lambda}$ is
  called an \emph{ideal hidden hardcore model} if there exists a list-coloring instance $(G,L)$ on a
  graph $G=(V,E)$ containing $H=G[\Lambda]$ as an induced subgraph, with uniform proper list-coloring
  distribution $\mu$, such that $\bar k_v\defeq\E[\sigmab\sim\mu]{k_v(\sigmab_{-v})}>1$ and
  \begin{align*}
    \lambda_v = \frac{1}{\bar k_v-1} \qquad \text{for all } v\in\Lambda,
  \end{align*}
  where $k_v(\sigmab_{-v})=\abs{L(v)\setminus\set{\sigma_w:w\in N_G(v)}}$ is the number of available
  colors at $v$ in $(G,L)$.
\end{definition}

After any feasible pinning of $\nu$, remove the pinned vertices and all neighbors of vertices pinned to
$1$, since those neighbors are forced to $0$. On the remaining vertex set $\Lambda'$, the conditional
distribution is again an ideal hidden hardcore model on $G[\Lambda']$ with the same activities
$\lambda_v$ and the same underlying instance $(G,L)$.
For $u\in\Lambda$, write $\nu^{u\gets0}\defeq\nu(\cdot\mid u\notin I)$ and
$\nu^{u\gets1}\defeq\nu(\cdot\mid u\in I)$.
For two distributions $\pi_1,\pi_2$ on $\+I(H)$, write
\begin{align*}
  W_1(\pi_1,\pi_2) \defeq \inf_{(I^1,I^0)}\E{\abs{I^1\mathbin{\triangle}I^0}},
\end{align*}
where the infimum ranges over all couplings $(I^1,I^0)$ of $\pi_1$ and $\pi_2$.

\begin{lemma}\label{lem:ideal-hidden-ci}
  Let $\nu$ be an ideal hidden hardcore model on $H=G[\Lambda]$ associated with a list-coloring instance
  $(G,L)$ on $G=(V,E)$ with lists $L(v)\subseteq[q]$, vertex degrees $d_v$ in $G$, and uniform
  distribution $\mu$.
  Suppose that there exist $s>1$ and $\theta\ge0$ such that every $v\in V$ satisfies
  \begin{align*}
    \abs{L(v)}-d_v \ge s \qquad\text{and}\qquad \E[\sigmab\sim\mu]{\abs{k_v(\sigmab_{-v})-\bar k_v}} \le \theta.
  \end{align*}
  If $s-1>\frac{q(1+\theta)}{s-1}$, then for every $u\in\Lambda$,
  \begin{align}\label{eq:ideal-hidden-ci}
    W_1\tp{\nu^{u\gets0},\,\nu^{u\gets1}}
    &\le 1+\frac{d_u}{s-1-\frac{q(1+\theta)}{s-1}}.
  \end{align}
\end{lemma}

Assuming \Cref{lem:ideal-hidden-ci}, we immediately obtain \Cref{lem:conditional-color-variances}.

\begin{proof}[Proof of \Cref{lem:conditional-color-variances}]
  Fix $\!c\in[q]$ and an observation $O_{\!c}=(\*\tau,R_0,R_1)$ of positive probability, and set
  $\Lambda\defeq V_{\!c}\setminus\tp{R_0\cup R_1\cup N_G(R_1)}$.
  Conditional on $O_{\!c}$, the bits $X_v^{\!c}$ outside $\Lambda$ are deterministic, while
  $I_{\!c}\cap\Lambda$ follows the ideal hidden hardcore model $\nu$ on $G[\Lambda]$ with activities
  $(\bar k_v-1)^{-1}$.

  Apply \Cref{lem:ideal-hidden-ci} with $\theta=b\sqrt{s}$. Since $q\le rs$, we have
  $q(1+\theta)/(s-1)=O_{r,b}(\sqrt{s})$. Thus for sufficiently large $s$ and every $u\in\Lambda$ with
  $\Var[\nu]{X_u^{\!c}}>0$,
  \begin{align*}
    W_1\tp{\nu^{u\gets0},\,\nu^{u\gets1}} &\le 1+\frac{d_u}{s-O_{r,b}(\sqrt{s})} \le \tp{1+O_{r,b}(s^{-1/2})}\tp{1+\frac{d_u}{s}}\eqqcolon b_u.
  \end{align*}
  As in~\cite{CZ23}, this gives $\sum_{v\in\Lambda}\abs{\cov_\nu(X_u^{\!c},X_v^{\!c})}\le b_u\Var[\nu]{X_u^{\!c}}$.
  Since $\cov_\nu(X_u^{\!c},X_v^{\!c})$ is symmetric in $u$ and $v$, for any $\*y\in\R^\Lambda$ we have
  \begin{align*}
    \sum_{u,v\in\Lambda}y_u y_v\cov_\nu(X_u^{\!c},X_v^{\!c}) \le\frac12\sum_{u,v\in\Lambda}(y_u^2+y_v^2)\abs{\cov_\nu(X_u^{\!c},X_v^{\!c})} =\sum_{u\in\Lambda}y_u^2\sum_{v\in\Lambda}\abs{\cov_\nu(X_u^{\!c},X_v^{\!c})},
  \end{align*}
  and therefore
  \begin{align*}
    \cov\tp{\*X^{\!c}\mid O_{\!c}} &\preceq \tp{1+O_{r,b}(s^{-1/2})} \diag_{v\in V_{\!c}}\tp{\tp{1+\frac{d_v}{s}}\Var[\!c]{X_v^{\!c}\mid O_{\!c}}},
  \end{align*}
  where $\*X^{\!c}=(X_v^{\!c})_{v\in V_{\!c}}$.
  Testing this matrix inequality on $\*y=(f_v(\!c))_{v\in V_{\!c}}$ gives
  \begin{align*}
    \Var[\!c]{F_{\!c}\mid O_{\!c}} &\le \tp{1+O_{r,b}(s^{-1/2})}\sum_{v\in V_{\!c}}\tp{1+\frac{d_v}{s}}f_v(\!c)^2\,\Var[\!c]{X_v^{\!c}\mid O_{\!c}}.
  \end{align*}
  Since $X_v^{\!c}$ is an indicator,
  $\E[\!c]{\Var[\!c]{X_v^{\!c}\mid O_{\!c}}}\le\E[\mu]{X_v^{\!c}}=\mu(\sigma_v=\!c)$. Taking expectations
  for each fixed $\!c$ and then summing gives~\eqref{eq:conditional-color-variances}, since
  $\sum_{\!c\in L(v)}f_v(\!c)^2\mu(\sigma_v=\!c)=\Var[\mu_v]{f_v}$ by centering.
\end{proof}

\subsection{Coupling independence via one-step coupling contraction}\label{sec:ideal-hidden-coupling}

To prove \Cref{lem:ideal-hidden-ci}, we follow the standard approach of deducing coupling independence
from one-step coupling contraction of a Markov chain~\cite{Liu21,BCCPSV22,CFGZZ25}.

\begin{definition}[Field-flip dynamics]\label{def:field-flip}
  Let $\nu$ be an ideal hidden hardcore model on $H=G[\Lambda]$ associated with a list-coloring instance
  $(G,L)$ on $G=(V,E)$ with lists $L(v)\subseteq[q]$ satisfying $\abs{L(v)}-d_v>1$ for all $v\in V$,
  where $d_v$ is the degree of $v$ in $G$, and let $\mu$ be the uniform distribution on the proper list
  colorings of $(G,L)$.
  For this fixed $(G,L)$, let $P^{\mathsf{FF}}_\Lambda$ denote the \emph{field-flip dynamics} for $\nu$
  on $\+I(G[\Lambda])$. From $I$, the following update produces a random independent set
  $P^{\mathsf{FF}}_\Lambda(I)$.
  With a slight abuse of notation, let $P^{\mathsf{FF}}_\Lambda(I,\cdot)$ denote the distribution of
  $P^{\mathsf{FF}}_\Lambda(I)$.
  \begin{enumerate}[leftmargin=*,nosep]
    \item Independently of $I$, draw $(\sigmab,\!c)\sim\mu\times\unif([q])$. With this coloring and
      auxiliary color, generate $O_{\!c}=(\*\tau,R_0,R_1)$ as in \Cref{def:single-color-law} and let
      $J=I_{\!c}=\set{v\in V:\sigma_v=\!c}$. Draw an independent $U\sim\unif([0,1])$ and set
      \begin{align*}
        A \defeq (\Lambda\cap V_{\!c})\setminus(R_0\cup R_1).
      \end{align*}
    \item Form $P^{\mathsf{FF}}_\Lambda(I)$ from $I$ by swapping membership with $J$ on each connected
      component $C$ of $G[I\mathbin{\triangle}J]$ satisfying $C\subseteq A$ and $U\le 1/\abs{C}$.
  \end{enumerate}
\end{definition}

\begin{lemma}\label{lem:ff-stationarity}
  Let $\nu$ be an ideal hidden hardcore model on $H=G[\Lambda]$ associated with a list-coloring instance
  $(G,L)$ on $G=(V,E)$ satisfying $\abs{L(v)}-d_v>1$ for all $v\in V$, where $d_v$ is the degree of $v$
  in $G$.
  Then $\nu$ is a stationary distribution of $P^{\mathsf{FF}}_\Lambda$.
\end{lemma}

\begin{lemma}\label{lem:ff-coupling}
  Let $(G,L)$ be a list-coloring instance on $G=(V,E)$ with lists $L(v)\subseteq[q]$, vertex degrees
  $d_v$ in $G$, and uniform distribution $\mu$, satisfying $\abs{L(v)}-d_v\ge s>1$ and
  $\E[\sigmab\sim\mu]{\abs{k_v(\sigmab_{-v})-\bar k_v}}\le\theta$ for all $v\in V$.
  Set $\delta\defeq\frac{s-1}{q}-\frac{1+\theta}{s-1}$. For all $\Lambda'\subseteq\Lambda\subseteq V$,
  $x\in\+I(G[\Lambda'])$, and $y\in\+I(G[\Lambda])$,
  \begin{align*}
    W_1\tp{P^{\mathsf{FF}}_{\Lambda'}(x,\cdot),\,P^{\mathsf{FF}}_\Lambda(y,\cdot)} &\le \frac{\abs{\Lambda\setminus\Lambda'}}{q} + (1-\delta)\abs{x\mathbin{\triangle}y}.
  \end{align*}
\end{lemma}

Assuming \Cref{lem:ff-stationarity,lem:ff-coupling}, we immediately obtain \Cref{lem:ideal-hidden-ci}. We
prove stationarity in \Cref{sec:ff-proofs} and the one-step coupling bound in \Cref{sec:ff-one-step}.

\begin{proof}[Proof of \Cref{lem:ideal-hidden-ci}]
  Fix $u\in\Lambda$, and let $\nu_0$ and $\nu_1$ be the ideal hidden hardcore models associated with
  $(G,L)$ on $G[\Lambda\setminus\set{u}]$ and $G[\Lambda\setminus N_G[u]]$, respectively, where
  $N_G[u]\defeq\set{u}\cup N_G(u)$.
  Under $\nu^{u\gets0}$, the configuration $I$ has distribution $\nu_0$. Under $\nu^{u\gets1}$, we have
  $I=X\cup\set{u}$ with $X\defeq I\setminus\set{u}\sim\nu_1$, so
  $W_1\tp{\nu^{u\gets0},\,\nu^{u\gets1}}=1+W_1(\nu_0,\nu_1)$.

  Let $(X,Y)$ be a $W_1$-optimal coupling of $(\nu_1,\nu_0)$, with
  $w_0\defeq W_1(\nu_0,\nu_1)=\E{\abs{X\mathbin{\triangle}Y}}$.
  Applying \Cref{lem:ff-coupling} to $\Lambda\setminus N_G[u]\subseteq\Lambda\setminus\set{u}$ (which
  differ in $\abs{\Lambda\cap N_G(u)}\le d_u$ vertices) gives
  \begin{align*}
    W_1\tp{P^{\mathsf{FF}}_{\Lambda\setminus N_G[u]}(X,\cdot),\,P^{\mathsf{FF}}_{\Lambda\setminus\{u\}}(Y,\cdot)} &\le \frac{d_u}{q} + (1-\delta)\abs{X\mathbin{\triangle}Y}.
  \end{align*}
  Since $\nu_1$ and $\nu_0$ are stationary for their respective chains (\Cref{lem:ff-stationarity}),
  averaging over $(X,Y)$ yields $w_0\le d_u/q+(1-\delta)w_0$.
  As $\delta=\frac{s-1}{q}-\frac{1+\theta}{s-1}>0$, we obtain $w_0\le\frac{d_u/q}{\delta}$,
  giving~\eqref{eq:ideal-hidden-ci}.
\end{proof}

\subsection{Stationarity of the field-flip dynamics}\label{sec:ff-proofs}

\begin{proof}[Proof of \Cref{lem:ff-stationarity}]
  Write $\lambda_v=(\bar k_v-1)^{-1}$.
  Let $I\sim\nu$ be independent of the randomness $(\sigmab,\!c,O_{\!c},U)$ in \Cref{def:field-flip}, and
  condition on $(\!c,O_{\!c},U)$, so that $A$ and $U$ are fixed.
  Since $J=I_{\!c}$, \eqref{eq:denoising-law} gives the conditional distribution
  of $J$ given $(\!c,O_{\!c})$. Under this conditioning, $I$ and $J$ are independent,
  so their joint distribution is
  \begin{align*}
    \pi(I,J)\propto \allone\autobrack{I\in\+I(H)}\, \allone\autobrack{J\text{ independent},\ R_1\subseteq J\subseteq V_{\!c}\setminus R_0} \prod_{v\in V}\lambda_v^{\allone[v\in I]+\allone[v\in J]}.
  \end{align*}
  Let $T(I,J)=(I',J')$ be the map that swaps membership between $I$ and $J$ on every component $C$ of
  $G[I\mathbin{\triangle}J]$ with $C\subseteq A$ and $U\le1/\abs{C}$, so that $I'$ is exactly
  $P^{\mathsf{FF}}_\Lambda(I)$.
  We claim that $T$ is a bijection of $\supp(\pi)$ onto itself that preserves $\pi$,
  i.e.\ $\pi(T(x))=\pi(x)$ for all $x\in\supp(\pi)$. Then $T(I,J)\sim\pi$, since
  $\Pr{T(I,J)=y}=\pi(T^{-1}(y))=\pi(y)$ for every $y$. Taking the first marginal then gives
  $P^{\mathsf{FF}}_\Lambda(I)\sim\nu$ given $(\!c,O_{\!c},U)$, and averaging over $(\!c,O_{\!c},U)$
  proves the lemma.

  We now show that $T$ maps $\supp(\pi)$ into itself.
  Let $C$ be a component of $G[I\mathbin{\triangle}J]$ and let $w\notin C$ be a neighbor of some $x\in C$.
  Then $w\notin I\mathbin{\triangle}J$, since otherwise $w$ would belong to $C$.
  Moreover $w\notin I\cap J$: as $x\in I\cup J$, this would contradict the independence of $I$ or of $J$.
  Thus every neighbor of $C$ outside $C$ lies outside $I\cup J$, and distinct components are non-adjacent.
  Consequently, swapping $I\cap C$ and $J\cap C$ on any collection of components keeps both sets independent.
  Since every swapped component satisfies
  $C\subseteq A\subseteq(\Lambda\cap V_{\!c})\setminus(R_0\cup R_1)$, we also keep $I'\subseteq\Lambda$
  and $R_1\subseteq J'\subseteq V_{\!c}\setminus R_0$.

  We next show $T\circ T=\id$, so that $T$ is a bijection with $T^{-1}=T$.
  Swapping leaves the symmetric difference unchanged, $I'\mathbin{\triangle}J'=I\mathbin{\triangle}J$, so
  $G[I'\mathbin{\triangle}J']$ has the same components.
  Whether a component is swapped depends only on the component, $A$, and $U$, so the second application
  of $T$ swaps the same components back, and $T\circ T=\id$. Finally, we verify that $T$ preserves $\pi$.
  At every vertex $v$, swapping preserves $\allone[v\in I]+\allone[v\in J]$.
  Since $I$ under $\nu$ and $J$ under~\eqref{eq:denoising-law} assign the same activity
  $\lambda_v=(\bar k_v-1)^{-1}$ to every $v\in\Lambda\cap V_{\!c}$, the weight
  $\prod_{v}\lambda_v^{\allone[v\in I]+\allone[v\in J]}$ is unchanged, so $\pi(T(I,J))=\pi(I,J)$.
\end{proof}

\subsection{One-step coupling of the field-flip dynamics}\label{sec:ff-one-step}

Fix $\Lambda',\Lambda,x,y$ as in \Cref{lem:ff-coupling}. Use the same $(\sigmab,\!c,O_{\!c},U)$ from
\Cref{def:field-flip} for all updates and regard their outputs as subsets of $V$. For this coupling we
claim
\begin{align}
  \E{\abs{P^{\mathsf{FF}}_{\Lambda'}(x)\triangle P^{\mathsf{FF}}_\Lambda(x)}}&\le\frac{\abs{\Lambda\setminus\Lambda'}}q,\label{eq:ff-domain-change}\\
  \E{\abs{P^{\mathsf{FF}}_\Lambda(x)\triangle P^{\mathsf{FF}}_\Lambda(y)}}&\le(1-\delta)\abs{x\triangle y}.\label{eq:ff-input-change}
\end{align}

\begin{proof}[Proof of \Cref{lem:ff-coupling}]
  By the Hamming triangle inequality with intermediate set $P^{\mathsf{FF}}_\Lambda(x)$,
  adding~\eqref{eq:ff-domain-change} and~\eqref{eq:ff-input-change} bounds the expected distance in this
  coupling, and hence the Wasserstein distance.
\end{proof}

\begin{proof}[Proof of \eqref{eq:ff-domain-change}]
  Fix $(\sigmab,\!c,O_{\!c})$, leaving only $U$ random. Both updates see the same components of
  $G[x\triangle J]$, where $J=\{z:\sigma_z=\!c\}$. The update on $\Lambda$ uses
  $A=(\Lambda\cap V_{\!c})\setminus(R_0\cup R_1)$, and the one on $\Lambda'$ uses $A\cap\Lambda'$. Thus a
  component $C$ contributes to the distance only if $C\subseteq A$ and $C\not\subseteq\Lambda'$. Its
  expected contribution is then $\abs{C}\Pr{U\le1/\abs{C}}=1$. Since $x\subseteq\Lambda'$, each such
  component contains a vertex of $J\cap(\Lambda\setminus\Lambda')$. The components are disjoint, so
  averaging gives
  \begin{align*}
    \E{\abs{P^{\mathsf{FF}}_{\Lambda'}(x)\triangle P^{\mathsf{FF}}_\Lambda(x)}} &\le \E{\abs{J\cap(\Lambda\setminus\Lambda')}}=\frac{\abs{\Lambda\setminus\Lambda'}}q.
  \end{align*}
  The equality uses $\Pr{z\in J\mid\sigmab}=1/q$ for each $z$, since $\!c$ is uniform and independent of $\sigmab$.
\end{proof}

\begin{proof}[Proof of \eqref{eq:ff-input-change}]
  By path coupling~\cite{BD97}, it suffices to bound the expected distance after one update by $1-\delta$
  for inputs differing at one vertex. Indeed, deleting $x\setminus y$ and then adding $y\setminus x$ one
  vertex at a time gives a path of independent sets of length $\abs{x\triangle y}$. Fix two consecutive
  inputs $I$ and $I'=I\setminus\{v\}$, and condition on $(\sigmab,\!c,O_{\!c})$.
  Recall that $J=\{z\in V:\sigma_z=\!c\}$ is the color class used in both updates.

  The two symmetric differences $I\triangle J$ and $I'\triangle J$ differ only at $v$. Let $C$ be the
  component of $v$ in the graph that contains it. In the other graph, $C$ is replaced by the components
  $C_1,\ldots,C_j$ of $C\setminus\{v\}$, and all other components are unchanged.
  Each $C_i$ contains a neighbor of $v$. Since $C\subseteq I\cup J$ and $I$ is an independent set
  containing $v$, every such neighbor belongs to $J$. The $C_i$ are disjoint, so
  $j\le\abs{N_G(v)\cap J}$, as illustrated in \Cref{fig:kempe-component-split}.

  \begin{figure}[H]
    \centering
    \begin{tikzpicture}[
      vertex/.style={circle,draw,fill=white,minimum size=5.5pt,inner sep=0pt},
      occupied/.style={vertex,fill=black}, line width=.55pt]
      \draw (-1.35,0) -- (-.35,0) -- (.55,.50);
      \draw (-.35,0) -- (.55,-.50);
      \node[vertex,label=below:$v$] at (-.35,0) {};
      \foreach \offset in {0,6} {
        \begin{scope}[xshift=\offset cm]
          \draw (.55,.50) -- (1.45,0) -- (.55,-.50);
          \node[occupied] at (-1.35,0) {};
          \node[occupied] at (.55,.50) {};
          \node[occupied] at (.55,-.50) {};
          \node[vertex] at (1.45,0) {};
        \end{scope}
      }
      \node at (0,1.0) {$G[I\mathbin{\triangle}J]$};
      \node at (6,1.0) {$G[I'\mathbin{\triangle}J]$};
      \draw[->] (1.85,0) -- node[above,font=\small]{remove $v$} (4.10,0);
      \node at (0,-.9) {$C$};
      \node at (4.65,-.9) {$C_1$};
      \node at (6.95,-.9) {$C_2$};
      \node[occupied,label=right:{\small in $J$}] at (1.65,-1.45) {};
      \node[vertex,label=right:{\small outside $J$}] at (3.40,-1.45) {};
    \end{tikzpicture}
    \caption{Here $v\in I\setminus J$. After deleting $v$, two of its three $J$-neighbors stay connected,
      so \mbox{$j=2<3=|N_G(v)\cap J|$}.}
    \label{fig:kempe-component-split}
  \end{figure}
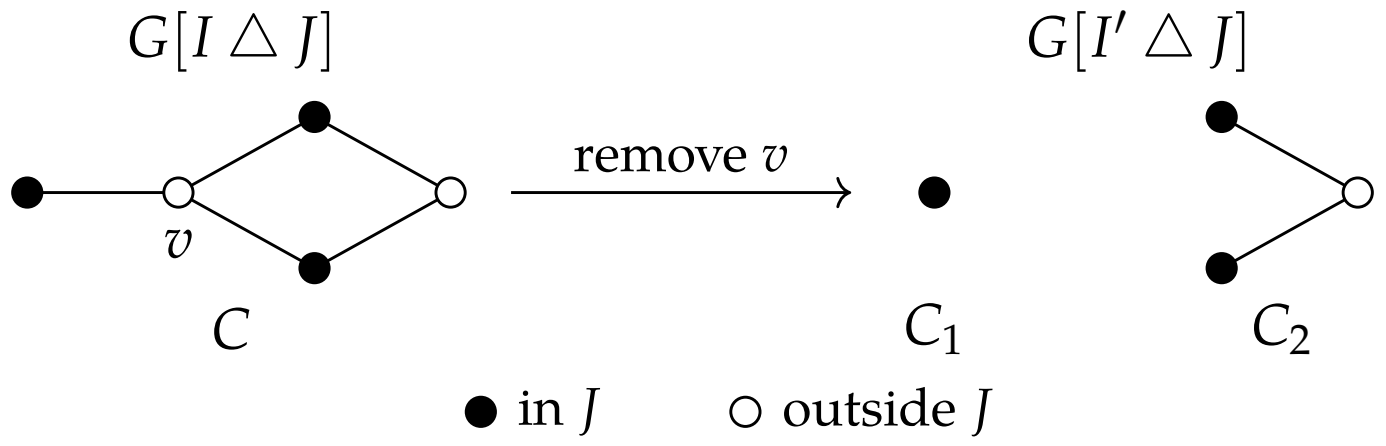

  The disagreement at $v$ disappears exactly when $C$ swaps. A piece $C_i$ contributes $\abs{C_i}$
  exactly when it swaps and $C$ does not. Indeed, whenever $C$ swaps, $C_i\subseteq C\subseteq A$ and
  $U\le1/\abs{C}\le1/\abs{C_i}$, so every piece swaps as well. Averaging over the common $U$ gives
  \begin{align*}
    \E{\abs{P^{\mathsf{FF}}_\Lambda(I)\triangle P^{\mathsf{FF}}_\Lambda(I')}\mid\sigmab,\!c,O_{\!c}}
    &=1-\frac{\allone[C\subseteq A]}{\abs{C}}
    +\sum_{i=1}^j \abs{C_i}\left(\frac{\allone[C_i\subseteq A]}{\abs{C_i}}-\frac{\allone[C\subseteq A]}{\abs{C}}\right)\\
    &=\allone[C\not\subseteq A]+\sum_{i=1}^j\allone[C_i\subseteq A]\\
    &\le \allone[v\notin A]+j \le \allone[v\notin A]+\abs{N_G(v)\cap J}.
  \end{align*}
  The first bound uses
  $\allone[C\not\subseteq A]\le\allone[v\notin A]+\sum_i\allone[C_i\not\subseteq A]$. Now
  $\E{\abs{N_G(v)\cap J}\mid\sigmab}=d_v/q$ gives
  \begin{align}
    \E{\abs{P^{\mathsf{FF}}_\Lambda(I)\triangle P^{\mathsf{FF}}_\Lambda(I')}}&\le 1-\Pr{v\in A}+d_v/q. \label{eq:ff-adjacent-cost}
  \end{align}

  We claim that for every $v\in\Lambda$,
  \begin{align}
    \Pr{v\in A}&\ge\frac{d_v}{q}+\delta=\frac{d_v+s-1}{q}-\frac{1+\theta}{s-1}.\label{eq:ff-unrevealed}
  \end{align}
  Substituting~\eqref{eq:ff-unrevealed} into~\eqref{eq:ff-adjacent-cost} bounds the expected distance for
  each consecutive pair by $1-\delta$. Summing over the $\abs{x\triangle y}$ steps
  proves~\eqref{eq:ff-input-change}.

  To verify~\eqref{eq:ff-unrevealed}, fix $v\in\Lambda$. Since each revealed set is contained in $V_{\!c}$,
  \begin{align*}
    \Pr{v\in A}&=\frac{\abs{L(v)}}q-\Pr{v\in R_1}-\Pr{v\in R_0}, &\Pr{v\in R_1}&\le\Pr{\sigma_v=\!c}=\frac1q.
  \end{align*}
  To bound $\Pr{v\in R_0}$, first fix $\sigmab$. If $\!c\in L(v)\setminus\{\sigma_v\}$, then
  $X_v^{\!c}=\allone[\sigma_v=\!c]=0$. Conditioning further on $\!c$ and $\*\tau$,
  \Cref{def:single-color-law} gives
  \begin{align*}
    \Pr{v\in R_0\mid\sigmab,\!c,\*\tau} &=1-t_v(0)=\frac{(k_v(\*\tau_{-v})-\bar k_v)_+}{k_v(\*\tau_{-v})-1} \le\frac{1+\abs{k_v(\sigmab_{-v})-\bar k_v}}{s-1}.
  \end{align*}
  In the last inequality, the denominator is at least $s-1$ because
  $k_v(\*\tau_{-v})\ge\abs{L(v)}-d_v\ge s$. For the numerator we used
  $k_v(\*\tau_{-v})\le k_v(\sigmab_{-v})+1$, since only the erased color can become newly available at
  $v$. For all other choices of $\!c$ the conditional probability of $v\in R_0$ is zero. Averaging over
  $(\!c,\*\tau)$ given $\sigmab$, then over $\sigmab\sim\mu$, and using
  $\E[\mu]{\abs{k_v-\bar k_v}}\le\theta$ gives $\Pr{v\in R_0}\le(1+\theta)/(s-1)$. Consequently,
  \begin{align*}
    \Pr{v\in A}&\ge\frac{\abs{L(v)}-1}{q}-\frac{1+\theta}{s-1} \ge\frac{d_v}{q}+\delta. \qedhere
  \end{align*}
\end{proof}

\section[Approximate Conservation via the Extended Bochner Method]{Approximate Conservation \mbox{via the Extended Bochner Method}}\label{sec:test-variable}

We give a general criterion for approximate conservation of variance under localization by comparing the
Laplacians before and after an observation. Let $\mu$ be a probability distribution with finite support
$\Omega$. A localization step represents $\mu$ as a mixture
\begin{align*}
  \mu &= \mathbb E_{o\sim\nu}\,\mu^o .
\end{align*}
Draw $O\sim\nu$ and then $X\sim\mu^O$, so $X\sim\mu$. Write $\oE$ for expectation under this joint
distribution, with functions of the state evaluated at $X$.

\begin{lemma}\label{lem:localisation-variance-comparison}
  Fix $0\le b<1$. The following are equivalent.
  \begin{enumerate}[label=\textup{(\arabic*)},leftmargin=*,nosep,beginpenalty=10000,midpenalty=10000]
    \item Every $F\colon\Omega\to\R$ satisfies
      \begin{align*}
        \E[o\sim\nu]{\Var[\mu^o]{F}} &\ge (1-b)\Var[\mu]{F}.
      \end{align*}
    \item One can choose an irreducible continuous-time Markov chain on $\Omega$ with stationary distribution $\mu$
      and, for each $o$, a continuous-time chain on $\supp(\mu^o)$ with stationary distribution $\mu^o$
      so that their negative generators $\mathsf L$ and $\mathsf L^o$ satisfy, for every $h\colon\Omega\to\R$,
      \begin{align}
        \E{\bigl((\mathsf{L}-\mathsf{L}^O)h\bigr)^2}
        &\le b\normu{\mathsf{L}h}^2. \tag{$\ast$}\label{eq:observation-laplacian-comparison}
      \end{align}
      Here $\mu^o\mathsf L^o=0$ and $\mathsf L^o$ acts on the restriction of $h$ to $\supp(\mu^o)$.
  \end{enumerate}
  For a fixed $F$ in (1), the equivalence holds if we test \eqref{eq:observation-laplacian-comparison} only
  at the centered solution of \mbox{$\mathsf Lh=F-\E[\mu]{F}$}.
\end{lemma}

\begin{proof}
  For $(2)\Rightarrow(1)$, fix $F$. By irreducibility, $\mathsf Lh=F-\E[\mu]{F}$ has a unique centered
  solution $h$.
  By stationarity, $\E[\mu^o]{\mathsf{L}^oh}=0$, so
  $\E[\mu^o]{(\mathsf{L}-\mathsf{L}^o)h}=\E[\mu^o]{F}-\E[\mu]{F}$. Applying Jensen's inequality under
  $\mu^o$ and then \eqref{eq:observation-laplacian-comparison} gives
  \begin{align*}
    \Var[\mu]{F}-\E[o\sim\nu]{\Var[\mu^o]{F}}
    &=\Var[o\sim\nu]{\E[\mu^o]{F}}
    =\E[o\sim\nu]{\bigl(\E[\mu^o]{(\mathsf{L}-\mathsf{L}^o)h}\bigr)^2}\\
    &\le \E{\bigl((\mathsf{L}-\mathsf{L}^O)h\bigr)^2}
    \le b\normu{\mathsf{L}h}^2=b\Var[\mu]{F}.
  \end{align*}

  For $(1)\Rightarrow(2)$, let each chain resample the entire state from its stationary distribution at rate one.
  Then $\mathsf Lh=h-\E[\mu]{h}$ and $\mathsf L^oh=h-\E[\mu^o]{h}$, so Jensen's inequality above is exact
  for every $h$.
  By total variance and (1),
  \begin{align*}
    \E{\bigl((\mathsf L-\mathsf L^O)h\bigr)^2} &=\Var[o\sim\nu]{\E[\mu^o]{h}} =\Var[\mu]{h}-\E[o\sim\nu]{\Var[\mu^o]{h}} \le b\normu{\mathsf Lh}^2.
  \end{align*}
  For a fixed $F$, take $h=F-\E[\mu]{F}$ in this calculation.
\end{proof}

\begin{remark}
  To illustrate the analogy with Bochner's method~\cite{Boc46,BCDP06}, suppose the Glauber dynamics is
  irreducible on $\Omega$ and fix $0<\kappa\le n$. Choose $v$ uniformly and independently of $\sigmab$,
  and observe $O=(v,\sigmab_{-v})$. With $\mathsf{L}=\+L$, $\mathsf{L}^O=\kappa\+L_v$, and
  $b=1-\kappa/n$, condition~\eqref{eq:observation-laplacian-comparison} reduces to
  $\+L^2\succeq\kappa\+L$, the criterion for a spectral gap of at least $\kappa$.
\end{remark}

\begin{remark}
  When $\mathsf{L}$ and $\mathsf{L}^O$ are both Laplacians of continuous-time Glauber dynamics,
  verifying~\eqref{eq:observation-laplacian-comparison} resembles the sum-of-squares estimate in the
  Bochner method. In both calculations, expanding the square of a sum of single-site updates produces
  cross terms between distinct sites.
\end{remark}

\subsection{Decoupling the color classes}\label{sec:decoupling-color-classes}

To prove \Cref{lem:variance-by-color}, we apply \Cref{prop:weighted-si} to the vector
$(I_{\!c})_{\!c\in[q]}$ with coordinate spaces $\Omega_{\!c}=2^V$.
The color classes determine $\sigmab$, since $\sigma_v$ is the unique $\!c$ with $v\in I_{\!c}$.
We seek $a=1+O_{r,a_0}(s^{-1})$. For $a\ge q$, \eqref{eq:variance-by-color} follows directly from
$\Var[\mu]{F}\le q\sum_{\!c}\Var[\mu]{F_{\!c}}$.
Assume $1\le a<q$ and set $C_{\!c}=a$ for every color, so $\overline w=q/a>1$.
Since $F_{\!c}$ depends on $\sigmab$ only through $I_{\!c}$, part~(3) for $F=\sum_{\!c}F_{\!c}(I_{\!c})$
reads $\Var[\mu]{F}\le a\sum_{\!c}\Var[\mu]{F_{\!c}}$, which is \eqref{eq:variance-by-color}. By the
equivalence, it suffices to verify part~(2), namely
$\Var[\mu]{g}\le\frac{1}{q-a}\sum_{\!c}\E[\mu]{\Var[\mu]{g\mid I_{\!c}}}$ for every $g:\Omega\to\R$. This
condition asks how much variance remains after revealing one color class. Draw $C$ uniformly from $[q]$,
independently of $\sigmab\sim\mu$, and reveal $O=(C,I_C)$, the color class of the random color $C$.
Rearranging, part~(2) becomes
\begin{align*}
  \E{\Var{g\mid O}} &=\frac1q\sum_{\!c\in[q]}\E[\mu]{\Var[\mu]{g\mid I_{\!c}}} \ge \left(1-\frac aq\right)\Var[\mu]{g}.
\end{align*}

To apply \Cref{lem:localisation-variance-comparison} with $b=a/q$, we identify the recolorings ruled out
by revealing $I_C$.

\begin{definition}[Single-color Laplacian]\label{def:single-color-laplacian}
  For $v\in V$ and $\!c\in[q]$, let $\mathscr{L}_{v\!c}$ give rate $1/\bar k_v$ to each legal recoloring
  at $v$ that changes $I_{\!c}$. Writing $A_v=A_v(\sigmab_{-v})$, $k_v=|A_v|$, and
  $\bar k_v=\E[\mu]{k_v}$, we have for $h:\Omega\to\R$
  \begin{align*}
    (\mathscr{L}_{v\!c}h)(\sigmab)&=\frac{1}{\bar k_v}
    \begin{cases}
      \displaystyle\sum_{\!b\in A_v\setminus\{\!c\}}\bigl(h(\sigmab)-h(\sigmab^{v\gets\!b})\bigr), & \sigma_v=\!c,\\
      h(\sigmab)-h(\sigmab^{v\gets\!c}), & \sigma_v\ne\!c,\ \!c\in A_v,\\
      0, & \!c\notin A_v.
    \end{cases}
  \end{align*}
  Here $\sigmab^{v\gets\!b}$ is obtained by recoloring $v$ to $\!b$. Set
  \begin{align*}
    \mathscr{L}_{\!c}&=\sum_{v\in V}\mathscr{L}_{v\!c}, & \mathscr{L}_v&=\frac12\sum_{\!c\in[q]}\mathscr{L}_{v\!c}, & \mathscr{L}&=\sum_{v\in V}\mathscr{L}_v .
  \end{align*}
  The color sum counts each recoloring twice, once for its old color and once for its new color. Thus
  $\mathscr{L}_v=(k_v/\bar k_v)\+L_v$, since the Glauber dynamics chooses uniformly from the $k_v$
  available colors when updating $v$.
\end{definition}

The following bound controls the average perturbation when $C$ is uniform.

\begin{restatable}{proposition}{SingleColorLaplaciansProp}\label{prop:color-bochner}
  Suppose $|L(v)|-d_v\ge s\ge 1$ for every $v$, $\Delta\le rs$ for some $r\ge 1$, and $\mu$ has
  Poincar\'e constant at most $a_0$. Then every $g:\Omega\to\R$ satisfies
  \begin{align}\label{eq:color-projection-bound}
    \sum_{\!c}\normu{\mathscr{L}_{\!c}g}^2
    &\le \bigl(1+O_{r,a_0}(s^{-1})\bigr)\normu{\mathscr{L} g}^2 .
  \end{align}
\end{restatable}

Yang~\cite{Yan26} proves an analogous comparison for the Glauber dynamics on ordinary colorings. Li and
Oveis Gharan~\cite{LO26} prove a related bound for single-color projections. For the fixed recoloring
rates $1/\bar k_v$, we give the proof in \Cref{sec:single-color-laplacians-proof}.

\begin{proof}[Proof of \Cref{lem:variance-by-color}]
  Take $\mathsf{L}=\mathscr{L}$. The rates are symmetric under reversal, so $\mu$ is stationary.
  Irreducibility follows because the legal moves are the same as in the Glauber dynamics, which has a
  positive spectral gap.

  Fix an observation $o=(\!c,I)$. The posterior $\mu^o$ is uniform on the colorings with $I_{\!c}=I$.
  Recoloring a vertex to $\!c$ would add it to the observed class, and recoloring it away from $\!c$
  would remove it. Thus fixing $I$ rules out exactly the moves of $\mathscr{L}_{\!c}$. Keeping every
  other legal move at its original rate gives $\mathsf{L}^o=\mathscr{L}-\mathscr{L}_{\!c}$ on the
  posterior support. The retained rates are symmetric, so $\mu^o$ is stationary.

  Let $a$ be the coefficient in \eqref{eq:color-projection-bound}. Since
  $\mathsf{L}-\mathsf{L}^O=\mathscr{L}_C$ on the observed fiber and $C$ is independent of $\sigmab$,
  \begin{align}\label{eq:random-color-laplacian-comparison}
    \E{\bigl((\mathsf{L}-\mathsf{L}^O)h\bigr)^2}
    &=\frac1q\sum_{\!c\in[q]}\normu{\mathscr{L}_{\!c}h}^2
    \le \frac aq\normu{\mathscr{L}h}^2,
  \end{align}
  where the inequality is \Cref{prop:color-bochner}. Thus \Cref{lem:localisation-variance-comparison}
  gives the required conservation bound with $b=a/q$, proving \eqref{eq:variance-by-color}.
\end{proof}

\subsection{Variance retained by a fixed color}\label{sec:test-variable-moments}

Fix $\!c\in[q]$. Write $\mu^o=\Law(\sigmab\mid O_{\!c}=o)$ and recall that $\oE_{\!c}$ averages over
$(\sigmab,O_{\!c})$. As in the proof of \Cref{lem:variance-by-color}, take $\mathsf{L}=\mathscr{L}$.
Since both variances in \eqref{eq:color-variance-conservation} are invariant under constant shifts, take
$F_{\!c}$ to be centered under $\mu$. Let $h$ be the centered solution of $\mathscr{L}h=F_{\!c}$. By
\Cref{lem:localisation-variance-comparison}, it suffices to construct a chain with stationary
distribution $\mu^o$ for which
\begin{align}
  \E[\!c]{\bigl((\mathscr{L}-\mathsf{L}^{O_{\!c}})h\bigr)^2}
  &\lesssim_{r,a_0} s^{-1/2}\Var[\mu]{F_{\!c}}. \label{eq:fixed-color-laplacian-target}
\end{align}

\begin{definition}[Weighted Glauber dynamics]\label{def:fixed-color-posterior-laplacian}
  Fix the color $\!c$ and an observation $o=(\*\tau,R_0,R_1)$. The weighted Glauber dynamics has state
  space $\supp(\mu^o)$. From a state $\*\rho$, the rate-one update at $v$ with Laplacian $\+L_v^o$
  resamples $\rho_v$ from $\mu^o(\cdot\mid\*\rho_{-v})$. With $k_v=k_v(\*\tau_{-v})$ and $t_v(i)$ as in
  \Cref{def:single-color-law}, the weighted Laplacians are
  \begin{align*}
    \mathsf{L}_{v\!c}^{o}&\defeq\frac{1}{t_v(0)}\,\+L_v^{o}, &\mathsf{L}^{o}&=\sum_{v\in V_{\!c}}\mathsf{L}_{v\!c}^{o}.
  \end{align*}
  Let $B_v=\allone[v\notin R_0\cup R_1]$. If $B_v=0$ or $\!c\notin A_v(\*\rho_{-v})$, then
  $(\mathsf{L}_{v\!c}^{o}h)(\*\rho)=0$. Otherwise,
  \begin{align*}
    \bar k_v(\mathsf{L}_{v\!c}^{o}h)(\*\rho)
    &=\begin{cases}
      \dfrac{1}{t_v(0)}\bigl(h(\*\rho)-h(\*\rho^{v\gets\!c})\bigr), & \rho_v\ne\!c,\\[4pt]
      \dfrac{k_v-1}{t_v(1)}\bigl(h(\*\rho)-h(\*\rho^{v\gets\tau_v})\bigr), & \rho_v=\!c.
    \end{cases}
  \end{align*}
\end{definition}

\begin{observation}\label{obs:posterior-update-residual}
  Under the joint distribution of $(\sigmab,O_{\!c})$ in \Cref{def:single-color-law}, for every
  $v\in V_{\!c}$ and $h:\Omega\to\R$ we have almost surely
  \begin{align*}
    (\mathsf{L}^{O_{\!c}}_{v\!c}h)(\sigmab) &=\frac{B_v}{t_v(X_v^{\!c})} \bigl((\mathscr{L}_v h)(\sigmab)-\E[\!c]{\mathscr{L}_v h\mid\sigmab_{-v},\tau_v}\bigr).
  \end{align*}
\end{observation}

\begin{proof}
  If $\!c\notin A_v$, then $\tau_v=\sigma_v$ and both sides vanish. Otherwise, given
  $(\sigmab_{-v},\tau_v)$, the colors $\!c$ and $\tau_v$ have probabilities $1/k_v$ and $1-1/k_v$ at $v$
  by \Cref{def:single-color-law}. Thus
  \begin{align*}
    \bar k_v\bigl((\mathscr{L}_v h)(\sigmab)-\E[\!c]{\mathscr{L}_v h\mid\sigmab_{-v},\tau_v}\bigr)
    &=k_v\bigl(h(\sigmab)-\E[\!c]{h\mid\sigmab_{-v},\tau_v}\bigr)\\
    &=\begin{cases}
      h(\sigmab)-h(\sigmab^{v\gets\!c}), & \sigma_v\ne\!c,\\
      (k_v-1)\bigl(h(\sigmab)-h(\sigmab^{v\gets\tau_v})\bigr), & \sigma_v=\!c.
    \end{cases}
  \end{align*}
  Multiplying by $B_v/(\bar k_v t_v(X_v^{\!c}))$ gives the update in \Cref{def:fixed-color-posterior-laplacian}.
\end{proof}

For fixed $o$, the site update rates $1/t_v(0)$ are independent of
the current state, and each conditional resampling preserves $\mu^o$.
Thus the weighted Glauber dynamics preserves $\mu^o$. The weights $1/t_v(0)$ recover the rates of
$\mathscr{L}_{\!c}$ on average.

\begin{observation}
  For each fixed $\!c\in[q]$ and every $h:\Omega\to\R$,
  \begin{align}\label{eq:posterior-laplacian-mean}
    \E[\!c]{(\mathsf{L}^{O_{\!c}}h)(\sigmab)\mid\sigmab}&=(\mathscr{L}_{\!c}h)(\sigmab).
  \end{align}
\end{observation}

\begin{proof}
  It suffices to check \eqref{eq:posterior-laplacian-mean} at one vertex $v\in V_{\!c}$. Fix
  $\sigmab_{-v}$ and write $A_v=A_v(\sigmab_{-v})$, $k_v=|A_v|$. If $\!c\notin A_v$, both single-site
  Laplacians vanish. Otherwise no neighbor of $v$ is erased, so $\sigmab_{-v}$ determines $t_v(0)$ and
  $t_v(1)$.

  If $X_v^{\!c}=0$, the bit stays hidden with probability $t_v(0)$. Given that it stays hidden, the
  posterior update chooses $\!c$ with probability $1/\bar k_v$ by \eqref{eq:denoising-law}. Thus
  \begin{align*}
    \E[\!c]{(\+L_v^{O_{\!c}}h)(\sigmab)\mid\sigmab} &=\frac{t_v(0)}{\bar k_v}\bigl(h(\sigmab)-h(\sigmab^{v\gets\!c})\bigr) =t_v(0)(\mathscr{L}_{v\!c}h)(\sigmab).
  \end{align*}
  If $X_v^{\!c}=1$, the reverse move to each $\!b\in A_v\setminus\{\!c\}$ has the same mean rate
  $\frac{1}{k_v-1}t_v(1)\frac{\bar k_v-1}{\bar k_v}=\frac{t_v(0)}{\bar k_v}$, since
  $t_v(1)/t_v(0)=(k_v-1)/(\bar k_v-1)$. Thus the same identity holds by
  \Cref{def:single-color-laplacian}. The rate $1/t_v(0)$ in \Cref{def:fixed-color-posterior-laplacian}
  cancels the common factor, and summing over $v$ gives \eqref{eq:posterior-laplacian-mean}.
\end{proof}

With $\mathsf{L}=\mathscr{L}$ and the posterior Laplacian $\mathsf{L}^o$ now specified, it remains to
prove \eqref{eq:fixed-color-laplacian-target} for the solution of $\mathscr{L}h=F_{\!c}$. A posterior
move at $v$ can only switch between $\!c$ and $\tau_v$, and $\mathscr{L}_{\!c}$ collects all legal moves
to or from $\!c$. By \eqref{eq:posterior-laplacian-mean}, averaging the posterior rates given $\sigmab$
recovers those of $\mathscr{L}_{\!c}$. Conditioning on $\sigmab$ in the law of total variance gives
\begin{align}
  &\E[\!c]{\bigl((\mathscr{L}-\mathsf{L}^{O_{\!c}})h\bigr)^2}
  =\Var[\!c]{(\mathscr{L}-\mathsf{L}^{O_{\!c}})h}
    \tag{stationarity}\\
  &\quad=\Var[\sigmab\sim\mu]{\mathscr{L}h-\E[\!c]{\mathsf{L}^{O_{\!c}}h\mid\sigmab}}
  +\E[\sigmab\sim\mu]{\Var[\!c]{(\mathsf{L}^{O_{\!c}}h)(\sigmab)\mid\sigmab}}
    \tag{total variance given $\sigmab$}\\
  &\quad=\normu{(\mathscr{L}-\mathscr{L}_{\!c})h}^2
  +\E[\sigmab\sim\mu]{\Var[\!c]{(\mathsf{L}^{O_{\!c}}h)(\sigmab)\mid\sigmab}}. \label{eq:single-color-reduction}
\end{align}
Since every move in $\mathscr{L}-\mathscr{L}_{\!c}$
preserves the color class $I_{\!c}$, we have
$(\mathscr{L}-\mathscr{L}_{\!c})F_{\!c}=0$.
By self-adjointness,
$\inner{F_{\!c}}{(\mathscr{L}-\mathscr{L}_{\!c})h}=0$.
Using $\mathscr{L}h=F_{\!c}$ and expanding the square gives
\begin{align*}
  \normu{\mathscr{L}_{\!c}h}^2 &=\normu{F_{\!c}-(\mathscr{L}-\mathscr{L}_{\!c})h}^2 =\normu{F_{\!c}}^2+\normu{(\mathscr{L}-\mathscr{L}_{\!c})h}^2.
\end{align*}
For the first term in \eqref{eq:single-color-reduction}, subtracting $\normu{F_{\!c}}^2$ and applying
\Cref{prop:color-bochner} gives
\begin{align*}
  \normu{(\mathscr{L}-\mathscr{L}_{\!c})h}^2 &=\normu{\mathscr{L}_{\!c}h}^2-\normu{F_{\!c}}^2 \le O_{r,a_0}(s^{-1})\Var[\mu]{F_{\!c}}.
\end{align*}
Combining this estimate with \eqref{eq:single-color-reduction}, we obtain
\eqref{eq:fixed-color-laplacian-target} once we show that
\begin{align*}
  \E[\sigmab\sim\mu]{\Var[\!c]{(\mathsf{L}^{O_{\!c}}h)(\sigmab)\mid\sigmab}} &\lesssim_{r,a_0} s^{-1/2}\Var[\mu]{F_{\!c}}.
\end{align*}
\Cref{lem:posterior-laplacian-fluctuation} reduces this bound to a weighted sum of the squares of
$\mathscr{L}_v h$, which \Cref{lem:resolvent-epsilon} controls for $h=\mathscr{L}^{-1}F_{\!c}$.

\begin{definition}[Weighted seminorm]\label{def:epsilon-seminorm}
  Recall $k_v(\sigmab_{-v})=\abs{L(v)\setminus\set{\sigma_u:u\sim v}}$ and $\bar k_v=\E[\mu]{k_v(\sigmab_{-v})}$.
  For $s>1$, each $v\in V$, and $f:\Omega\to\R$, define
  \begin{align*}
    \epsilon_v=\epsilon_v(\sigmab_{-v})\defeq\frac{\abs{k_v(\sigmab_{-v})-\bar k_v}}{s-1} \qquad\text{and}\qquad \norm{f}_\epsilon^2\defeq\sum_{v\in V}\E[\mu]{\epsilon_v(\mathscr{L}_v f)^2}.
  \end{align*}
\end{definition}

\begin{lemma}\label{lem:posterior-laplacian-fluctuation}
  Suppose $|L(v)|-d_v\ge s>1$ for every $v$, $\Delta\le rs$ for some $r\ge1$, and $\mu$ has Poincar\'e
  constant at most $a_0$. For each fixed $\!c\in[q]$ and every $h:\Omega\to\R$,
  \begin{align}\label{eq:posterior-laplacian-fluctuation}
    \E[\sigmab\sim\mu]{\Var[\!c]{(\mathsf{L}^{O_{\!c}}h)(\sigmab)\mid\sigmab}}
    &\lesssim_{r,a_0} \norm{h}_\epsilon^2+\frac1s\normu{\mathscr{L}h}^2.
  \end{align}
\end{lemma}

\begin{restatable}{lemma}{ResolventEpsilonLemma}\label{lem:resolvent-epsilon}
  Fix $r,a_0\ge 1$, and let $s$ be sufficiently large in terms of $r$ and $a_0$.
  Suppose $\mu$ satisfies the $(s,r)$-slack condition and has Poincar\'e constant at most $a_0$.
  For each fixed color $\!c\in[q]$ and centered
  $F_{\!c}=\sum_{v\in V_{\!c}}f_v(\!c)(X_v^{\!c}-\E[\mu]{X_v^{\!c}})$,
  \begin{align}\label{eq:resolvent-epsilon}
    \norm{\mathscr{L}^{-1}F_{\!c}}_\epsilon^2
    &\lesssim_{r,a_0} s^{-1/2}\Var[\mu]{F_{\!c}}.
  \end{align}
  Here $A\lesssim_{r,a_0}B$ means $A\le cB$ for some constant $c>0$ depending only on $r$ and $a_0$.
\end{restatable}

\begin{remark}
  Replacing $\mathscr{L}_v$ by $\+L_v$ in the seminorm and $\mathscr{L}^{-1}F_{\!c}$ by $\+L^{-1}F_{\!c}$
  costs only a factor depending on $r$ in the upper bound \eqref{eq:resolvent-epsilon}. We prove this
  comparison in \Cref{sec:resolvent-proof}. To see the scale of the bound, replace each $\epsilon_v$ by
  $s^{-1/2}$, its scale in \Cref{prop:available-colors-concentration}. The resulting quantity satisfies
  \begin{align*}
    \frac{1}{\sqrt{s}}\sum_v\normu{\+L_v\+L^{-1}F_{\!c}}^2 &=\frac{\inner{\+L^{-1}F_{\!c}}{F_{\!c}}}{\sqrt{s}} \le\frac{a_0}{\sqrt{s}}\Var[\mu]{F_{\!c}}.
  \end{align*}
  The inequality uses the Poincar\'e bound for $\+L$. The appendix justifies this calculation for the
  random weights using their moment bounds.
\end{remark}

\begin{proof}[Proof of \Cref{lem:color-variance-conservation}]
  Since $\mathscr{L}h=F_{\!c}$ and $F_{\!c}$ is centered,
  \Cref{lem:posterior-laplacian-fluctuation,lem:resolvent-epsilon} give
  \begin{align*}
    \E[\sigmab\sim\mu]{\Var[\!c]{(\mathsf{L}^{O_{\!c}}h)(\sigmab)\mid\sigmab}} &\lesssim_{r,a_0} \norm{h}_\epsilon^2+s^{-1}\Var[\mu]{F_{\!c}} \lesssim_{r,a_0} s^{-1/2}\Var[\mu]{F_{\!c}}.
  \end{align*}
  This proves \eqref{eq:fixed-color-laplacian-target} by \eqref{eq:single-color-reduction}. Now
  \Cref{lem:localisation-variance-comparison} with $b=O_{r,a_0}(s^{-1/2})$ gives
  \eqref{eq:color-variance-conservation}, since $(1-b)^{-1}=1+O_{r,a_0}(s^{-1/2})$ for large $s$.
\end{proof}

\begin{fact}\label{fact:bernoulli-variance}
  Let $B\sim\mathrm{Bernoulli}(p)$, where $0<p\le 1$, and let $Z$ be a square-integrable random variable
  independent of $B$. Then
  \begin{align*}
    \Var{BZ/p}&=\Var{Z}+(p^{-1}-1)\E{Z^2}.
  \end{align*}
\end{fact}
\begin{proof}
  Given $Z$, the mean of $BZ/p$ is $Z$ and its variance is $(p^{-1}-1)Z^2$. Apply the law of total variance.
\end{proof}

\begin{proof}[Proof of \Cref{lem:posterior-laplacian-fluctuation}]
  Given $\sigmab$, the update at $v$ vanishes if $\!c\notin A_v$. If $\!c\in A_v$, no neighbor of $v$ is
  erased, so $\sigmab$ fixes both retention probabilities $t_v(0),t_v(1)$. By
  \Cref{def:single-color-law,def:fixed-color-posterior-laplacian}, the remaining updates depend only on
  their respective pairs $(\tau_v,B_v)$, which are independent given $\sigmab$. Hence
  \begin{align*}
    \Var[\!c]{\mathsf{L}^{O_{\!c}}h\mid\sigmab} &=\sum_{v\in V_{\!c}}\Var[\!c]{\mathsf{L}^{O_{\!c}}_{v\!c}h\mid\sigmab}.
  \end{align*}

  Fix $\sigmab_{-v}$ with $\!c\in A_v$ throughout the calculation. Since $\sigmab$ fixes the retention
  probability, \Cref{def:single-color-law} gives
  $\Pr[\!c]{B_v=1\mid\sigmab,\tau_v}=t_v(X_v^{\!c})=\Pr[\!c]{B_v=1\mid\sigmab}$.
  Thus, given $\sigmab$, the coin $B_v$ is independent of $\tau_v$, the only randomness in the bracket in
  \Cref{obs:posterior-update-residual}. Applying \Cref{fact:bernoulli-variance} under this conditional
  distribution gives
  \begin{align*}
    &\Var[\!c]{\mathsf{L}^{O_{\!c}}_{v\!c}h\mid\sigmab}
    =\Var[\!c]{\frac{B_v}{t_v(X_v^{\!c})}
    \bigl(\mathscr{L}_v h-\E[\!c]{\mathscr{L}_v h\mid\sigmab_{-v},\tau_v}\bigr)\,\Bigm|\,\sigmab}\\
    &\quad=\Var[\!c]{\E[\!c]{\mathscr{L}_v h\mid\sigmab_{-v},\tau_v}\mid\sigmab}
    +\bigl(t_v(X_v^{\!c})^{-1}-1\bigr)
    \E[\!c]{\bigl(\mathscr{L}_v h-\E[\!c]{\mathscr{L}_v h\mid\sigmab_{-v},\tau_v}\bigr)^2\mid\sigmab}.
  \end{align*}
  If $\sigma_v\ne\!c$, then $\tau_v=\sigma_v$ and the first term vanishes. If $\sigma_v=\!c$, then
  $\tau_v$ has its marginal distribution, uniform on $A_v\setminus\{\!c\}$. Averaging over $\sigma_v$ and
  using $t_v(X_v^{\!c})^{-1}-1\le\epsilon_v$ gives
  \begin{align}
    \E[\sigmab\sim\mu]{\Var[\!c]{\mathsf{L}^{O_{\!c}}_{v\!c}h\mid\sigmab}\mid\sigmab_{-v}}
    &\le \frac{1}{k_v}\Var[\!c]{\E[\!c]{\mathscr{L}_v h\mid\sigmab_{-v},\tau_v}\mid\sigmab_{-v}}\notag\\
    &\qquad{}+\epsilon_v\E[\!c]{\Var[\!c]{\mathscr{L}_v h\mid\sigmab_{-v},\tau_v}\mid\sigmab_{-v}}\notag\\
    &\le \max\{k_v^{-1},\epsilon_v\}\,\E[\mu]{(\mathscr{L}_v h)^2\mid\sigmab_{-v}}.
    \label{eq:single-site-coin-variance}
  \end{align}
  The last inequality follows from total variance given $\sigmab_{-v}$, since
  $\E[\mu]{\mathscr{L}_v h\mid\sigmab_{-v}}=0$.
  Bound the maximum by $k_v^{-1}+\epsilon_v$, average over $\sigmab_{-v}$, and sum over $v$. For fixed
  $\sigmab_{-v}$, $\mathscr{L}_v^2=(k_v/\bar k_v)\mathscr{L}_v$. Using $\bar k_v\ge s$ and
  $\sum_v\mathscr{L}_v=\mathscr{L}$ gives
  \begin{align*}
    \sum_v\E[\mu]{k_v^{-1}(\mathscr{L}_vh)^2} &=\sum_v\frac{1}{\bar k_v}\inner{h}{\mathscr{L}_vh}\le\frac1s\inner{h}{\mathscr{L}h}.
  \end{align*}
  The $\epsilon_v$ terms sum to at most $\norm{h}_\epsilon^2$ by \Cref{def:epsilon-seminorm}. Hence
  \begin{align*}
    \E[\sigmab\sim\mu]{\Var[\!c]{(\mathsf{L}^{O_{\!c}}h)(\sigmab)\mid\sigmab}} &\le \frac1s\inner{h}{\mathscr{L}h}+\norm{h}_\epsilon^2.
  \end{align*}
  Finally, $k_v/\bar k_v\ge 1/(1+r)$ gives $\mathscr{L}\succeq\+L/(1+r)$. Its gap is therefore at least
  $1/((1+r)a_0)$, so $\inner{h}{\mathscr{L}h}\le (1+r)a_0\normu{\mathscr{L}h}^2$, as required.
\end{proof}

\section{The Poincar\'e Inequality for the Antiferromagnetic Potts Model}\label{sec:potts-proof}

We prove \Cref{thm:potts-poincare} by revealing a random subgraph on which the Potts spins form a proper
coloring. We also reveal the spins at vertices whose degree in this subgraph is too large to guarantee
sufficient slack. Given this record, \Cref{thm:lists} bounds the conditional variance. We use
\Cref{lem:localisation-variance-comparison} to show that, on average, the posterior retains almost all of
the original variance.

\begin{definition}[Edge observation]\label{def:potts-observation}
  Fix a feasible pinning with free set $U$. Draw the free spins from the pinned
  Potts distribution $\nu$ and extend them by the pinned spins to a configuration $\sigmab$ on $V$. Put
  $\vartheta=1-\beta$ and $h=q-\vartheta\Delta$.
  Given $\sigmab$, form a spanning subgraph $H$ by retaining each bichromatic edge independently with
  probability $\vartheta$. Set
  \begin{align*}
    B&=\{v\in U:q-d_H(v)<h/2\}, \qquad Y=(H,\sigmab_B).
  \end{align*}
\end{definition}

For $0<\beta<1$, sampling $H$ is the observation step of event-field dynamics with tilt
$\beta$~\cite{CJMYZ26}. Throughout the proof for this range of $\beta$, suppose $h\ge q/r$ and $h$ is
sufficiently large in terms of $r\ge1$. All expectations below use the joint distribution of
$(\sigmab,Y)$.

\begin{claim}\label{clm:potts-given-record}
  For every $f\colon\supp(\nu)\to\R$, with $a=a_{2r}$ from \Cref{thm:lists},
  \begin{align}\label{eq:potts-conditional-poincare}
    \E{\Var{f\mid Y}} &\le a\sum_{v\in U}\E[\sigmab,Y]{\Var{f\mid\sigmab_{-v},Y}}
    \le a\sum_{v\in U}\E[\sigmab\sim\nu]{\Var[\nu]{f\mid\sigmab_{-v}}}.
  \end{align}
\end{claim}

\begin{proof}
  Given $Y$, the spins outside $W=U\setminus B$ are fixed. Every compatible proper coloring of $H$ has
  the same joint weight $\vartheta^{|E(H)|}\beta^{|E|-|E(H)|}$. Thus the spins in $W$ form a uniform list
  coloring of $H[W]$, where the list at $v$ excludes the colors of its $H$-neighbors outside $W$. In
  particular,
  \begin{align*}
    |L_Y(v)|-d_{H[W]}(v)&\ge q-d_H(v)\ge h/2\ge q/(2r).
  \end{align*}
  Apply \Cref{thm:lists} with $s=h/2$ and parameter $2r$, then average over $Y$. The second inequality
  follows from total variance given $\sigmab_{-v}$.
\end{proof}

To deduce a Poincar\'e inequality for $\nu$ from \Cref{clm:potts-given-record},
it suffices to show that conditioning on $Y$ preserves a constant fraction of $\Var[\nu]{f}$ on average.

\begin{lemma}\label{lem:potts-conservation}
  For every $f\colon\supp(\nu)\to\R$,
  \begin{align*}
    \E{\Var{f\mid Y}} &\ge \bigl(1-O_r(h^{-1})\bigr)\Var[\nu]{f}.
  \end{align*}
\end{lemma}

\begin{proof}[Proof of \Cref{thm:potts-poincare}]
  Set $r=1+1/\delta$. The assumption $q\ge(1+\delta)\vartheta\Delta$ gives both $h\ge q/r$ and
  $h\ge\delta(1-\beta)\Delta$. For $0<\beta<1$ and sufficiently large $\Delta$, the coefficient in
  \Cref{lem:potts-conservation} is at least $1/2$. Combining that lemma with
  \Cref{clm:potts-given-record} gives Poincar\'e constant at most $2a_{2r}$, uniformly over pinnings. At
  $\beta=0$, the pinned distribution is uniform over the proper colorings of a list-coloring instance
  with slack at least $q-\Delta=h$, so \Cref{thm:lists} applies directly with parameter $2r$. At
  $\beta=1$, the free spins are independent and variance tensorizes with constant one. Thus
  $a_\delta=\max\{2a_{2r},1\}$ works throughout.
\end{proof}

\subsection{Variance retained by the edge observation}

Write $K g=\E{g(Y)\mid\sigmab}$ and $K^* f=\E{f(\sigmab)\mid Y}$. To bound the variance explained by $Y$,
we use the walk $Y\to\sigmab\to Y'$, which draws spins from their posterior and then draws a fresh record
given those spins. Its kernel is $P=K^*K$, and $D=\mathrm{Id}-P$ is its rate-one Laplacian. This
reversible walk is irreducible since every spin configuration gives positive probability to the same
empty record $E(H)=B=\varnothing$.

\begin{proof}[Proof of \Cref{lem:potts-conservation}]
  We apply \Cref{lem:localisation-variance-comparison} on the record space, taking the observed variable
  to be $\sigmab$. Once $\sigmab$ is known, the second step of the walk redraws $Y$ from its conditional
  distribution. At rate $\kappa\in(0,1]$ this gives the posterior Laplacian $\kappa Q_{\sigmab}$, where
  $Q_{\sigmab}g=g(Y)-(Kg)(\sigmab)$. In particular,
  \begin{align*}
    \E{Q_{\sigmab}g\mid Y}&=Dg, & \E{(Q_{\sigmab}g)^2}&=\E[\sigmab\sim\nu]{\Var{g\mid\sigmab}}=\langle g,Dg\rangle_\pi,
  \end{align*}
  where $\pi=\Law(Y)$. Expanding the square gives
  \begin{align*}
    \E{(Dg-\kappa Q_{\sigmab}g)^2} &=(1-2\kappa)\norm{Dg}_\pi^2+\kappa^2\langle g,Dg\rangle_\pi.
  \end{align*}
  Thus \eqref{eq:observation-laplacian-comparison} with $b=1-\kappa$ is equivalent to the Bochner
  inequality $D^2\succeq\kappa D$. Once it holds, \Cref{lem:localisation-variance-comparison} and total
  variance give $\Var{Kg}\le b\Var{g}$. On centered functions $K$ and $K^*$ have the same norm, so
  $\Var{K^*f}\le b\Var[\nu]{f}$. By total variance this is the desired conclusion when $b=O_r(h^{-1})$.

  It remains to verify the Bochner inequality. Since $D-D^2=PD$, we need
  $\langle g,PDg\rangle\le b\langle g,Dg\rangle$. Both quadratic forms can be written as expected
  conditional variances,
  \begin{align*}
    \langle g,PDg\rangle&=\langle Kg,(\mathrm{Id}-KK^*)Kg\rangle_\nu=\E{\Var{Kg\mid Y}}, &\langle g,Dg\rangle&=\E[\sigmab\sim\nu]{\Var{g\mid\sigmab}}.
  \end{align*}
  By \eqref{eq:potts-conditional-poincare}, it suffices to bound the single-site variances of $Kg$. Let
  $H_i$ be the set of retained edges incident to $i\in U$. The local record $Y_i$ consists of $H_i$ and,
  if $i\in B$, the spin $\sigma_i$.
  Put $g_i=\E{g(Y)\mid\sigmab,H_i}$. This is a function of $(\sigmab_{-i},Y_i)$. Indeed, the remaining
  edges are drawn using only $\sigmab_{-i}$, their outcomes together with $H_i$ determine $B$, and $Y_i$
  supplies $\sigma_i$ whenever it is recorded. Since $\E{g_i\mid\sigmab}=Kg$,
  \eqref{eq:potts-conditional-poincare} and the single-site estimate in \Cref{clm:potts-single-site}
  below give, with $\alpha=2/h+4q/h^2$,
  \begin{align*}
    \E{\Var{Kg\mid Y}} &\le a\sum_{i\in U}\E[\sigmab\sim\nu]{\Var[\nu]{Kg\mid\sigmab_{-i}}} \le \frac{a\alpha}{1-\alpha}\sum_{i\in U}\E[\sigmab\sim\nu]{\Var{g_i\mid\sigmab}} .
  \end{align*}
  To sum over $i$, fix $\sigmab$. The record is now a function of independent Bernoulli variables on the
  bichromatic edges. Expand $g$ in the orthonormal basis of products of the centered, normalized edge
  indicators, with coefficients $\widehat g(S)$ indexed by sets of these edges. Conditioning on $H_i$
  keeps precisely the products supported on the star of $i$. A nonempty edge set is contained in at most
  two stars, so
  \begin{align*}
    \sum_{i\in U}\Var{g_i\mid\sigmab} &=\sum_{S\ne\varnothing}\widehat g(S)^2\,|\{i\in U:i\in e\text{ for every }e\in S\}| \le 2\sum_{S\ne\varnothing}\widehat g(S)^2=2\Var{g\mid\sigmab}.
  \end{align*}
  Averaging over $\sigmab$ proves the Bochner inequality with $b=2a\alpha/(1-\alpha)$. Since $q/h\le r$,
  this is $O_r(h^{-1})$ and is less than one for sufficiently large $h$.
\end{proof}

\begin{claim}\label{clm:potts-single-site}
  For every $i\in U$ and $u=u(\sigmab_{-i},Y_i)$,
  \begin{align*}
    \Var[\sigmab\sim\nu]{\E{u\mid\sigmab}\mid\sigmab_{-i}} &\le\frac{\alpha}{1-\alpha}\E[\sigmab\sim\nu]{\Var{u\mid\sigmab}\mid\sigmab_{-i}}, \qquad \alpha=\frac2h+\frac{4q}{h^2}.
  \end{align*}
\end{claim}

\begin{proof}
  Fix $\sigmab_{-i}=\boldsymbol\tau$. By total variance, the claim says that the conditional expectation
  $u(Y_i)\mapsto\E{u\mid\sigma_i,\boldsymbol\tau}$ has squared norm at most $\alpha$ on centered
  functions. Composing this map with its adjoint gives the color walk $\sigma_i\to Y_i\to\sigma_i'$. It
  therefore suffices to couple one step of this walk from any two starting colors with disagreement
  probability at most $\alpha$~\cite{LP17}.

  From starting colors $x,x'$, mark the same set $J$ of incident edges by independent coins of mean
  $\vartheta$. For each start, discard the marks on edges whose other endpoint has the starting color.
  This samples $H_i$ with the required distribution. If $|J|\le q-h/2$, neither start reveals its spin.
  Given $H_i$, the new spin is uniform on the colors allowed by the retained edges, by the same
  joint-weight calculation as in \Cref{clm:potts-given-record}. Let
  $A(J)=[q]\setminus\{\tau_j:ij\in J\}$. For starting colors $x$ and $x'$, the sets of available colors
  are $A(J)\cup\{x\}$ and $A(J)\cup\{x'\}$, respectively. Both contain $A(J)$, and each has size at most
  $|A(J)|+1$. A maximal coupling therefore disagrees with probability at most $1/(|A(J)|+1)\le 2/h$.

  On the complementary event we bound disagreement by one. Since $|J|$ has mean and variance at most
  $\vartheta\Delta=q-h$, Chebyshev's inequality gives $\Pr{|J|>q-h/2}\le4q/h^2$. The total disagreement
  probability is at most $2/h+4q/h^2=\alpha$.
\end{proof}

\section{Approximate Tensorization of Entropy}\label{sec:entropy}

Let $\mu$ be a Gibbs distribution defined on a graph $G=(V,E)$, and let $\Omega=\supp(\mu)$ be its support.
We assume that for every nonempty $U\subseteq V$ and every feasible pinning $\tau$ on $V\setminus U$, the
Glauber dynamics for the conditional distribution $\mu^\tau$ is irreducible.
We use a degree-restricted version of entropic independence~\cite{AJKPV22}.

\begin{condition}[Degree-restricted entropic independence]\label{cond:degree-EI}
  Let $d, C \ge 1$.
  We say that $\mu$ satisfies \emph{degree-restricted entropic independence at threshold $d$ with
  constant $C$} if for
  every $U\subseteq V$, every feasible pinning $\tau$ on $V\setminus U$, and every distribution $\nu$
  with $\nu \ll \mu^\tau$,
  \begin{align}\label{eq:degree-EI}
    \sum_{v\in I}\KL\tp{\nu_v\Vert\mu^\tau_v}\le C\,\KL\tp{\nu\Vert\mu^\tau},
  \end{align}
  where $I \subseteq U$ denotes the set of vertices with $\mathrm{deg}_{G[U]}(v)\le d$.
\end{condition}

\subsection{Tensorization of entropy via degree-restricted entropic independence}

\begin{theorem}\label{thm:scan-EI-to-AT}
  Let $\Delta$ be a positive integer upper bound on the maximum degree of $G$, and let
  $\zeta:[0,1]\to[1,\infty)$ be nondecreasing with
  \begin{align*}
    I(\zeta)\defeq\int_0^1 \frac{\zeta(x)-1}{x}\dif x<\infty, \qquad K_\zeta\defeq 4^{4(\zeta(1)-1)}\exp\bigl(4I(\zeta)\bigr).
  \end{align*}
  Suppose $\Delta\ge 3K_\zeta$ and $\mu$ satisfies degree-restricted entropic independence at every integer
  threshold $1\le d\le\Delta$ with constant $\zeta(d/\Delta)$. Then, for every $U\subseteq V$ and every
  feasible pinning $\tau$ on $V\setminus U$, the approximate tensorization constant of $\mu^\tau$ is at
  most $2K_\zeta$.
\end{theorem}

\begin{proof}
  Let $C$ be the maximum approximate tensorization constant over all feasible pinnings of $\mu$, that is,
  \begin{equation}\label{eq:scan-tensorisation-constant}
    C\defeq\max_{U\subseteq V}\ \max_{\tau\text{ feasible on }V\setminus U} A(\mu^\tau),
  \end{equation}
  where $A(\nu)$ denotes the constant in \Cref{def:AT} for $\nu$.
  We will show that $C\le 2K_\zeta$, which proves the theorem.
  Fix $U\subseteq V$ and a feasible pinning $\tau$ on $V\setminus U$ that achieves the maximum.
  Every further pinning of $\mu^\tau$ is a pinning of $\mu$, and $G[U]$ has maximum degree at most $\Delta$.
  Thus we may replace $(\mu,G)$ by $(\mu^\tau,G[U])$ and assume that $U=V$.

  Following the localization schemes of~\cite{CE22,CCYZ25}, we reveal spins gradually and use
  Gr\"onwall's inequality to bound the resulting loss of entropy.

  \medskip\noindent\textbf{Denoising process.}
  Let $R_t$ be the set of vertices whose spins have been revealed by time $t$. We start with
  $R_0=\emptyset$ and proceed as follows.
  \begin{enumerate}
    \item We first assign each vertex $v\in V$ an independent clock that rings at time $r_v\sim\unif(0,1)$.
    \item When the clock at $v$ rings at time $t$, let $R_{t^-}=\bigcup_{s<t}R_s$ be the set revealed
      just before the ring.
      If $\deg_{G[V\setminus R_{t^-}]}(v)\le4\Delta(1-t)^{1/4}$, set $R_t=R_{t^-}\cup\{v\}$.
      Otherwise, set $R_t=R_{t^-}$ and skip $v$ until time $1$.
    \item At time $t = 1$, we set the revealed set to be $R_1 \defeq V$.
  \end{enumerate}
  Draw $\sigmab\sim\mu$ independently of the clocks and set $Y_t=\sigmab_{R_t}$ for $0\le t\le1$.

  \medskip\noindent\textbf{Conservation of entropy.}
  Fix $f:\Omega\to\R_{\ge0}$. Let $\mu_t=\Law(\sigmab\mid Y_t)$ be the posterior distribution at time $t$ and write
  \begin{align*}
    \+E(t)\defeq\E{\Ent[\mu_t]{f}}.
  \end{align*}
  Set $T=1-\Delta^{-2}$ and $x_t=\min\{1,4(1-t)^{1/4}\}$.
  We first show that for every $0\le t<T$,
  \begin{equation}\label{eq:scan-entropy-rate}
    \limsup_{h\downarrow0}\frac{\+E(t)-\+E(t+h)}{h}
    \le\frac{\zeta(x_t)}{1-t}\+E(t).
  \end{equation}

  For $S\subseteq V$, let $H_S\defeq\E[\sigmab\sim\mu]{\Ent[\mu]{f\mid\sigmab_S}}$.
  Since $R_t$ is independent of $\sigmab$, conditioning on $R_t$ gives $\+E(t)=\E{H_{R_t}}$.

  Fix $0\le t<t+h\le T$. Let $I_t$ be the set of vertices in $V\setminus R_t$ whose degree in
  $G[V\setminus R_t]$ is at most $4\Delta(1-t)^{1/4}$.
  Condition on the history of all clock rings through time $t$, including those at skipped vertices.
  The remaining ring times are independent and uniform on $(t,1)$, so each of these clocks rings in
  $(t,t+h]$ with probability $h/(1-t)$. Skipped vertices cannot be revealed in this interval.
  The probability of two or more rings is $O(h^2)$ for fixed $t$.
  If exactly one clock rings and its vertex is revealed, that vertex must lie in $I_t$ because the degree
  threshold is nonincreasing.
  As $H_S\ge H_{S\cup\{v\}}$ by the entropy chain rule, we obtain
  \begin{equation}\label{eq:diff-1}
    \+E(t)-\+E(t+h)
    \le \frac{h}{1-t}\E{\sum_{v\in I_t}\bigl(H_{R_t}-H_{R_t\cup\{v\}}\bigr)}+O(h^2).
  \end{equation}
  Given $Y_t$, the posterior $\mu_t$ is the distribution obtained by pinning the spins on $R_t$.
  Take $d=\min\{\Delta,\lfloor 4\Delta(1-t)^{1/4}\rfloor\}$. Since $t<T$, we have
  $4\Delta(1-t)^{1/4}\ge4\sqrt\Delta$, so $1\le d\le\Delta$.
  The set $I$ in~\eqref{eq:degree-EI} is then $I_t$, and $\zeta(d/\Delta)\le\zeta(x_t)$.
  If $\E[\mu_t]{f}>0$, apply~\eqref{eq:degree-EI} to $\nu=f\mu_t/\E[\mu_t]{f}$ and use the entropy chain
  rule to obtain
  \begin{align*}
    \sum_{v\in I_t}\bigl(\Ent[\mu_t]{f}-\E[\sigmab\sim\mu_t]{\Ent[\mu_t]{f\mid\sigma_v}}\bigr) =\sum_{v\in I_t}\Ent[\sigmab\sim\mu_t]{\E[\mu_t]{f\mid\sigma_v}} \le\zeta(x_t)\Ent[\mu_t]{f}.
  \end{align*}
  Averaging first over the revealed spins given $R_t$ and then over $R_t$ gives
  \begin{align*}
    \E{\sum_{v\in I_t}\bigl(H_{R_t}-H_{R_t\cup\{v\}}\bigr)} \le \zeta(x_t)\+E(t).
  \end{align*}
  Substituting into~\eqref{eq:diff-1}, dividing by $h$ and taking the limit superior as $h\downarrow0$
  proves~\eqref{eq:scan-entropy-rate}.

  Since $0\le H_S\le H_\emptyset$ and the probability of a clock ring in an interval of length $h$ is at
  most $|V|h$,
  $\+E$ is Lipschitz on $[0,T]$. Thus the left-hand side of~\eqref{eq:scan-entropy-rate} equals
  $-\+E'(t)$ almost everywhere.
  Applying Gr\"onwall's inequality and using $\+E(0)=\Ent[\mu]{f}$ gives
  \begin{equation}\label{eq:scan-entropy-conservation}
    \+E(T)\ge (1-T)\exp\left(-\int_0^T\frac{\zeta(x_t)-1}{1-t}\dif t\right)\+E(0)
    \ge \frac{1-T}{K_\zeta}\Ent[\mu]{f}.
  \end{equation}
  For the last inequality, extend the integral to $1$. The part up to $1-4^{-4}$ contributes
  $4(\zeta(1)-1)\log 4$, and substituting $x=4(1-t)^{1/4}$ in the remaining part gives $4I(\zeta)$.

  For $S\subseteq V$, let $S_1,\ldots,S_k$ be the connected components of $G[V\setminus S]$.
  Given $\sigmab_S$, the spin configurations on these components are independent.
  Tensorizing entropy over the components and averaging over $\sigmab_S$ gives the first inequality below.
  For each nonsingleton component $S_i$, apply~\eqref{eq:scan-tensorisation-constant} after pinning
  $V\setminus S_i$ and average over those spins. Keeping the singleton terms unchanged gives
  \begin{align*}
    H_S \le \sum_{i=1}^k H_{V\setminus S_i} \le C\sum_{i:\,|S_i|\ge2}\sum_{u\in S_i}H_{V\setminus\{u\}} +\sum_{i:\,|S_i|=1}\sum_{u\in S_i}H_{V\setminus\{u\}}.
  \end{align*}
  Taking $S=R_T$ and averaging over the clocks, we obtain
  \begin{align*}
    \+E(T) \le \sum_{v \in V} \tp{p^{\mathrm{iso}}_v + C (p^{\mathrm{out}}_v-p^{\mathrm{iso}}_v)} H_{V \setminus \{v\}},
  \end{align*}
  where $p_v^{\mathrm{out}}\defeq\Pr{v\notin R_T}$ is the probability that $v$ is still unrevealed at
  time $T$, and $p_v^{\mathrm{iso}}\defeq\Pr{v\notin R_T,\ N(v)\subseteq R_T}$ is the probability that
  $v$ is unrevealed but all its neighbors are revealed.
  Since $1-T=\Delta^{-2}$, combining~\eqref{eq:scan-entropy-conservation} with
  \Cref{lemma:skipped-vertices} below gives
  \begin{align*}
    \Ent[\mu]{f} \le K_\zeta\bigl(1+\Delta^{-3} +C(\Delta^{-1}+\Delta^{-2}+\Delta^{-3})\bigr) \sum_{v\in V}H_{V\setminus\{v\}}.
  \end{align*}
  Recall that $H_{V\setminus\{v\}}=\E[\sigmab\sim\mu]{\Ent[\mu]{f\mid\sigmab_{-v}}}$.
  Since we chose $\mu$ to attain the maximum in~\eqref{eq:scan-tensorisation-constant}, \Cref{def:AT} now gives
  \begin{align*}
    C\le K_\zeta\tp{1+\Delta^{-3}}+K_\zeta\tp{\Delta^{-1}+\Delta^{-2}+\Delta^{-3}}C.
  \end{align*}
  Since $\Delta\ge 3K_\zeta\ge 3$ and $C<\infty$, solving the inequality above for $C$ yields $C\le 2K_\zeta$.
\end{proof}

\begin{lemma}\label{lemma:skipped-vertices}
  Consider the denoising process on a graph $G=(V,E)$ with maximum degree at most $\Delta\ge1$, and let
  $T=1-\Delta^{-2}$.
  For every $v\in V$,
  $p_v^{\mathrm{iso}}\le p_v^{\mathrm{out}}\le\Delta^{-2}+\Delta^{-5}$
  and
  $p_v^{\mathrm{out}}-p_v^{\mathrm{iso}}\le\Delta^{-3}+(\Delta+1)\Delta^{-5}$.
\end{lemma}
\begin{proof}
  For $t<1$, we say that $v$ is \emph{skipped by time $t$} if $r_v\le t$ but $v\notin R_t$, that is, the
  clock at $v$ has rung but the degree condition failed. A skipped vertex stays unrevealed until time
  $1$. Hence, for $t<1$, every unrevealed vertex $v\notin R_t$ is either \emph{unrung} ($r_v>t$) or
  skipped by time $t$.

  We first show that for every $v\in V$,
  \begin{equation}\label{eq:scan-skip-probability}
    \Pr{v\text{ is skipped by time }T}\le\Delta^{-5}.
  \end{equation}
  Let $\rho(t)$ be the maximum, over $v\in V$, of the probability that $v$ is skipped by time $t$.
  Let $D_v(s)=|N(v)\setminus R_{s^-}|$ be the number of unrevealed neighbors of $v$ just before time $s$.
  Since the other clocks are independent of $r_v$, conditioning on $r_v=s$ or on $r_v>s$ gives the same
  distribution for the history strictly before $s$.
  Integrating over $r_v$ and using $\Pr{r_v>s}=1-s$ gives
  \begin{align*}
    \Pr{v\text{ is skipped by time }t}
    &=\int_0^t\Pr{D_v(s)>4\Delta(1-s)^{1/4}\mid r_v>s}\dif s\\
    &=\int_0^t\Pr{r_v>s,\ D_v(s)>4\Delta(1-s)^{1/4}}\frac{\dif s}{1-s}.
  \end{align*}
  If $4(1-s)^{1/4}\ge1$, the event in the integrand is empty since $\deg_G(v)\le\Delta$. Suppose
  $4(1-s)^{1/4}<1$ and $s\le T$. For fixed $s$, almost surely no clock rings exactly at $s$. Thus every
  neighbor counted by $D_v(s)$ is unrung or skipped at $s$, so if $D_v(s)>4\Delta(1-s)^{1/4}$, then $v$
  has either more than $2\Delta(1-s)^{1/4}$ unrung neighbors or more than $2\Delta(1-s)^{1/4}$ neighbors
  skipped by time $s$.
  \begin{itemize}
    \item The number of unrung neighbors of $v$ at time $s$ is binomial with mean at most $\Delta(1-s)$.
      Since $(1-s)^{3/4}<4^{-3}$, this mean is at most $\frac{1}{128}\cdot2\Delta(1-s)^{1/4}$. By the
      tail bound $\Pr{\mathrm{Bin}(n,p)\ge k}\le(\e np/k)^k$, the probability of the first event is at
      most $(\e/128)^{2\Delta(1-s)^{1/4}}$. Since $s\le T$, we have $2\Delta(1-s)^{1/4}\ge2\sqrt\Delta$,
      and thus the probability is at most $\e^{-7\sqrt\Delta}$.
    \item By Markov's inequality, the probability of the second event is at most
      $\frac{\Delta\rho(s)}{2\Delta(1-s)^{1/4}}=\frac{\rho(s)}{2(1-s)^{1/4}}$.
  \end{itemize}
  Dropping the event that $v$ is unrung and taking the maximum over $v$, we obtain
  \begin{align*}
    \rho(t)\le\int_0^t\tp{\e^{-7\sqrt\Delta}+\frac{\rho(s)}{2(1-s)^{1/4}}}\frac{\dif s}{1-s} \qquad(0\le t\le T).
  \end{align*}
  Since $\int_0^T\frac{\dif s}{1-s}=2\log\Delta$ and
  $\int_0^T\frac{\dif s}{2(1-s)^{5/4}}=2(\sqrt\Delta-1)$, Gr\"onwall's inequality gives
  \begin{align*}
    \rho(T)\le2\log\Delta\cdot\e^{-7\sqrt\Delta}\e^{2(\sqrt\Delta-1)}\le2\log\Delta\cdot\e^{-5\sqrt\Delta}\le\Delta^{-5},
  \end{align*}
  which proves \eqref{eq:scan-skip-probability}.

  Now, we have $p_v^{\mathrm{iso}}\le p_v^{\mathrm{out}}$ by definition. If $v\notin R_T$, then either
  $r_v>T$, which happens with probability $1-T=\Delta^{-2}$, or $v$ is skipped by time $T$.
  By~\eqref{eq:scan-skip-probability}, $p_v^{\mathrm{out}}\le\Delta^{-2}+\Delta^{-5}$.
  Next, $p_v^{\mathrm{out}}-p_v^{\mathrm{iso}}$ is the probability that $v\notin R_T$ and some
  $u\in N(v)$ satisfies $u\notin R_T$. On this event, either $r_v>T$ and $r_u>T$, or one of $v$ and $u$
  is skipped by time $T$. By independence of the clocks, a union bound over $u\in N(v)$
  and~\eqref{eq:scan-skip-probability},
  \begin{align*}
    p_v^{\mathrm{out}}-p_v^{\mathrm{iso}} \le\sum_{u\in N(v)}\Pr{r_v>T}\Pr{r_u>T}+(\Delta+1)\Delta^{-5} \le\Delta^{-3}+(\Delta+1)\Delta^{-5}. &\qedhere
  \end{align*}
\end{proof}

\subsection{Marginal sensitivity, entropic independence, and mixing}

Let $\mu$ be a probability distribution on a finite product space
$\prod_{v\in V}\Omega_v$. An external field is a family of nonnegative functions
$\lambda_v:\Omega_v\to\R_{\ge0}$. If $Z_\lambda=\E[\mu]{\prod_{v\in V}\lambda_v(\sigma_v)}>0$,
the tilted distribution is given by
\begin{align*}
  (\lambda\ast\mu)(\sigmab)=Z_\lambda^{-1}\mu(\sigmab)\prod_{v\in V}\lambda_v(\sigma_v).
\end{align*}
We take $\lambda_v\equiv1$ at every site where the field is unspecified.
We establish entropic independence from spectral independence
and the following marginal sensitivity condition, a slightly refined version of marginal stability
introduced in~\cite{CFYZ22}.

\begin{condition}[Marginal sensitivity]\label{cond:sensitivity}
  Let $\delta,\epsilon\ge0$.
  \begin{enumerate}[(a)]
    \item $\mu$ has \emph{upper sensitivity $\delta$} if for any $v\in V$, any $c\in\Omega_v$, and any
      feasible pinning $\tau$ on $V\setminus\set{v}$,
      \begin{align*}
        \mu(\sigma_v=c\mid\tau)\le \e^{\delta}\mu_v(c).
      \end{align*}
    \item $\mu$ has \emph{lower sensitivity $\epsilon$} if for every $v\in V$ and every family
      $\lambda=(\lambda_u)_{u\in V\setminus\set{v}}$ with $\lambda_u:\Omega_u\to[0,2]$,
      $\E[\mu_u]{\lambda_u}\ge\frac12$
      and $\E[\mu]{\prod_{u}\lambda_u(\sigma_u)}>0$, for any $c \in \Omega_v$,
      \begin{align*}
        (\lambda\ast\mu)_v(c)\ge \e^{-\epsilon}\mu_v(c).
      \end{align*}
  \end{enumerate}
\end{condition}

\begin{theorem}\label{thm:var-to-EI}
  Let $C\ge1$ and $\delta\ge0$. Suppose that $\mu$ has upper sensitivity $\delta$
  and that $\mu^\tau$ is $C$-spectrally independent for every feasible pinning $\tau$,
  including the empty pinning. Then $\mu$ exhibits
  $4C(1+\delta)$-entropic independence, i.e., every distribution $\nu\ll\mu$
  satisfies
  \begin{align*}
    \sum_{v\in V}\KL\tp{\nu_v\Vert\mu_v}\le 4C(1+\delta)\,\KL\tp{\nu\Vert\mu}.
  \end{align*}
  If, in addition, $\mu$ has lower sensitivity $\epsilon$ and
  $\log C+2\sqrt{\delta+\epsilon}\le\frac12$, then $\mu$ exhibits
  $\bigl(1+2\log C+4\sqrt{\delta+\epsilon}\bigr)$-entropic independence.
\end{theorem}

Following~\cite{CFYZ22}, we express entropic independence as a Brascamp--Lieb inequality (product domination).
This is the product-space version of the characterization in~\cite{AJKPV22} and a special case of entropy
duality~\cite{CCE09}.
Marginal sensitivity bounds the range of the extremizing functions. Within this
range, spectral independence under small external fields controls the second
derivative in an interpolation argument.

\begin{lemma}\label{lem:product-domination}
  Let $\theta\in(0,1)$.
  The following are equivalent:
  \begin{enumerate}[(a)]
    \item $\mu$ exhibits $1/\theta$-entropic independence, i.e.,
      $\theta \sum_{v\in V}\KL\tp{\nu_v\Vert\mu_v}\le\KL\tp{\nu\Vert\mu}$
      for every $\nu\ll\mu$.
    \item Every family of functions $f_v:\Omega_v\to\R_{\ge0}$ ($v\in V$)
      satisfies the Brascamp--Lieb inequality
      \begin{align*}
        \E[\mu]{\prod_{v\in V}f_v(\sigma_v)} \le\prod_{v\in V}\tp{\E[\mu_v]{f_v^{1/\theta}}}^\theta.
      \end{align*}
  \end{enumerate}
\end{lemma}

\begin{proof}
  For real functions $h_v$ on $\Omega_v$, write $H=\theta\sum_v h_v(\sigma_v)$.
  Assume (a). The variational formula for relative entropy gives, for each $\nu\ll\mu$,
  \begin{align*}
    \E[\nu]{H}-\KL(\nu\Vert\mu) \le \theta\sum_{v\in V}\log\E[\mu_v]{\exp(h_v)}.
  \end{align*}
  Taking the supremum over $\nu\ll\mu$ yields
  \begin{equation}\label{eq:EI}
    \log\E[\mu]{\exp(H)}\le\theta\sum_{v\in V}\log\E[\mu_v]{\exp(h_v)}.
  \end{equation}
  Setting $h_v=\theta^{-1}\log f_v$ and exponentiating proves (b) for positive
  $f_v$. The nonnegative case follows by continuity.

  Conversely, apply (b) with $f_v=\exp(\theta h_v)$ to obtain~\eqref{eq:EI}.
  For every $\nu\ll\mu$, the variational formula for the joint relative entropy now gives
  \begin{align*}
    \KL(\nu\Vert\mu) \ge \E[\nu]{H}-\log\E[\mu]{\exp(H)} \ge \theta\sum_{v\in V}\bigl(\E[\nu_v]{h_v}-\log\E[\mu_v]{\exp(h_v)}\bigr).
  \end{align*}
  Taking the supremum independently over each $h_v$ gives
  $\theta\sum_v\KL(\nu_v\Vert\mu_v)\le\KL(\nu\Vert\mu)$.
\end{proof}

\begin{lemma}\label{lem:product-interpolation}
  Suppose that $\mu^\tau$ is $C$-spectrally independent for every feasible pinning $\tau$,
  including the empty pinning. Let $\theta\in(0,1)$ and fix $0<l\le r$. Let $w_v:\Omega_v\to[l,r]$ satisfy
  $\E[\mu_v]{w_v}=1$ for each $v$. If $C\theta\bigl(1+\log(r/l)\bigr)\le 1$, then
  \begin{align}\label{eq:BL-normalized}
    \E[\mu]{\prod_{v\in V}w_v(\sigma_v)^\theta}\le1.
  \end{align}
\end{lemma}

\begin{proof}
  For $t\in[0,1]$, set $y_v=1-t+tw_v$, $h_v=(w_v-1)/y_v$, and
  \begin{align*}
    \phi(t)=\log\E[\mu]{\prod_v y_v(\sigma_v)^\theta}, \qquad \rho_t(\sigmab)\propto\mu(\sigmab)\prod_v y_v(\sigma_v)^\theta.
  \end{align*}
  Since $l>0$, the tilt preserves the support throughout $[0,1]$.
  Normalization gives $\phi(0)=\phi'(0)=0$, and differentiation gives
  \begin{align*}
    \phi''(t)=\theta^2\Var[\rho_t]{\sum_v h_v(\sigma_v)} -\theta\sum_v\E[(\rho_t)_v]{h_v^2}.
  \end{align*}
  Since each variance is at most the corresponding second moment, it suffices
  for concavity to show that $M(t)\le1/\theta$, where
  \begin{align*}
    M(t)=\max_{\tau,g} R_{\tau,g}(t),\qquad R_{\tau,g}(t)= \frac{\Var[\rho_t^\tau]{\sum_v g_v(\sigma_v)}} {\sum_v\Var[(\rho_t^\tau)_v]{g_v}}.
  \end{align*}
  We include all feasible pinnings, treating pinned spins as deterministic, and
  all families of one-site functions for which the denominator is positive.
  Testing a single nonconstant coordinate gives $M(t)\ge1$, and the hypothesis gives $M(0)\le C$.

  For each pinning, restrict each $g_v$ to the support of $(\rho_t^\tau)_v$
  and subtract its value at one reference spin. Scaling the resulting vector
  to have Euclidean norm one also preserves the ratio. On this fixed compact
  set the denominator is bounded away from zero uniformly in $t\in[0,1]$.
  Thus the maximum is attained and the derivatives $R'_{\tau,g}$ are uniformly
  bounded over all normalized families and all pinnings. Hence $M$ is Lipschitz.

  Fix a differentiability point $t\in(0,1)$ of $M$ and a maximizing pair
  $(\tau,g)$. Write $\pi=\rho_t^\tau$, $m=M(t)$, and abbreviate
  $g_v(\sigma_v)$ to $g_v$. Center the summands under $\pi$ and normalize
  so that $\sum_v\E[\pi]{g_v^2}=1$. Then $S=\sum_v g_v$ and $B=\sum_v g_v^2$
  satisfy $\E[\pi]{S^2}=m$ and $\E[\pi]{B}=1$.
  Holding this pair fixed gives $M'(t)=R'_{\tau,g}(t)$, since
  $M-R_{\tau,g}$ has a minimum at $t$. Put
  \begin{align*}
    a_u=\theta\left(h_u(\sigma_u)-\frac{l-1}{1-t+tl}\right),\qquad L(t)=\theta\frac{\mathrm d}{\mathrm dt}\log\frac{1-t+tr}{1-t+tl}.
  \end{align*}
  Then $0\le a_u\le L(t)$ by monotonicity of $x\mapsto(x-1)/(1-t+tx)$.
  By the quotient rule and $\E[\pi]{S^2-mB}=0$,
  \begin{equation}\label{eq:derivative-of-ratio}
    M'(t)=\theta\cov_\pi\left(S^2-mB,\sum_u h_u(\sigma_u)\right)
    =\sum_u\E[\pi]{a_u(S^2-mB)}.
  \end{equation}
  Varying $g_u$ by $\epsilon f(\sigma_u)$ at the maximum gives
  $\E[\pi]{(S-mg_u)f(\sigma_u)}=0$ for every $f$, so
  $\E[\pi]{S\mid\sigma_u}=m g_u$.
  Conditioning on $\sigma_u$ is a further pinning, so
  \begin{align*}
    \Var[\pi]{S\mid\sigma_u} \le m\sum_{v\ne u}\Var[\pi]{g_v\mid\sigma_u} \le m\E[\pi]{B-g_u^2\mid\sigma_u}.
  \end{align*}
  Consequently $\E[\pi]{S^2-mB\mid\sigma_u}\le m(m-1)g_u^2$.
  Since $a_u$ depends only on $\sigma_u$, \eqref{eq:derivative-of-ratio} gives
  $M'(t)\le L(t)m(m-1)$.

  Thus $(1-1/M)'\le L(t)(1-1/M)\le L(t)$ almost everywhere.
  Integrating yields
  \begin{align*}
    \frac1{M(t)}\ge\frac1C-\int_0^t L(s)\dif s \ge\frac1C-\theta\log(r/l)\ge\theta.
  \end{align*}
  It follows that $\phi''\le0$, so $\phi(1)\le0$, proving~\eqref{eq:BL-normalized}.
\end{proof}

\begin{proof}[Proof of \cref{thm:var-to-EI}]
  Fix $0<\theta<1$. By \Cref{lem:product-domination} and homogeneity, it suffices for $1/\theta$-entropic
  independence to prove~\eqref{eq:BL-normalized} for all nonnegative $w_v$ with $\E[\mu_v]{w_v}=1$.
  Restrict each $\Omega_v$ to $\supp(\mu_v)$. The normalized families form a compact set, so choose
  $w^\star$ maximizing $\E[\mu]{\prod_v w_v^\theta}$.

  Fix $v\in V$. Comparing $w^\star$ with the all-one family gives
  $\E[\mu]{\prod_{u\in V}(w_u^\star)^\theta}\ge 1$, and in particular
  $\E[\mu]{\prod_{u\ne v}(w_u^\star)^\theta}>0$. We may therefore define the tilted distribution
  $\rho(\sigmab)\propto\mu(\sigmab)\prod_{u\ne v}w_u^\star(\sigma_u)^\theta$, and set
  $r_v(c)\defeq\rho_v(c)/\mu_v(c)$ for $c\in\Omega_v$. Since $\rho$ reweights $\mu$ by a function of
  $\sigmab_{-v}$ alone, the conditional distribution of $\sigma_v$ given $\sigmab_{-v}$ is the same under
  $\rho$ and $\mu$. By upper sensitivity,
  \begin{align*}
    \rho_v(c)=\E[\sigmab\sim\rho]{\mu(\sigma_v=c\mid\sigmab_{-v})}\le\e^\delta\mu_v(c),
  \end{align*}
  so $r_v(c)\le\e^\delta$. On the other hand, holding $(w_u^\star)_{u\ne v}$ fixed, we have
  \begin{align*}
    \E[\mu]{\prod_{u\in V}(w_u^\star)^\theta} =\E[\mu]{\prod_{u\ne v}(w_u^\star)^\theta}\cdot\E[\rho_v]{(w_v^\star)^\theta} =\E[\mu]{\prod_{u\ne v}(w_u^\star)^\theta}\cdot\E[\mu_v]{r_v(w_v^\star)^\theta},
  \end{align*}
  so $w_v^\star$ maximizes $\E[\mu_v]{r_v w_v^\theta}$ among all $w_v:\Omega_v\to\R_{\ge0}$ with
  $\E[\mu_v]{w_v}=1$. Applying H\"older's inequality with exponents $1/(1-\theta)$ and $1/\theta$ gives
  \begin{align*}
    \E[\mu_v]{r_v w_v^\theta} \le\tp{\E[\mu_v]{r_v^{1/(1-\theta)}}}^{1-\theta}\tp{\E[\mu_v]{w_v}}^\theta =\tp{\E[\mu_v]{r_v^{1/(1-\theta)}}}^{1-\theta},
  \end{align*}
  with equality if and only if $w_v\propto r_v^{1/(1-\theta)}$. Since $\E[\mu_v]{r_v}=1$, Jensen's
  inequality gives $\E[\mu_v]{r_v^{1/(1-\theta)}}\ge 1$, and normalizing the equality condition yields
  \begin{align}\label{eq:coloring-extremal-weight}
    w_v^\star(c)
    =\frac{r_v(c)^{1/(1-\theta)}}{\E[\mu_v]{r_v^{1/(1-\theta)}}}
    \le\e^{\delta/(1-\theta)}.
  \end{align}

  For the first assertion, take $\theta=1/[4C(1+\delta)]$ and set $w_v=(1+w_v^\star)/2$.
  These weights have mean $1$ under $\mu_v$ and lie in $[1/2,(1+\e^{\delta/(1-\theta)})/2]$.
  Since $\theta\le1/4$, the interval condition in \Cref{lem:product-interpolation} at exponent $2\theta$
  follows from
  \begin{align*}
    2C\theta\bigl(1+\log(1+\e^{\delta/(1-\theta)})\bigr) \le 2C\theta\bigl(1+\log 2+\tfrac43\delta\bigr) \le 4C\theta(1+\delta)=1.
  \end{align*}
  As $w_v^\star\le w_v^2$ pointwise, the lemma gives
  \begin{align*}
    \E[\mu]{\prod_v(w_v^\star)^\theta} \le \E[\mu]{\prod_v w_v^{2\theta}}\le1.
  \end{align*}
  By maximality, this proves the first assertion.

  For the second assertion, write $s=\sqrt{\delta+\epsilon}$, so that $\log C+2s\le1/2$.
  If $s=0$, then~\eqref{eq:coloring-extremal-weight} and normalization force $w_v^\star=1$ for every
  $0<\theta<1$. Letting $\theta\uparrow1$ gives $1$-entropic independence.
  Suppose $s>0$ and take $\theta=1/[C(1+2s)]$. Since $s\le1/4$, we have $1-\theta\ge 2s/(1+2s)\ge s$.
  Hence~\eqref{eq:coloring-extremal-weight} gives $w_u^\star\le\e^{\delta/(1-\theta)}\le\e^s<2$.
  It follows that $(w_u^\star)^\theta\le2$ and $(w_u^\star)^\theta\ge w_u^\star/2$, so
  $\E[\mu_u]{(w_u^\star)^\theta}\ge1/2$.
  Lower sensitivity therefore applies to the reweighting defining $r_v$, giving
  $\e^{-\epsilon}\le r_v(c)\le\e^\delta$.
  By~\eqref{eq:coloring-extremal-weight}, for every $v$,
  \begin{align*}
    \frac{\max_{c\in\Omega_v}w_v^\star(c)}{\min_{c\in\Omega_v}w_v^\star(c)} \le \e^{(\delta+\epsilon)/(1-\theta)}\le\e^s.
  \end{align*}
  Since $\E[\mu_v]{w_v^\star}=1$, the minimum is at most $1$ and the maximum is at least $1$. Thus all
  the $w_v^\star$ take values in $[\e^{-s},\e^s]$.
  Now \Cref{lem:product-interpolation} applies directly to $w^\star$, since
  $C\theta(1+\log(\e^s/\e^{-s}))=C\theta(1+2s)=1$.
  This gives $1/\theta$-entropic independence, and the claimed constant follows from
  \begin{align*}
    \frac1\theta=C(1+2s)\le\e^{\log C+2s}\le1+2\log C+4s,
  \end{align*}
  using $\e^x\le1+2x$ for $0\le x\le1/2$.
\end{proof}

\paragraph{Mixing after every site has been updated.}
We use the order of the last updates to control the relative entropy from an
arbitrary start, following the argument in~\cite{ALOVV21}
(see also~\cite{AJKPV21}).
For single-site Glauber dynamics, upper sensitivity under pinning gives the
probability comparison we need.

\begin{lemma}\label{lem:cover-mixing}
  Let $\nu$ be a distribution on $N\ge1$ sites with approximate tensorization
  constant at most $A\ge1$. Suppose every feasible pinning of $\nu$ has upper sensitivity at most $D$.
  Then the Glauber dynamics for $\nu$ satisfies
  \begin{align*}
    \Tmix(\varepsilon)=O_{A,D}\bigl(N\log(2N/\varepsilon)\bigr) \qquad \forall\,\varepsilon\in(0,1).
  \end{align*}
\end{lemma}

\begin{proof}
  Fix a starting configuration in the support and a deterministic update schedule
  visiting every site. Order the sites $v_1,\ldots,v_N$ by the times of their last
  updates, from earliest to latest. Write $\lambda$ for the final distribution.
  For any $y\in\supp(\lambda)$, let $S_i=\{v_1,\ldots,v_{i-1}\}$.
  Just before the last update of $v_i$, the event that the final spins on $S_i$
  equal $y_{S_i}$ is already determined. On this event, upper sensitivity of
  $\nu$ pinned to $y_{S_i}$ bounds the probability of choosing $y_{v_i}$
  for every possible configuration of the other sites. Averaging over those configurations gives
  \begin{align*}
    \lambda(\sigma_{v_i}=y_{v_i}\mid\sigmab_{S_i}=y_{S_i}) \le \e^D\,\nu(\sigma_{v_i}=y_{v_i}\mid\sigmab_{S_i}=y_{S_i}).
  \end{align*}
  Multiplying over $i$ gives $\lambda(y)\le\e^{DN}\nu(y)$.
  The same bound holds after averaging over all schedules that visit every site
  by a fixed time $t_0\ge N$. Thus the distribution $\lambda_0$ at $t_0$ conditional
  on this event satisfies $\KL(\lambda_0\Vert\nu)\le DN$.

  Write $P_v f=\E[\nu]{f\mid\sigmab_{-v}}$ and $P=N^{-1}\sum_vP_v$.
  By reversibility, if a distribution has density $f$ with respect to $\nu$,
  then its density after one step is $Pf$. Convexity, the entropy chain rule, and \Cref{def:AT} give
  \begin{align*}
    \Ent[\nu]{Pf}
    &\le \frac1N\sum_v\Ent[\nu]{P_v f}
    =\Ent[\nu]{f}-\frac1N\sum_v\E[\sigmab\sim\nu]{\Ent[\nu]{f\mid\sigmab_{-v}}}\\
    &\le \left(1-\frac1{AN}\right)\Ent[\nu]{f}.
  \end{align*}
  The probability that some site has not been updated by $t_0$ is at most
  $N\e^{-t_0/N}$. Conditional on coverage by $t_0$, the distribution after another
  $t$ steps is $\lambda_0 P^t$. Iterating the contraction and applying
  Pinsker's inequality gives
  \begin{align*}
    \max_{x\in\supp(\nu)}d_{\TV}(P^{t_0+t}(x,\cdot),\nu) \le N\e^{-t_0/N}+\sqrt{\tfrac12 DN\,\e^{-t/(AN)}}.
  \end{align*}
  Taking $t_0=\ceil{N\log(4N/\varepsilon)}$ and
  $t=\ceil{AN\log(2(1+D)N/\varepsilon^2)}$ makes each term at most $\varepsilon/2$.
\end{proof}

\subsection{Application to list colorings}\label{sec:list-coloring-sensitivity}

We first prove a marginal bound that also applies to the Potts model.
A list constraint is represented by a zero weight for each forbidden color.
For the Potts model, the weights record the interactions with pinned neighbors.

\begin{lemma}\label{lem:list-marginal-sensitivity}
  Let $G=(V,E)$ have vertex degrees $d_v$. For $0\le\vartheta\le1$ and
  $b_v:[q]\to[0,1]$, let $\nu$ be the probability distribution
  \begin{align*}
    \nu(\sigmab)\propto \prod_{v\in V} b_v(\sigma_v) \prod_{uv\in E}\bigl(1-\vartheta\allone[\sigma_u=\sigma_v]\bigr).
  \end{align*}
  Suppose $M_v=\sum_c b_v(c)$ satisfies $M_v-\vartheta d_v\ge h\ge16$ at every vertex.
  Let $I\subseteq V$ consist of vertices of degree at most $d$, and set
  $z=\vartheta d/h$. Then $\pi=\nu_I$ has upper sensitivity $3z$ and,
  when $z\le1/8$, lower sensitivity $17z$.
\end{lemma}

\begin{proof}
  We restrict each spin set to the colors with $b_v(c)>0$.
  For fixed spins outside $v$, put
  $T_v(c)=\prod_{u\sim v}(1-\vartheta\allone[\sigma_u=c])$.
  Each neighbor reduces the sum of the weights by at most $\vartheta$, so the
  normalizing constant $K_v$ of the single-site conditional distribution satisfies
  \begin{equation}\label{eq:potts-site-normalizer}
    h\le M_v-\vartheta d_v\le K_v=\sum_c b_v(c)T_v(c)\le M_v.
  \end{equation}
  In particular, the conditional probability $b_v(c)T_v(c)/K_v$ is at most $1/h$.
  This remains true when only some of the other spins are fixed, by averaging.
  Expose the neighbors of $v$ one at a time. Given the preceding spins, each
  factor of $T_v(c)$ has conditional expectation at least $1-\vartheta/h$.
  Taking expectations successively and using~\eqref{eq:potts-site-normalizer} gives
  \begin{align*}
    \frac{b_v(c)}{M_v}(1-\vartheta/h)^{d_v} \le \nu_v(c)\le \frac{b_v(c)}{M_v-\vartheta d_v}.
  \end{align*}

  \medskip\noindent\textbf{Upper sensitivity.}
  For $v\in I$, the same upper bound holds for
  $\pi(\sigma_v=c\mid\eta)$ under any feasible pinning $\eta$ of $I\setminus\{v\}$.
  Since $\pi_v=\nu_v$ and $1-\vartheta/h\ge\e^{-2\vartheta/h}$,
  \begin{align*}
    \frac{\pi(\sigma_v=c\mid\eta)}{\pi_v(c)} \le \frac{M_v}{M_v-\vartheta d_v}(1-\vartheta/h)^{-d_v} \le (1+z)\e^{2z}\le\e^{3z}.
  \end{align*}

  \medskip\noindent\textbf{Lower sensitivity.}
  Suppose $z\le1/8$. Fix $v\in I$ and a field $\lambda$ on
  $I\setminus\{v\}$ as in \Cref{cond:sensitivity}(b).
  Set $\rho=\lambda\ast\nu$, so $\rho_v=(\lambda\ast\pi)_v$.
  For each $u\in I\setminus\{v\}$, the upper bound on $\pi_u(c)$ gives
  \begin{align*}
    \sum_c b_u(c)\lambda_u(c) \ge (M_u-\vartheta d_u)\E[\pi_u]{\lambda_u}\ge h/2.
  \end{align*}
  Since $\lambda_u\le2$, the neighbors of $u$ reduce this sum by at most
  $2\vartheta d_u\le h/4$. Thus each conditional probability at $u$ is at most
  $2/(h/4)=8/h$. At all other sites the bound $1/h$ still holds.
  Exposing the neighbors of $v$ as before, now under $\rho$, and using
  $\lambda_v\equiv1$, we obtain
  \begin{align*}
    \frac{\rho_v(c)}{\pi_v(c)} \ge (1-8\vartheta/h)^{d_v}\frac{M_v-\vartheta d_v}{M_v} \ge \e^{-16z}(1+z)^{-1}\ge\e^{-17z}.
  \end{align*}
  Here we used $8\vartheta/h\le1/2$.
\end{proof}

\begin{proof}[Proof of \Cref{thm:list-mixing}]
  Let $\mu$ be the uniform distribution on proper list colorings of $(G,L)$ and take $s$ sufficiently
  large in terms of $r$.
  We first show that for a sufficiently large constant $A_r$ depending only on $r$,
  $\mu$ satisfies degree-restricted entropic independence at every integer threshold
  $1\le d\le q$ with constant $\zeta(d/q)$, where
  \begin{align*}
    \zeta(x)\defeq 1+A_r\sqrt{x}\qquad (0\le x\le1).
  \end{align*}

  To see this, fix $d$ and a feasible pinning $\tau$ on $V\setminus U$.
  Let $I$ be the set of vertices $v\in U$ with degree at most $d$ in $G[U]$, and let $\pi=(\mu^\tau)_I$.
  For every feasible pinning $\eta$ of $\pi$ on $S\subseteq I$, we have
  $\pi^\eta=(\mu^{\tau\cup\eta})_{I\setminus S}$. Each remaining vertex of $I$
  still has degree at most $d$. Apply \Cref{thm:lists,lem:additive-variance} to the
  further pinned instance, extending the one-site summands by zero outside $I\setminus S$.
  By \Cref{prop:weighted-si}, $\pi^\eta$ is $C$-spectrally independent with
  $C=1+d/s+\eps_s=1+O_r(\sqrt{d/q})$, since $\eps_s=O_r(s^{-1/2})$,
  $s\ge q/r$, and $1\le d\le q$.

  Let $L^\tau(v)$ be the list obtained by removing the colors of the pinned neighbors
  of $v$. Each such neighbor removes at most one color and lowers the degree by one.
  Thus $|L^\tau(v)|-\deg_{G[U]}(v)\ge s$.
  The pinned distribution is uniform on the proper list colorings of $(G[U],L^\tau)$. Apply
  \Cref{lem:list-marginal-sensitivity} on $G[U]$ with
  $b_v(c)=\allone[c\in L^\tau(v)]$, $\vartheta=1$, and $h=s$.
  This gives upper sensitivity $\delta=3d/s$ and, when $d\le s/8$,
  lower sensitivity $\epsilon=17d/s$ for $\pi$.
  For $d/q$ sufficiently small in terms of $r$, we have $d\le s/8$ and
  $\log C+2\sqrt{\delta+\epsilon}\le1/2$. Thus \Cref{thm:var-to-EI} gives entropic
  independence of $\pi$ with constant $1+2\log C+4\sqrt{\delta+\epsilon}=1+O_r(\sqrt{d/q})$.
  Otherwise, the first part of the same theorem gives $4C(1+\delta)=O_r(1)$.
  In either case, $\pi$ is $\zeta(d/q)$-entropically independent.
  Hence for every $\nu\ll\mu^\tau$, the data processing inequality gives
  \begin{align*}
    \sum_{v\in I}\KL(\nu_v\Vert\mu_v^\tau) \le \zeta(d/q)\KL(\nu_I\Vert\pi) \le \zeta(d/q)\KL(\nu\Vert\mu^\tau),
  \end{align*}
  as required by \Cref{cond:degree-EI}.

  We have $\Delta(G)\le q-s<q$ and $I(\zeta)=2A_r$.
  For sufficiently large $s$, we also have $q\ge s\ge3K_\zeta$, so
  \Cref{thm:scan-EI-to-AT} with degree bound $q$ gives an approximate tensorization
  constant at most $2K_\zeta=O_r(1)$.
  Taking $d=q$ in the sensitivity estimate gives upper sensitivity
  $3q/s\le3r$ for every pinning. \Cref{lem:cover-mixing} now proves the theorem.
\end{proof}

\subsection{Application to the antiferromagnetic Potts model}
\label{sec:potts-optimal-mixing}

\begin{proof}[Proof of \Cref{thm:potts-mixing}]
  Fix $\delta>0$ and take $\Delta$ sufficiently large in terms of $\beta$ and $\delta$.
  For $\beta=1$, every pinned distribution is a product measure, so entropy tensorizes
  with constant one and upper sensitivity is zero. The result follows from \Cref{lem:cover-mixing}.

  Suppose $0\le\beta<1$. As in \Cref{sec:list-coloring-sensitivity}, we first
  establish degree-restricted entropic independence. To control spectral independence
  on low-degree vertices, we track their degrees in the random subgraph
  of \Cref{def:potts-observation}. Set
  \begin{align*}
    \vartheta=1-\beta,\qquad h=q-\vartheta\Delta,\qquad r=1+1/\delta.
  \end{align*}
  Then $q/h\le r$ and $h\ge\delta\vartheta\Delta$. Taking
  $\Delta\ge(\delta\vartheta)^{-2}$ gives $h\ge\sqrt{\Delta}$.
  We also take $h$ sufficiently large in terms of $\delta$.
  These parameters stay fixed under pinning. Fix a feasible pinning $\tau$ with
  free set $U$, write $\nu=\mu_\beta^\tau$, and let $d_U(v)=\deg_{G[U]}(v)$.
  For $1\le d\le\Delta$, put
  \begin{align*}
    I=\{v\in U:d_U(v)\le d\},\qquad \pi=\nu_I,\qquad x=d/\Delta,\qquad z=\vartheta d/h\le x/\delta .
  \end{align*}
  We will prove entropic independence of $\pi$ with constant $1+O_\delta(\sqrt x)$.

  \medskip\noindent\textbf{Spectral independence on $I$.}
  Draw $\sigmab_U\sim\nu$ and extend it by $\tau$ to a configuration
  $\sigmab$ on $V$. As in \Cref{def:potts-observation}, construct $H$ by retaining
  each bichromatic edge of $G$ independently with probability $\vartheta$,
  including edges incident to pinned vertices. Set
  $B=\{v\in U:q-\deg_H(v)<h/2\}$, $Y=(H,\sigmab_B)$, and $W=U\setminus B$.
  Given $Y$, the spins on $W$ form a uniform list coloring of $H[W]$ with
  $(h/2,2r)$-slack by the proof of \Cref{clm:potts-given-record}.
  At $\beta=0$, $H=G$ and $B=\varnothing$, so $Y$ is deterministic and
  $\E{\Var{F\mid Y}}=\Var[\nu]{F}$ for every $F$.

  Let $F=\sum_{v\in I}f_v(\sigma_v)$ and abbreviate $f_v(\sigma_v)$ to $f_v$.
  Write $D_v=\deg_{H[U]}(v)$. The posterior Poincar\'e constant is at most
  $a_{2r}$ by \Cref{thm:lists}. Applying \Cref{lem:additive-variance} and the
  additive variance characterization in \Cref{prop:weighted-si} to the posterior gives
  \begin{align*}
    (1-b/h)\Var[\nu]{F}
    &\le \E{\Var{F\mid Y}}\\
    &\le \sum_{v\in I}\E{\left(1+\frac{2D_v}{h}
    +\frac{b}{\sqrt h}\allone[D_v>0]\right)\Var{f_v\mid Y}},
  \end{align*}
  where the first inequality follows from \Cref{lem:potts-conservation} for
  $\beta>0$. We choose $b=b(\delta)$ large enough for both bounds and take
  $h\ge2b$. Here $\deg_{H[W]}(v)\le D_v$ on $W$, and the conditional variance
  vanishes on $B$.

  Let $m_v=\E[\nu]{f_v}$. Since $D_v$ is determined by $Y$, every nonnegative function $a$ satisfies
  \begin{align*}
    \E{a(D_v)\Var{f_v\mid Y}} \le \E{a(D_v)(f_v-m_v)^2} =\E[\sigmab\sim\nu]{(f_v-m_v)^2\E{a(D_v)\mid\sigmab}}.
  \end{align*}
  Given $\sigmab$, we have $\E{D_v\mid\sigmab}\le\vartheta d_U(v)$ and
  $\Pr{D_v>0\mid\sigmab}\le\min\{1,\vartheta d_U(v)\}\le\sqrt{\vartheta d_U(v)}$.
  Thus
  \begin{align*}
    \Var[\nu]{F}\le C\sum_{v\in I}\Var[\nu]{f_v}, \qquad C=\frac{1+2z+b\sqrt z}{1-b/h}=1+O_\delta(\sqrt x),
  \end{align*}
  since $1/h\le1/\sqrt{\Delta}\le\sqrt x$.
  For a feasible pinning $\eta$ on $S\subseteq I$, $\pi^\eta$ is the marginal
  of $\nu^\eta$ on $I\setminus S$. Each of these vertices still has degree at most
  $d$. Applying the bound to $\nu^\eta$ with summands zero outside $I\setminus S$
  proves $C$-spectral independence of $\pi^\eta$.

  \medskip\noindent\textbf{Marginal sensitivity.}
  For $v\in U$ put
  \begin{align*}
    b_v(c)=\beta^{|\{u\notin U:u\sim v,\ \tau_u=c\}|}, \qquad M_v=\sum_c b_v(c).
  \end{align*}
  On $G[U]$, the pinned distribution $\nu$ has precisely the form
  in \Cref{lem:list-marginal-sensitivity}. Since $1-\beta^j\le j\vartheta$,
  each pinned neighbor reduces $M_v$ by at most $\vartheta$. Consequently
  \begin{align*}
    M_v-\vartheta d_U(v)\ge q-\vartheta(\Delta-d_U(v))-\vartheta d_U(v)=h.
  \end{align*}
  Taking $h\ge16$, we conclude that $\pi$ has upper sensitivity $3z$ and,
  when $z\le1/8$, lower sensitivity $17z$.

  \medskip\noindent\textbf{Entropy tensorization.}
  Choose $x_0=x_0(\delta)>0$ so that $x\le x_0$ implies
  $z\le1/8$ and $\log C+2\sqrt{20z}\le1/2$.
  In this range the second part of \Cref{thm:var-to-EI} gives
  entropic independence of $\pi$ with constant
  $1+2\log C+4\sqrt{20z}=1+O_\delta(\sqrt x)$.
  For $x>x_0$, the first part gives $4C(1+3z)=O_\delta(1)$.
  Thus a single function $\zeta(x)=1+L_\delta\sqrt x$ suffices throughout.
  For every $\xi\ll\nu$, data processing now gives
  \begin{align*}
    \sum_{v\in I}\KL(\xi_v\Vert\nu_v) \le\zeta(x)\KL(\xi_I\Vert\pi)\le\zeta(x)\KL(\xi\Vert\nu).
  \end{align*}
  This verifies degree-restricted entropic independence for all pinnings.
  As $I(\zeta)=2L_\delta$, the constant
  $K_\zeta$ of \Cref{thm:scan-EI-to-AT} depends only on $\delta$.
  For $\Delta\ge3K_\zeta$, it gives an approximate tensorization
  constant of at most $2K_\zeta=O_\delta(1)$ for every pinned distribution $\nu$.

  \medskip\noindent\textbf{Mixing time.}
  Taking $d=\Delta$ in the marginal estimate gives upper sensitivity at most
  $3\vartheta\Delta/h\le3/\delta$ for $\nu$ and all its further pinnings.
  For $N=|U|\ge1$, \Cref{lem:cover-mixing} therefore gives
  $\Tmix(\varepsilon)\le C_\delta N\log(2N/\varepsilon)$ for the Glauber dynamics
  on the free vertices, with $C_\delta$ independent of $q$, $\Delta$, and $\beta$.
  Taking the empty pinning gives $\nu=\mu_\beta$ and $N=n$, proving \Cref{thm:potts-mixing}.
\end{proof}

\bibliographystyle{alpha}
\bibliography{refs}

\appendix
\crefalias{section}{appendix}
\crefalias{subsection}{appendix}
\section{Deferred Proofs}\label{sec:deferred}

\subsection{Proof of \texorpdfstring{\Cref{prop:poincare-concentration}}{Proposition \getrefnumber{prop:poincare-concentration}}}\label{sec:poincare-concentration-proof}

\PoincareConcentrationProp*

\begin{proof}
  Put $Y=f-\E[\mu]{f}$.
  For each $u\in V$, let $\sigmab'$ be obtained from $\sigmab\sim\mu$ by redrawing $\sigma'_u$
  independently from $\mu(\cdot\mid\sigmab_{-u})$, and set $Y'=f(\sigmab')-\E[\mu]{f}$.
  Since $\abs{Y-Y'}=\abs{f(\sigmab)-f(\sigmab')}\le c_u$,
  \begin{align*}
    \E[\sigmab\sim\mu]{\Var[\mu]{Y\mid\sigmab_{-u}}} =\tfrac12\E{\tp{Y-Y'}^2} \le c_u^2.
  \end{align*}
  Summing over $u\in V$ and applying the Poincar\'e inequality gives
  $\Var[\mu]{f}=\E[\mu]{Y^2}\le a_0\norm{\*c}_2^2$.
  Cauchy--Schwarz gives $\E[\mu]{\abs{Y}}\le\sqrt{\E[\mu]{Y^2}}\le\sqrt{a_0}\,\norm{\*c}_2$, which also
  covers $p=2$.

  For $p=2i\ge4$, the mean value theorem and $\abs{\abs{Y}-\abs{Y'}}\le\abs{Y-Y'}\le c_u$ give
  \begin{align*}
    \tp{\abs{Y}^i-\abs{Y'}^i}^2 \le i^2 c_u^2\max\set{\abs{Y},\abs{Y'}}^{2i-2} \le i^2 c_u^2\tp{\abs{Y}^{p-2}+\abs{Y'}^{p-2}}.
  \end{align*}
  Since $Y'$ has the same law as $Y$,
  \begin{align*}
    \E[\sigmab\sim\mu]{\Var[\mu]{\abs{Y}^i\mid\sigmab_{-u}}} =\tfrac12\E{\tp{\abs{Y}^i-\abs{Y'}^i}^2} \le i^2 c_u^2\E[\mu]{\abs{Y}^{p-2}}.
  \end{align*}
  Summing over $u\in V$ and applying the Poincar\'e inequality to $\abs{Y}^i$ gives
  $\Var[\mu]{\abs{Y}^i}\le i^2a_0\norm{\*c}_2^2\,\E[\mu]{\abs{Y}^{p-2}}$.
  Adding
  $\tp{\E[\mu]{\abs{Y}^i}}^2\le\E[\mu]{Y^2}\E[\mu]{\abs{Y}^{p-2}}\le a_0\norm{\*c}_2^2\,\E[\mu]{\abs{Y}^{p-2}}$
  by Cauchy--Schwarz and using H\"older's inequality yields
  \begin{align*}
    \norm{Y}_{\mu,p}^p \le (i^2+1)a_0\norm{\*c}_2^2\,\E[\mu]{\abs{Y}^{p-2}} \le \tp{1+\frac{p^2}{4}}a_0\norm{\*c}_2^2\,\norm{Y}_{\mu,p}^{p-2},
  \end{align*}
  which gives the stated bound.
\end{proof}

\subsection{Proof of \texorpdfstring{\Cref{prop:weighted-si}}{Proposition \getrefnumber{prop:weighted-si}}}\label{sec:weighted-si-proof}

\WeightedSIProp*

\begin{proof}
  Testing (1) on the coefficients $f_i(\!c)-\E[\mu_i]{f_i}$ gives (3),
  since centering the summands changes $F$ by a constant. Conversely,
  using $\Var[\mu_i]{f_i}\le\E[\mu_i]{f_i^2}$ in (3)
  gives (1) tested on the arbitrary vector $(f_i(\!c))_{i,\!c}$.

  We prove $(2)\Leftrightarrow(1)$ by identifying (2) with the spectral gap
  bound $1-1/\overline{w}$ for the down-up walk and (1) with the same bound
  for the up-down walk. Let $n=|V|$.
  \begin{itemize}[leftmargin=*,nosep]
    \item \emph{Down-walk $D_{n\to1}$.} From $\sigmab$, choose $I$ with
      $\Pr{I=i}=w_i/\overline{w}$ and return $Y=(I,\sigma_I)$.
    \item \emph{Up-walk $U_{1\to n}$.} From $(i,\!c)$, draw a configuration
      from $\mu(\cdot\mid\sigma_i=\!c)$.
  \end{itemize}
  The distribution $\pi$ of $Y$ is given by $\pi(i,\!c)=w_i\mu_i(\!c)/\overline{w}$. The two operators are adjoint
  since $\langle g,D_{n\to1}h\rangle_\mu=\E{g(\sigmab)h(Y)}=\langle U_{1\to n}g,h\rangle_\pi$.
  Hence $D_{n\to1}U_{1\to n}$ and $U_{1\to n}D_{n\to1}$ have the same
  nonzero eigenvalues on centered functions.

  The down-up walk keeps $\sigma_I$ and resamples the other spins, so
  \begin{align*}
    \inner{g}{(\id-D_{n\to1}U_{1\to n})g} &=\E{\Var{g\mid Y}} =\sum_{i\in V}\frac{w_i}{\overline{w}}\,\E[\sigmab\sim\mu]{\Var[\mu]{g\mid\sigma_i}}.
  \end{align*}
  Multiplying this identity by $\overline w$ shows that (2) is equivalent to
  $\mathsf{gap}(D_{n\to1}U_{1\to n})\ge1-1/\overline w$.

  Since $U_{1\to n}=D_{n\to1}^*$, the up-down walk is reversible with respect to
  $\pi=\mu D_{n\to1}$. Thus $\mathsf{gap}(U_{1\to n}D_{n\to1})\ge 1-1/\overline{w}$
  is equivalent to
  \begin{align*}
    \diag(\pi)\bigl(U_{1\to n}D_{n\to1}-\allone\pi\bigr) &\preceq \frac{1}{\overline{w}}\diag(\pi).
  \end{align*}
  For $(i,\!c),(j,\!d)$ in the support of $\pi$,
  \begin{align*}
    (U_{1\to n}D_{n\to1})_{(i,\!c),(j,\!d)}
    &=\frac{w_j}{\overline{w}}\Pr[\mu]{\sigma_j=\!d\mid\sigma_i=\!c},\\
    \bigl[\diag(\pi)(U_{1\to n}D_{n\to1}-\allone\pi)\bigr]_{(i,\!c),(j,\!d)}
    &=\frac{w_iw_j}{\overline{w}^2}\cov_\mu(X_{i,\!c},X_{j,\!d}).
  \end{align*}
  Multiplying each row and column indexed by $(i,\!c)$ by $\overline{w}C_i$
  therefore gives exactly (1). Coordinates with $\mu_i(\!c)=0$ contribute zero
  rows and columns on both sides of (1).
\end{proof}

\subsection{Proof of \texorpdfstring{\Cref{clm:edge-poincare}}{Claim \getrefnumber{clm:edge-poincare}}}\label{sec:edge-poincare-proof}

\EdgePoincareClaim*

\begin{proof}[Proof of \Cref{clm:edge-poincare}]
  Let $\rho$ be the probability measure on $[q]^V$ uniform on the proper list colorings of $G-uv$. Then
  $\mu=\rho(\,\cdot\mid B)$ for $B=\{\sigma_u\ne\sigma_v\}$.
  For $g\colon[q]^V\to\R$, define $\widetilde g\colon[q]^V\to\R$ by
  $\widetilde g=(g-\E[\mu]{g})\allone_B$.
  Then $\E[\rho]{\widetilde g}=0$ and
  $\Var[\rho]{\widetilde g}=\E[\rho]{\widetilde g^2}=\rho(B)\Var[\mu]{g}$.

  Fix $i$ and put $p_i=p_i(\*\sigma_{-i})=\rho(B\mid\*\sigma_{-i})$.
  By the law of total variance,
  \begin{align}
    \Var[\rho]{\widetilde g\mid\*\sigma_{-i}}
    &=\E[\sigmab\sim\rho]{\Var[\rho]{\widetilde g\mid\*\sigma_{-i},\allone_B}\mid\*\sigma_{-i}}
    +\Var[\sigmab\sim\rho]{\E[\rho]{\widetilde g\mid\*\sigma_{-i},\allone_B}\mid\*\sigma_{-i}}
    \notag\\
    &=\E[\sigmab\sim\rho]{\allone_B\,\Var[\rho]{\widetilde g\mid\*\sigma_{-i},\allone_B}\mid\*\sigma_{-i}}
      \tag{$\widetilde g=0$ on $B^c$}\\
    &\quad +p_i(1-p_i)\Bigl(\E[\rho]{\widetilde g\mid\*\sigma_{-i},B}
    -\underbrace{\E[\rho]{\widetilde g\mid\*\sigma_{-i},B^c}}_{0}\Bigr)^2
      \tag{two-point variance}\\
    &=\E[\sigmab\sim\rho]{\allone_B\,\Var[\rho]{\widetilde g\mid\*\sigma_{-i},B}\mid\*\sigma_{-i}}
    +p_i(1-p_i)\bigl(\E[\rho]{\widetilde g\mid\*\sigma_{-i},B}\bigr)^2
      \tag{$B=\{\allone_B=1\}$}\\
    &=p_i\Var[\rho]{\widetilde g\mid\*\sigma_{-i},B}
    +p_i(1-p_i)\bigl(\E[\rho]{\widetilde g\mid\*\sigma_{-i},B}\bigr)^2
      \tag{$\E[\rho]{\allone_B\mid\*\sigma_{-i}}=p_i$}\\
    &=p_i\Var[\mu]{g\mid\*\sigma_{-i}}
    +p_i(1-p_i)\bigl(\E[\mu]{g\mid\*\sigma_{-i}}-\E[\mu]{g}\bigr)^2.
    \label{eq:edge-total-variance}
  \end{align}
  Conditional moments on a branch of probability zero are taken to be zero.

  To average \eqref{eq:edge-total-variance}, observe that for any $i\in V$
  and any $h=h(\*\sigma_{-i})$,
  \begin{align*}
    \E[\rho]{p_i h} &=\E[\sigmab\sim\rho]{\E[\rho]{\allone_B h\mid\*\sigma_{-i}}} =\E[\rho]{\allone_B h}=\rho(B)\E[\mu]{h}.
  \end{align*}
  Applying this identity with $h=\Var[\mu]{g\mid\*\sigma_{-i}}$ in the first
  term and $h=(1-p_i)(\E[\mu]{g\mid\*\sigma_{-i}}-\E[\mu]{g})^2$ in the second gives
  \begin{align*}
    \frac{\E[\sigmab\sim\rho]{\Var[\rho]{\widetilde g\mid\*\sigma_{-i}}}}{\rho(B)} &=\E[\sigmab\sim\mu]{\Var[\mu]{g\mid\*\sigma_{-i}}}+\E[\sigmab\sim\mu]{(1-p_i)\bigl(\E[\mu]{g\mid\*\sigma_{-i}}-\E[\mu]{g}\bigr)^2}.
  \end{align*}
  We bound the second term according to the location of $i$.
  \begin{itemize}[nosep]
    \item If $i\notin\{u,v\}$, then $\*\sigma_{-i}$ determines both endpoint
      colors, so $p_i=\allone_B$. Since $\mu(B)=1$, we have
      \begin{align*}
        \E[\sigmab\sim\mu]{(1-p_i)\bigl(\E[\mu]{g\mid\*\sigma_{-i}}-\E[\mu]{g}\bigr)^2} &= 0.
      \end{align*}
    \item If $i\in\{u,v\}$, then under $\rho$, given $\*\sigma_{-i}$, the color
      at $i$ is uniform on at least $s+1$ available colors. Only the other
      endpoint's color can violate $B$, so $1-p_i\le 1/(s+1)$. Hence
      \begin{align*}
        \E[\sigmab\sim\mu]{(1-p_i)\bigl(\E[\mu]{g\mid\*\sigma_{-i}}-\E[\mu]{g}\bigr)^2} &\le \frac{\Var[\sigmab\sim\mu]{\E[\mu]{g\mid\*\sigma_{-i}}}}{s+1} \le \frac{\Var[\mu]{g}}{s+1},
      \end{align*}
      where the last inequality follows from the law of total variance.
  \end{itemize}

  The edge-deleted graph satisfies the $(s,r)$-slack condition (\Cref{cond:slack}), so apply
  \eqref{eq:inductive-degree-list-poincare}
  to $\widetilde g$ under $\rho$. Its weight at $i$ is at most $a(d_i)$
  by monotonicity of $a(d)$. Dividing by $\rho(B)$ and using the
  single-site estimates gives
  \begin{align*}
    \Var[\mu]{g}
    &=\frac{\Var[\rho]{\widetilde g}}{\rho(B)}
    \le\sum_i a(d_i)\frac{\E[\sigmab\sim\rho]{\Var[\rho]{\widetilde g\mid\*\sigma_{-i}}}}{\rho(B)}\\
    &\le\sum_i a(d_i)\E[\sigmab\sim\mu]{\Var[\mu]{g\mid\*\sigma_{-i}}}
    +\frac{a(d_u)+a(d_v)}{s+1}\Var[\mu]{g}.
  \end{align*}
  Since $1\le a(d)\le a_0/2$ for every $0\le d\le rs$, we have $a(d_u)+a(d_v)\le a_0$. For $s+1\ge2a_0$,
  the last term is at most $\tfrac12\Var[\mu]{g}$. Subtracting it from both sides and doubling gives
  \begin{align*}
    \Var[\mu]{g} &\le 2\sum_{i\in V}a(d_i)\E[\sigmab\sim\mu]{\Var[\mu]{g\mid\*\sigma_{-i}}} \qquad \forall g\colon[q]^V\to\R. \qedhere
  \end{align*}
\end{proof}

\subsection{Proof of \texorpdfstring{\Cref{prop:color-bochner}}{Proposition \getrefnumber{prop:color-bochner}}}\label{sec:single-color-laplacians-proof}

\SingleColorLaplaciansProp*

\begin{proof}
  For distinct colors $\!a,\!b\in[q]$, let $\sigmab^{v,\{\!a,\!b\}}$ switch the color at $v$ from $\!a$
  to $\!b$ or from $\!b$ to $\!a$ when this gives a proper list coloring, and leave $\sigmab$ fixed
  otherwise. The contribution of $\{\!a,\!b\}$ to the Laplacian is
  \begin{align*}
    (\mathscr{L}_{v,\{\!a,\!b\}}g)(\sigmab)&=\frac{g(\sigmab)-g(\sigmab^{v,\{\!a,\!b\}})}{\bar k_v}, &\mathscr{L}_{\{\!a,\!b\}}&=\sum_v\mathscr{L}_{v,\{\!a,\!b\}}, &\mathscr{L}&=\sum_{\!a<\!b}\mathscr{L}_{\{\!a,\!b\}} .
  \end{align*}
  Each move is an involution preserving $\mu$, so $\mathscr{L}_{v,\{\!a,\!b\}}$ is positive semidefinite
  and self-adjoint. Collecting the color pairs at $v$ gives
  $\mathscr{L}_v=\sum_{\!a<\!b}\mathscr{L}_{v,\{\!a,\!b\}}$ and
  $\mathscr{L}_{v\!c}=\sum_{\!b\ne\!c}\mathscr{L}_{v,\{\!c,\!b\}}$, with
  $\mathscr{L}_{\!c}=\sum_v\mathscr{L}_{v\!c}$.

  For disjoint $S,T\in\binom{[q]}{2}$, the swaps commute, so $\mathscr{L}_S\mathscr{L}_T\succeq0$.
  Expanding the squares and double counting the triples $(\!c,S,T)$ with $\!c\in S\cap T$ gives
  \begin{align*}
    \sum_{\!c}\mathscr{L}_{\!c}^{\,2}-\mathscr{L}^{\,2}
    &=\sum_{\!c}\left(\sum_{S\ni\!c}\mathscr{L}_S\right)^2
    -\left(\sum_S\mathscr{L}_S\right)^2\\
    &=\sum_{\!c}\sum_{S\ni\!c}\sum_{T\ni\!c}\mathscr{L}_S\mathscr{L}_T
    -\sum_{S,T}\mathscr{L}_S\mathscr{L}_T
    =\sum_{S,T}(|S\cap T|-1)\mathscr{L}_S\mathscr{L}_T\\
    &=\sum_S\mathscr{L}_S^2-\sum_{S\cap T=\varnothing}\mathscr{L}_S\mathscr{L}_T
    \preceq\sum_S\mathscr{L}_S^2 .
  \end{align*}

  It remains to show $\sum_S\mathscr{L}_S^2\preceq O_{r,a_0}(s^{-1})\mathscr{L}^2$. Fix $\sigmab_{-v}$.
  The corresponding block is indexed by the $k_v$ available colors in $A_v$. Each switch between two of
  these colors has rate $1/\bar k_v$. If $S\not\subseteq A_v$, then $\mathscr{L}_{v,S}=0$ on this block.
  Otherwise, order the two colors of $S$ first. The block matrices are
  \begin{align*}
    \bar k_v\mathscr{L}_v &= k_v I_{k_v}-\allone\allone^\top,
    &\bar k_v\mathscr{L}_{v,S} &= \begin{pmatrix}1&-1\\-1&1\end{pmatrix}\oplus 0_{k_v-2}.
  \end{align*}
  The first matrix is $k_v$ times the orthogonal projection onto $\allone^\perp$. The second is twice the
  projection onto the line spanned by $(1,-1,0,\ldots,0)^\top$, which lies in $\allone^\perp$. Thus on
  every block,
  \begin{align}\label{eq:single-site-square}
    \mathscr{L}_{v,S}^2&=\frac{2}{\bar k_v}\mathscr{L}_{v,S},
    &\mathscr{L}_{v,S}&\preceq\frac{2}{k_v}\mathscr{L}_v\preceq\frac{2}{s}\mathscr{L}_v .
  \end{align}
  For $u\sim v$, a legal $S$-switch at $u$ requires $\sigma_v\notin S$ and leaves $\sigma_v$ unchanged.
  The $S$-switch at $v$ thus has rate zero at both ends of every such jump, giving
  $\mathscr{L}_{u,S}\mathscr{L}_{v,S}=0$.
  If $\operatorname{dist}(u,v)\ge 2$, the switches at $u$ and $v$ commute, so we may multiply
  $\mathscr{L}_{v,S}\preceq(2/s)\mathscr{L}_v$ by $\mathscr{L}_{u,S}$. Expanding over ordered vertex
  pairs gives
  \begin{align*}
    \sum_S\mathscr{L}_S^2
    &=\sum_S\left(\sum_v\mathscr{L}_{v,S}\right)^2
    =\sum_{u,v}\sum_S\mathscr{L}_{u,S}\mathscr{L}_{v,S}\\
    &=\sum_v\sum_S\mathscr{L}_{v,S}^2
    +\underbrace{\sum_{u\sim v}\sum_S\mathscr{L}_{u,S}\mathscr{L}_{v,S}}_{=\,0}
    +\sum_{\operatorname{dist}(u,v)\ge 2}\sum_S\mathscr{L}_{u,S}\mathscr{L}_{v,S}\\
    &=\sum_v\frac{2}{\bar k_v}\mathscr{L}_v
    +\sum_{\operatorname{dist}(u,v)\ge 2}\sum_S\mathscr{L}_{u,S}\mathscr{L}_{v,S}
      \tag{by \eqref{eq:single-site-square}}\\
    &\preceq\frac{2}{s}\sum_v\mathscr{L}_v
    +\frac{2}{s}\sum_{\operatorname{dist}(u,v)\ge 2}\left(\sum_S\mathscr{L}_{u,S}\right)\mathscr{L}_v
    =\frac{2}{s}\left(\mathscr{L}+\sum_{\operatorname{dist}(u,v)\ge 2}\mathscr{L}_u\mathscr{L}_v\right).
  \end{align*}
  Collecting the diagonal and edge terms in $\mathscr{L}^2=(\sum_v\mathscr{L}_v)^2$ gives
  \begin{align*}
    \sum_{\operatorname{dist}(u,v)\ge 2}\mathscr{L}_u\mathscr{L}_v &=\mathscr{L}^2-\sum_v\mathscr{L}_v^2 -\sum_{\{u,v\}\in E}(\mathscr{L}_u\mathscr{L}_v+\mathscr{L}_v\mathscr{L}_u).
  \end{align*}
  The edge terms enter with a minus sign. We claim that for every $uv\in E$,
  \begin{align}\label{eq:edge-cross-term}
    \mathscr{L}_u\mathscr{L}_v+\mathscr{L}_v\mathscr{L}_u
    &\succeq-\frac{2}{\bar k_u}\mathscr{L}_u-\frac{2}{\bar k_v}\mathscr{L}_v .
  \end{align}
  Summing this bound over edges and using $\mathscr{L}_v^2\succeq0$ and $\bar k_v\ge s$ gives
  \begin{align*}
    \sum_{\operatorname{dist}(u,v)\ge 2}\mathscr{L}_u\mathscr{L}_v &\preceq\mathscr{L}^2+\sum_v\frac{2d_v}{\bar k_v}\mathscr{L}_v \preceq\mathscr{L}^2+\frac{2\Delta}{s}\mathscr{L}.
  \end{align*}
  Now $\bar k_v\le |L(v)|\le k_v+d_v\le(1+r)k_v$ gives $\mathscr{L}\succeq(1+r)^{-1}\mathcal{L}$. The
  Poincar\'e bound therefore gives $\mathscr{L}$ a spectral gap of at least $1/((1+r)a_0)$, so
  $\mathscr{L}\preceq(1+r)a_0\mathscr{L}^2$. Substituting the nonedge bound and using $\Delta\le rs$
  yields
  \begin{align*}
    \sum_S\mathscr{L}_S^2 &\preceq\frac2s\left(\mathscr{L}^2+\left(1+\frac{2\Delta}{s}\right)\mathscr{L}\right) \preceq\frac{2\bigl(1+(1+2r)(1+r)a_0\bigr)}{s}\mathscr{L}^2 .
  \end{align*}

  To prove \eqref{eq:edge-cross-term}, fix $uv\in E$. For disjoint $S,T$, the operators
  $\mathscr{L}_{u,S}$ and $\mathscr{L}_{v,T}$ commute and their product is positive semidefinite. Hence
  \begin{align*}
    \mathscr{L}_u\mathscr{L}_v+\mathscr{L}_v\mathscr{L}_u &=\sum_{S,T}\bigl(\mathscr{L}_{u,S}\mathscr{L}_{v,T}+\mathscr{L}_{v,T}\mathscr{L}_{u,S}\bigr) \succeq\sum_{S\cap T\ne\varnothing}\bigl(\mathscr{L}_{u,S}\mathscr{L}_{v,T}+\mathscr{L}_{v,T}\mathscr{L}_{u,S}\bigr).
  \end{align*}
  Since neither endpoint can switch to the other's color, intersecting legal switches share a target.
  Counting illegal switches and switches to the current color as zero, we obtain for any
  $g:\Omega\to\mathbb R$
  \begin{align*}
    &2\sum_{S\cap T\ne\varnothing}\langle\mathscr{L}_{u,S}g,\mathscr{L}_{v,T}g\rangle_\mu
    =2\E[\mu]{\sum_{\!c\in[q]}
    (\mathscr{L}_{u,\{\sigma_u,\!c\}}g)(\mathscr{L}_{v,\{\sigma_v,\!c\}}g)}\\
    &\qquad\ge-\E[\mu]{\sum_{\!c\in[q]}
    \left((\mathscr{L}_{u,\{\sigma_u,\!c\}}g)^2+(\mathscr{L}_{v,\{\sigma_v,\!c\}}g)^2\right)}
      \tag{$2xy\ge -x^2-y^2$}\\
    &\qquad=-\sum_{w\in\{u,v\}}\sum_S\|\mathscr{L}_{w,S}g\|_\mu^2
    =-\sum_{w\in\{u,v\}}\frac{2}{\bar k_w}\langle g,\mathscr{L}_wg\rangle_\mu .
  \end{align*}
  Each legal switch is counted once by its target. The last equality uses the square identity
  in~\eqref{eq:single-site-square}, proving \eqref{eq:edge-cross-term}.
\end{proof}

\subsection{Proof of \texorpdfstring{\Cref{lem:resolvent-epsilon}}{Lemma \getrefnumber{lem:resolvent-epsilon}}}\label{sec:resolvent-proof}

Let $\+L=\sum_v\+L_v$ be the Laplacian of the Glauber dynamics that updates each vertex at rate one. With
the weights $\epsilon_v$ of \Cref{def:epsilon-seminorm}, write
\begin{align*}
  \norm{u}_{\epsilon,\mathrm{Gl}}^2 &\defeq\sum_v\E[\mu]{\epsilon_v(\+L_v u)^2} =\sum_v\E[\sigmab\sim\mu]{\epsilon_v\Var[\mu]{u\mid\sigmab_{-v}}}.
\end{align*}

\begin{lemma}\label{lem:rate-one-resolvent}
  Suppose the uniform distribution $\mu$ on proper list colorings satisfies the $(s,r)$-slack condition
  with $s\ge2$ and $r\ge1$, and has Poincar\'e constant at most $a_0\ge1$. For every additive
  $F=\sum_{v\in V}f_v(\sigma_v)$ with $\E[\mu_v]{f_v}=0$ for each $v$,
  \begin{align*}
    \norm{\+L^{-1}F}_{\epsilon,\mathrm{Gl}}^2 &\lesssim_{r,a_0}s^{-1/2}\sum_{v\in V}\Var[\mu_v]{f_v}.
  \end{align*}
\end{lemma}

\begin{proof}[Proof of \Cref{lem:resolvent-epsilon} from \Cref{lem:rate-one-resolvent}]
  Put $h=\+L^{-1}F_{\!c}$ and $w=\mathscr{L}^{-1}F_{\!c}-h$. Since $\mathscr{L}_v=(k_v/\bar k_v)\+L_v$,
  \begin{align*}
    \mathscr{L}w&=(\+L-\mathscr{L})h=\sum_v(1-k_v/\bar k_v)\+L_v h .
  \end{align*}
  Since $s\le k_v,\bar k_v\le rs$ and $s\ge2$, we have $\epsilon_v\le (r-1)s/(s-1)\le 2(r-1)$ and
  $k_v/\bar k_v\ge 1/r$. Comparing the weights of each conditional variance gives
  \begin{align}
    \norm{w}_{\epsilon,\mathrm{Gl}}^2
    &=\sum_v\E[\sigmab\sim\mu]{\epsilon_v\Var[\mu]{w\mid\sigmab_{-v}}}
    \lesssim_r\sum_v\E[\sigmab\sim\mu]{(k_v/\bar k_v)\Var[\mu]{w\mid\sigmab_{-v}}}\notag\\
    &=\inner{w}{\mathscr{L}w}
    =\sum_v\E[\mu]{(1-k_v/\bar k_v)w(\+L_v h)}\notag\\
    &=\sum_v\E[\mu]{(1-k_v/\bar k_v)(\+L_v w)(\+L_v h)}
    \le\norm{w}_{\epsilon,\mathrm{Gl}}\norm{h}_{\epsilon,\mathrm{Gl}} .\label{eq:resolvent-correction}
  \end{align}
  Here $k_v/\bar k_v$ is fixed given $\sigmab_{-v}$, and $\+L_v$ subtracts the conditional mean. The last
  inequality uses $\abs{1-k_v/\bar k_v}\le\epsilon_v$ and Cauchy--Schwarz.
  Since $\norm{u}_\epsilon\le r\norm{u}_{\epsilon,\mathrm{Gl}}$, the triangle inequality and
  \Cref{lem:rate-one-resolvent} give
  \begin{align*}
    \norm{\mathscr{L}^{-1}F_{\!c}}_\epsilon^2
    &=\norm{h+w}_\epsilon^2
    \le r^2\bigl(\norm{h}_{\epsilon,\mathrm{Gl}}+\norm{w}_{\epsilon,\mathrm{Gl}}\bigr)^2\\
    &\overset{\eqref{eq:resolvent-correction}}{\lesssim_r}\norm{h}_{\epsilon,\mathrm{Gl}}^2
    \lesssim_{r,a_0}s^{-1/2}\sum_{v\in V_{\!c}} f_v(\!c)^2\Var[\mu]{X_v^{\!c}}.
  \end{align*}
  Draw a uniform $\!d\ne\!c$ independently of $\sigmab$. Reveal $\!d$ and $W=I_{\!c}\cup I_{\!d}$. Set
  $U=\{v\in W : N(v)\cap W=\varnothing,\ \{\!c,\!d\}\subseteq L(v)\}$.
  Now reveal the spins off $U$. Every assignment in $\{\!c,\!d\}^{U}$ is legal and equally likely. Thus
  the indicators $X_v^{\!c}$ on $U$ are independent with variance $1/4$, while those off $U$ are fixed.
  By total variance,
  \begin{align}
    \Var[\mu]{F_{\!c}}
    &\ge\E[\sigmab,\!d]{\Var{F_{\!c}\mid\!d,W,\sigmab_{V\setminus U}}}
    =\E{\sum_{v\in U}\frac{f_v(\!c)^2}{4}}
    =\frac14\sum_{v\in V_{\!c}}f_v(\!c)^2\Pr{v\in U}\notag\\
    &=\frac{1}{2(q-1)}\sum_{v\in V_{\!c}}f_v(\!c)^2\E[\mu]{X_v^{\!c}(k_v-1)}
    \ge\frac{s-1}{2(q-1)}\sum_{v\in V_{\!c}}f_v(\!c)^2\Var[\mu]{X_v^{\!c}} .\label{eq:additive-variance-lower}
  \end{align}
  The second line uses $\Pr{v\in U}=2\Pr{v\in U,\sigma_v=\!c}$. When $\sigma_v=\!c$, exactly the $k_v-1$
  colors in $A_v(\sigmab_{-v})\setminus\{\!c\}$ put $v$ in $U$. This identifies the expected conditional
  variance in \eqref{eq:additive-variance-lower} with the Dirichlet form of the single-site Glauber
  dynamics with update rates $k_v/(2(q-1))$, since
  $k_v\Var[\mu]{F_{\!c}\mid\sigmab_{-v}}=f_v(\!c)^2\E[\mu]{X_v^{\!c}(k_v-1)\mid\sigmab_{-v}}$ for
  $v\in V_{\!c}$. The last step uses $k_v\ge s$ and $\Var[\mu]{X_v^{\!c}}\le\E[\mu]{X_v^{\!c}}$. Now
  $q\le rs$ gives \eqref{eq:resolvent-epsilon}.
\end{proof}

\begin{proof}[Proof of \Cref{lem:rate-one-resolvent}]
  By homogeneity, we may assume $\sum_v\Var[\mu_v]{f_v}=1$.

  By the spectral gap characterization in \Cref{sec:glauber-dynamics}, the spectrum of $P$
  on centered functions lies in $[0,\lambda]$, where $\lambda=1-1/(na_0)$.
  Hence $\+L=n(\id-P)$ and the geometric series give $\+L^{-1}F=n^{-1}\sum_{j\ge0}P^jF$.
  In this proof, we write $\+E_{\+L}(g)=\inner{g}{\+L g}=\normu{\+L^{1/2}g}^2$ for the Dirichlet form of $\+L$.
  Since $\+L^{1/2}F$ is centered and $P$ commutes with $\+L^{1/2}$, we obtain
  \begin{align*}
    \+E_{\+L}\tp{P^jF} &=\normu{\+L^{\frac12}P^jF}^2 =\normu{P^j \tp{\+L^{\frac12}F}}^2 \le \lambda^{2j}\normu{\+L^{\frac12}F}^2 =\lambda^{2j}\+E_{\+L}(F).
  \end{align*}
  By~\eqref{eq:diri-def},
  \begin{align*}
    \+E_{\+L}(F) =\sum_{v\in V}\E[\sigmab\sim\mu]{\Var[\mu]{F\mid\sigmab_{-v}}} =\sum_{v\in V}\E[\sigmab\sim\mu]{\Var[\mu]{f_v(\sigma_v)\mid\sigmab_{-v}}} \le\sum_{v\in V}\Var[\mu_v]{f_v}=1,
  \end{align*}
  where the second equality holds because $F-f_v(\sigma_v)$ is determined by $\sigmab_{-v}$,
  the inequality uses the law of total variance, and the last equality follows from our normalization.
  Thus, $\+E_{\+L}(P^jF)\le \lambda^{2j}$ for all $j\ge 0$.
  We also need the following worst-case bound on the conditional variances.

  \begin{claim}\label{clm:worst-conditional-variance}
    Let $b=r(1+r/2)$. Under the above normalization, every $j\ge0$ satisfies
    \begin{align*}
      \sum_{v\in V}\max_{\sigmab\in\Omega}\Var[\mu]{P^jF\mid\sigmab_{-v}} \lesssim_{r} \tp{1+\frac{b}{n}}^{2j}.
    \end{align*}
  \end{claim}

  Fix an even integer $p\ge2(1+a_0b)$ depending only on $r$ and $a_0$.
  By \Cref{def:epsilon-seminorm,prop:available-colors-concentration} and the bound $d_v\le rs$ from the
  $(s,r)$-slack condition (\Cref{cond:slack}),
  \begin{align*}
    \max_{v\in V}\norm{\epsilon_v}_{\mu,p} =\max_{v\in V}\frac{\norm{k_v-\bar k_v}_{\mu,p}}{s-1} \le \frac{1}{s-1}\sqrt{\tp{1+\frac{p^2}{4}}a_0rs} \lesssim_{r,a_0} s^{-1/2}.
  \end{align*}
  Applying H\"older's inequality on $V\times\Omega$ and substituting the bounds above together with
  \Cref{clm:worst-conditional-variance}, we obtain
  \begin{align*}
    \norm{P^jF}_{\epsilon,\mathrm{Gl}}^2
    &=\sum_{v\in V}\E[\sigmab\sim\mu]{\epsilon_v(\sigmab_{-v}) \Var[\mu]{P^jF\mid\sigmab_{-v}}} \\
    &\le \tp{\+E_{\+L}\tp{P^jF}}^{1-1/p}
    \tp{\sum_{v\in V}\E[\sigmab\sim\mu]{\tp{\epsilon_v(\sigmab_{-v})}^{p} \Var[\mu]{P^jF\mid\sigmab_{-v}}}}^{1/p} \\
    &\le \tp{\+E_{\+L}\tp{P^jF}}^{1-1/p}
    \max_{v\in V}\norm{\epsilon_v}_{\mu,p}
    \tp{\sum_{v\in V}\max_{\sigmab\in\Omega}\Var[\mu]{P^jF\mid\sigmab_{-v}}}^{1/p}\\
    &\lesssim_{r,a_0} s^{-1/2}\rho^{2j},
  \end{align*}
  where $\rho=\lambda^{1-1/p}(1+b/n)^{1/p}$. By weighted AM--GM and the
  choice of $p$,
  \begin{align*}
    \rho\le \left(1-\frac1p\right)\lambda+\frac1p\left(1+\frac bn\right) =1-\frac{1-(1+a_0b)/p}{na_0} \le 1-\frac1{2na_0}.
  \end{align*}
  The triangle inequality now gives
  \begin{align*}
    \norm{\+L^{-1}F}_{\epsilon,\mathrm{Gl}} \le \frac1n\sum_{j\ge0}\norm{P^jF}_{\epsilon,\mathrm{Gl}} \lesssim_{r,a_0} \frac{s^{-1/4}}{n(1-\rho)} \lesssim_{r,a_0} s^{-1/4}.
  \end{align*}
  Squaring and undoing the normalization proves the lemma.
\end{proof}

\begin{proof}[Proof of \Cref{clm:worst-conditional-variance}]
  Fix $j\ge0$, a vertex $v$, and a coloring $\sigmab\in\Omega$. Given
  $\sigmab_{-v}$, draw $\!c,\!d$ independently and uniformly from
  $A_v=A_v(\sigmab_{-v})$. The two completions
  $\*x=\sigmab^{v\gets\!c}$ and $\*y=\sigmab^{v\gets\!d}$ are independent
  samples from $\mu(\cdot\mid\sigmab_{-v})$. Hence
  \begin{align}
    \Var[\mu]{P^jF\mid\sigmab_{-v}}
    =\frac12\E[\!c,\!d]{\tp{P^jF(\*x)-P^jF(\*y)}^2}.
    \label{eq:worst-variance-copies}
  \end{align}

  For fixed $\!c,\!d$, start two copies $(\*X_t)_{t\ge0}$ and
  $(\*Y_t)_{t\ge0}$ of the Glauber dynamics at $\*x$ and $\*y$,
  respectively. At each step, choose the same uniformly random vertex in both copies and maximally couple
  the two uniform distributions on its
  available colors. For $u\in V$ and $\!a\in[q]$, let
  \begin{align*}
    D_{u\!a}(t) =\abs{\allone[X_{t,u}=\!a]-\allone[Y_{t,u}=\!a]}.
  \end{align*}
  Thus $D_{u\!a}(t)=1$ precisely when exactly one of the copies has
  color $\!a$ at $u$. Initially, only $D_{v\!c}(0)$ and $D_{v\!d}(0)$
  can be nonzero. At later times other vertices may also disagree.

  Suppose the next update is at $u$. Let $i,i'$ indicate whether $\!a$
  is available at $u$ in the two copies, and let $k,k'$ be the
  respective numbers of available colors at $u$. The coupling assigns probability
  $\min\{i/k,i'/k'\}$ to both copies choosing $\!a$. Thus the probability
  that exactly one chooses $\!a$ is
  \begin{align*}
    \abs{\frac{i}{k}-\frac{i'}{k'}} \le \frac{\abs{i-i'}}{s}+\frac{\abs{k-k'}}{s^2},
  \end{align*}
  since $k,k'\ge s$. A difference in the availability of $\!a$ requires
  a neighbor whose $\!a$-indicators differ. Also, changing the color of
  one neighbor changes the number of available colors at $u$ by at most
  one, and each disagreeing neighbor contributes exactly two nonzero
  indicators. Hence
  \begin{align*}
    \abs{i-i'}\le\sum_{w\sim u}D_{w\!a}(t), \qquad \abs{k-k'}\le\frac12\sum_{w\sim u}\sum_{\!e\in[q]}D_{w\!e}(t).
  \end{align*}
  Averaging over the updated vertex gives
  $\E{\*D(t+1)\mid\*X_t,\*Y_t}\le T\*D(t)$ coordinatewise, where
  \begin{align*}
    (Th)_{u\!a} =\left(1-\frac1n\right)h_{u\!a} +\frac1{ns}\sum_{w\sim u} \left(h_{w\!a}+\frac1{2s}\sum_{\!e\in[q]}h_{w\!e}\right).
  \end{align*}
  The matrix $T$ is symmetric and nonnegative. Its row at $(u,\!a)$
  has sum $1-1/n+\frac{d_u}{ns}(1+\frac{q}{2s})\le 1+b/n$, since
  $d_u,q\le rs$ and $b=r(1+r/2)$. Consequently
  $\norm{T}_{2\to2}\le1+b/n$. Iteration yields
  $\E{\*D(j)\mid\*X_0=\*x,\*Y_0=\*y}\le T^j\*D(0)$.

  Extend $f_u$ by zero off $L(u)$ and put $z_{u\!a}=\abs{f_u(\!a)}$.
  Expanding each summand of $F$ in color indicators gives
  \begin{align*}
    \abs{F(\*X_j)-F(\*Y_j)} \le \sum_{u,\!a}z_{u\!a}D_{u\!a}(j)=\*z\cdot\*D(j).
  \end{align*}
  Taking expectations for the two copies started at $\*x,\*y$ and using
  symmetry of $T$, we obtain
  \begin{align*}
    \abs{P^jF(\*x)-P^jF(\*y)} \le \*z\cdot T^j\*D(0) =(T^j\*z)\cdot\*D(0) \le (T^j\*z)_{v\!c}+(T^j\*z)_{v\!d}.
  \end{align*}
  Substituting into \eqref{eq:worst-variance-copies} and using
  $(a+b)^2\le2(a^2+b^2)$ gives
  \begin{align*}
    \Var[\mu]{P^jF\mid\sigmab_{-v}} \le \frac2{|A_v|}\sum_{\!a\in A_v}(T^j\*z)_{v\!a}^2 \le \frac2s\sum_{\!a\in[q]}(T^j\*z)_{v\!a}^2.
  \end{align*}
  The last bound is uniform in $\sigmab_{-v}$. Taking the maximum at each
  $v$ and summing gives
  \begin{align*}
    \sum_{v\in V}\max_{\sigmab\in\Omega}\Var[\mu]{P^jF\mid\sigmab_{-v}} \le \frac2s\norm{T^j\*z}_2^2 \le \frac2s\left(1+\frac bn\right)^{2j}\norm{\*z}_2^2.
  \end{align*}

  It remains to bound $\norm{\*z}_2^2$ using the normalization. Fix
  $u\in V$ and $\!a\in L(u)$, and expose the neighbors of $u$ one at a
  time. Given the previously exposed colors, the next neighbor avoids
  $\!a$ with probability at least $1-1/s$, by averaging its one-site
  conditional distribution. When all neighbors avoid $\!a$, the conditional
  probability of $\!a$ at $u$ is at least $1/q$. Therefore, for $s\ge2$,
  \begin{align*}
    \Pr[\sigmab\sim\mu]{\sigma_u=\!a} \ge \frac{(1-1/s)^{d_u}}{q}\ge\frac{\e^{-2r}}q.
  \end{align*}
  Since each $f_u$ is centered, this marginal bound gives
  $\norm{\*z}_2^2\le q\e^{2r}\sum_u\Var[\mu_u]{f_u}\le r\e^{2r}s$
  by the normalization and $q\le rs$. Substitution proves the claim
  with implicit constant $2r\e^{2r}$.
\end{proof}

\subsection{Counterexamples for color-class observables}\label{sec:color-observables-examples}

Take $n\ge2$ isolated vertices with all lists equal to $[q]$, where $q\ge3$ and $s=q$. Every bit stays
hidden. Given $\*\tau$, the spins are independent, each $\sigma_v$ equaling $\!c$ with probability $1/q$
and $\tau_v$ otherwise. Hence $O_{\!c}$ is independent of $I_{\!c}$. For distinct colors $\!a,\!b\ne\!c$,
take $f(\sigmab)=\allone[\sigma_v=\!a]-\allone[\sigma_v=\!b]$. Since $\tau_v$ is uniform on
$[q]\setminus\{\!c\}$,
\begin{align*}
  \E[\!c]{f\mid O_{\!c}}=(1-1/q)\bigl(\allone[\tau_v=\!a]-\allone[\tau_v=\!b]\bigr), \qquad \Var[\!c]{\E[\!c]{f\mid O_{\!c}}}=(1-1/q)\Var[\mu]{f}.
\end{align*}
The explained fraction tends to one as $q$ grows.

Additivity enters the proof of \Cref{lem:color-variance-conservation} when comparing one-site
fluctuations with the total variance in~\eqref{eq:additive-variance-lower}. For additive $F_{\!c}$, total
variance at each $v$ and~\eqref{eq:additive-variance-lower} give
\begin{align*}
  \sum_v\E[\sigmab\sim\mu]{\Var[\mu]{F_{\!c}\mid\sigmab_{-v}}} \le\sum_{v\in V_{\!c}}f_v(\!c)^2\Var[\mu]{X_v^{\!c}}\lesssim_r\Var[\mu]{F_{\!c}}.
\end{align*}
On the same graph, take $H(I_{\!c})=\prod_{v\in V}(X_v^{\!c}-1/q)$. Independence gives
$\E[\mu]{H\mid\sigmab_{-v}}=0$ for every $v$, so
\begin{align*}
  \sum_{v\in V}\E[\sigmab\sim\mu]{\Var[\mu]{H\mid\sigmab_{-v}}}=n\Var[\mu]{H}.
\end{align*}
Thus the one-site comparison can lose a factor $n$ for a nonlinear function of $I_{\!c}$, even though its
full variance survives this observation.

\end{document}